\documentclass[longauth]{aa}

\usepackage{graphicx}
\usepackage{natbib}
\usepackage{scalerel}
\usepackage{comment}

\usepackage[table]{xcolor}

\usepackage{txfonts}
\usepackage[pdfencoding=auto,psdextra]{hyperref}
\hypersetup{
    colorlinks=true,
    linkcolor=blue,
    filecolor=magenta,      
    urlcolor=blue,
    citecolor=blue
}
\makeatletter
\renewcommand*\aa@pageof{, page \thepage{} of \pageref*{LastPage}}
\makeatother

\usepackage[utf8]{inputenc}

\usepackage[switch, modulo]{lineno}
              
\renewcommand{\linenumbers}[0]{}

\usepackage{euclid}

\usepackage{amsmath}
\usepackage{listings}
\graphicspath{{./}}

\begin{document}

   \title{\Euclid: Data Release 1 (DR1) -- Stellar radial velocities: a precision test of the NISP wavelength solution and a search for hypervelocity stars\thanks{This paper is published on behalf of the Euclid Consortium}}

%%%% Version Tuesday 8th of December 2026 05:48:48 PM UT
%%%% Assumes the new A&A style file from Oct 2025 or later
%%%% Please do not edit the author list -- contact ECEB Bureau for changes
\newcommand{\orcid}[1]{} %% if already defined in aa.cls: comment, or use renewcommand			   
\author{L.~Betancourt\orcid{0009-0008-4616-1527}\thanks{\email{lbetanco@caltech.edu}}\inst{\ref{aff1}}
\and K.~El-Badry\orcid{0000-0002-6871-1752}\inst{\ref{aff1}}
\and A.~Bonaca\orcid{0000-0002-7846-9787}\inst{\ref{aff2}}
\and J.~J.~Han\orcid{0000-0002-6800-5778}\inst{\ref{aff3}}
\and Z.~Xue\orcid{0009-0002-3034-3170}\inst{\ref{aff4},\ref{aff2}}
\and B.~Altieri\orcid{0000-0003-3936-0284}\inst{\ref{aff5}}
\and S.~Andreon\orcid{0000-0002-2041-8784}\inst{\ref{aff6}}
\and M.~Baldi\orcid{0000-0003-4145-1943}\inst{\ref{aff7},\ref{aff8},\ref{aff9}}
\and A.~Balestra\orcid{0000-0002-6967-261X}\inst{\ref{aff10}}
\and S.~Bardelli\orcid{0000-0002-8900-0298}\inst{\ref{aff8}}
\and P.~Battaglia\orcid{0000-0002-7337-5909}\inst{\ref{aff8}}
\and A.~Biviano\orcid{0000-0002-0857-0732}\inst{\ref{aff11},\ref{aff12}}
\and E.~Branchini\orcid{0000-0002-0808-6908}\inst{\ref{aff13},\ref{aff14},\ref{aff6}}
\and M.~Brescia\orcid{0000-0001-9506-5680}\inst{\ref{aff15},\ref{aff16}}
\and J.~Brinchmann\orcid{0000-0003-4359-8797}\inst{\ref{aff17},\ref{aff18},\ref{aff19}}
\and S.~Camera\orcid{0000-0003-3399-3574}\inst{\ref{aff20},\ref{aff21},\ref{aff22}}
\and G.~Ca\~nas-Herrera\orcid{0000-0003-2796-2149}\inst{\ref{aff23}}
\and V.~Capobianco\orcid{0000-0002-3309-7692}\inst{\ref{aff22}}
\and C.~Carbone\orcid{0000-0003-0125-3563}\inst{\ref{aff24}}
\and J.~Carretero\orcid{0000-0002-3130-0204}\inst{\ref{aff25},\ref{aff26}}
\and M.~Castellano\orcid{0000-0001-9875-8263}\inst{\ref{aff27}}
\and G.~Castignani\orcid{0000-0001-6831-0687}\inst{\ref{aff8}}
\and S.~Cavuoti\orcid{0000-0002-3787-4196}\inst{\ref{aff16},\ref{aff28}}
\and A.~Cimatti\inst{\ref{aff29}}
\and C.~Colodro-Conde\inst{\ref{aff30}}
\and G.~Congedo\orcid{0000-0003-2508-0046}\inst{\ref{aff31}}
\and C.~J.~Conselice\orcid{0000-0003-1949-7638}\inst{\ref{aff32}}
\and L.~Conversi\orcid{0000-0002-6710-8476}\inst{\ref{aff33},\ref{aff5}}
\and Y.~Copin\orcid{0000-0002-5317-7518}\inst{\ref{aff34}}
\and F.~Courbin\orcid{0000-0003-0758-6510}\inst{\ref{aff35},\ref{aff36},\ref{aff37}}
\and H.~M.~Courtois\orcid{0000-0003-0509-1776}\inst{\ref{aff38}}
\and M.~Cropper\orcid{0000-0003-4571-9468}\inst{\ref{aff39}}
\and A.~Da~Silva\orcid{0000-0002-6385-1609}\inst{\ref{aff40},\ref{aff41}}
\and H.~Degaudenzi\orcid{0000-0002-5887-6799}\inst{\ref{aff42}}
\and G.~De~Lucia\orcid{0000-0002-6220-9104}\inst{\ref{aff11}}
\and H.~Dole\orcid{0000-0002-9767-3839}\inst{\ref{aff43},\ref{aff44}}
\and F.~Dubath\orcid{0000-0002-6533-2810}\inst{\ref{aff42}}
\and X.~Dupac\inst{\ref{aff5}}
\and S.~Dusini\orcid{0000-0002-1128-0664}\inst{\ref{aff45}}
\and S.~Escoffier\orcid{0000-0002-2847-7498}\inst{\ref{aff46}}
\and M.~Fabricius\orcid{0000-0002-7025-6058}\inst{\ref{aff47},\ref{aff48}}
\and M.~Farina\orcid{0000-0002-3089-7846}\inst{\ref{aff49}}
\and R.~Farinelli\inst{\ref{aff8}}
\and F.~Faustini\orcid{0000-0001-6274-5145}\inst{\ref{aff27}}
\and S.~Ferriol\inst{\ref{aff34}}
\and S.~Fotopoulou\orcid{0000-0002-9686-254X}\inst{\ref{aff50}}
\and N.~Fourmanoit\orcid{0009-0005-6816-6925}\inst{\ref{aff46}}
\and M.~Frailis\orcid{0000-0002-7400-2135}\inst{\ref{aff11}}
\and E.~Franceschi\orcid{0000-0002-0585-6591}\inst{\ref{aff8}}
\and M.~Fumana\orcid{0000-0001-6787-5950}\inst{\ref{aff24}}
\and L.~Gabarra\orcid{0000-0002-8486-8856}\inst{\ref{aff51}}
\and S.~Galeotta\orcid{0000-0002-3748-5115}\inst{\ref{aff11}}
\and K.~George\orcid{0000-0002-1734-8455}\inst{\ref{aff52}}
\and C.~Giocoli\orcid{0000-0002-9590-7961}\inst{\ref{aff8},\ref{aff9}}
\and J.~Gracia-Carpio\orcid{0000-0003-4689-3134}\inst{\ref{aff47}}
\and B.~R.~Granett\orcid{0000-0003-2694-9284}\inst{\ref{aff6}}
\and A.~Grazian\orcid{0000-0002-5688-0663}\inst{\ref{aff10}}
\and F.~Grupp\inst{\ref{aff47},\ref{aff48}}
\and L.~Guzzo\orcid{0000-0001-8264-5192}\inst{\ref{aff53},\ref{aff6},\ref{aff54}}
\and W.~G.~Hartley\orcid{0000-0002-4563-5101}\inst{\ref{aff42}}
\and S.~V.~H.~Haugan\orcid{0000-0001-9648-7260}\inst{\ref{aff55}}
\and G.~Helou\orcid{0000-0003-3367-3415}\inst{\ref{aff1},\ref{aff56}}
\and S.~Hemmati\orcid{0000-0003-2226-5395}\inst{\ref{aff56}}
\and H.~Hoekstra\orcid{0000-0002-0641-3231}\inst{\ref{aff23}}
\and W.~Holmes\orcid{0009-0007-8554-4646}\inst{\ref{aff57}}
\and F.~Hormuth\inst{\ref{aff58}}
\and A.~Hornstrup\orcid{0000-0002-3363-0936}\inst{\ref{aff59},\ref{aff60}}
\and K.~Jahnke\orcid{0000-0003-3804-2137}\inst{\ref{aff61}}
\and M.~Jhabvala\inst{\ref{aff62}}
\and S.~Kermiche\orcid{0000-0002-0302-5735}\inst{\ref{aff46}}
\and A.~Kiessling\orcid{0000-0002-2590-1273}\inst{\ref{aff57}}
\and B.~Kubik\orcid{0009-0006-5823-4880}\inst{\ref{aff34}}
\and M.~K\"ummel\orcid{0000-0003-2791-2117}\inst{\ref{aff48}}
\and M.~Kunz\orcid{0000-0002-3052-7394}\inst{\ref{aff63}}
\and H.~Kurki-Suonio\orcid{0000-0002-4618-3063}\inst{\ref{aff64},\ref{aff65}}
\and A.~M.~C.~Le~Brun\orcid{0000-0002-0936-4594}\inst{\ref{aff66}}
\and V.~Le~Brun\orcid{0000-0002-5027-1939}\inst{\ref{aff67}}
\and D.~Le~Mignant\orcid{0000-0002-5339-5515}\inst{\ref{aff67}}
\and S.~Ligori\orcid{0000-0003-4172-4606}\inst{\ref{aff22}}
\and P.~B.~Lilje\orcid{0000-0003-4324-7794}\inst{\ref{aff55}}
\and V.~Lindholm\orcid{0000-0003-2317-5471}\inst{\ref{aff64},\ref{aff65}}
\and I.~Lloro\orcid{0000-0001-5966-1434}\inst{\ref{aff68}}
\and M.~Magliocchetti\orcid{0000-0001-9158-4838}\inst{\ref{aff49}}
\and G.~Mainetti\orcid{0000-0003-2384-2377}\inst{\ref{aff69}}
\and O.~Mansutti\orcid{0000-0001-5758-4658}\inst{\ref{aff11}}
\and O.~Marggraf\orcid{0000-0001-7242-3852}\inst{\ref{aff70}}
\and M.~Martinelli\orcid{0000-0002-6943-7732}\inst{\ref{aff27},\ref{aff71}}
\and N.~Martinet\orcid{0000-0003-2786-7790}\inst{\ref{aff67}}
\and F.~Marulli\orcid{0000-0002-8850-0303}\inst{\ref{aff72},\ref{aff8},\ref{aff9}}
\and R.~J.~Massey\orcid{0000-0002-6085-3780}\inst{\ref{aff73}}
\and N.~Mauri\orcid{0000-0001-8196-1548}\inst{\ref{aff29},\ref{aff9}}
\and E.~Medinaceli\orcid{0000-0002-4040-7783}\inst{\ref{aff8}}
\and S.~Mei\orcid{0000-0002-2849-559X}\inst{\ref{aff74},\ref{aff75}}
\and M.~Meneghetti\orcid{0000-0003-1225-7084}\inst{\ref{aff8},\ref{aff9}}
\and E.~Merlin\orcid{0000-0001-6870-8900}\inst{\ref{aff10}}
\and G.~Meylan\orcid{0000-0001-6503-0209}\inst{\ref{aff76}}
\and P.~Monaco\orcid{0000-0003-2083-7564}\inst{\ref{aff77},\ref{aff11},\ref{aff78},\ref{aff12}}
\and A.~Mora\orcid{0000-0002-1922-8529}\inst{\ref{aff79}}
\and M.~Moresco\orcid{0000-0002-7616-7136}\inst{\ref{aff72},\ref{aff8}}
\and C.~Moretti\orcid{0000-0003-3314-8936}\inst{\ref{aff11},\ref{aff12},\ref{aff78}}
\and L.~Moscardini\orcid{0000-0002-3473-6716}\inst{\ref{aff72},\ref{aff8},\ref{aff9}}
\and R.~Nakajima\orcid{0009-0009-1213-7040}\inst{\ref{aff70}}
\and C.~Neissner\orcid{0000-0001-8524-4968}\inst{\ref{aff80},\ref{aff26}}
\and S.-M.~Niemi\orcid{0009-0005-0247-0086}\inst{\ref{aff81}}
\and C.~Padilla\orcid{0000-0001-7951-0166}\inst{\ref{aff80}}
\and S.~Paltani\orcid{0000-0002-8108-9179}\inst{\ref{aff42}}
\and F.~Pasian\orcid{0000-0002-4869-3227}\inst{\ref{aff11}}
\and W.~J.~Percival\orcid{0000-0002-0644-5727}\inst{\ref{aff82},\ref{aff83},\ref{aff84}}
\and V.~Pettorino\orcid{0000-0002-4203-9320}\inst{\ref{aff81}}
\and G.~Polenta\orcid{0000-0003-4067-9196}\inst{\ref{aff85}}
\and M.~Poncet\inst{\ref{aff86}}
\and L.~A.~Popa\inst{\ref{aff87}}
\and F.~Raison\orcid{0000-0002-7819-6918}\inst{\ref{aff47}}
\and A.~Renzi\orcid{0000-0001-9856-1970}\inst{\ref{aff88},\ref{aff45},\ref{aff8}}
\and J.~Rhodes\orcid{0000-0002-4485-8549}\inst{\ref{aff57}}
\and G.~Riccio\inst{\ref{aff16}}
\and I.~Risso\orcid{0000-0003-2525-7761}\inst{\ref{aff13},\ref{aff14},\ref{aff6}}
\and F.~Rizzo\orcid{0000-0002-9407-585X}\inst{\ref{aff11}}
\and E.~Romelli\orcid{0000-0003-3069-9222}\inst{\ref{aff11}}
\and M.~Roncarelli\orcid{0000-0001-9587-7822}\inst{\ref{aff8}}
\and B.~Rusholme\orcid{0000-0001-7648-4142}\inst{\ref{aff56}}
\and R.~Saglia\orcid{0000-0003-0378-7032}\inst{\ref{aff48},\ref{aff47}}
\and Z.~Sakr\orcid{0000-0002-4823-3757}\inst{\ref{aff89},\ref{aff90},\ref{aff91}}
\and D.~Sapone\orcid{0000-0001-7089-4503}\inst{\ref{aff92}}
\and B.~Sartoris\orcid{0000-0003-1337-5269}\inst{\ref{aff93}}
\and M.~Schirmer\orcid{0000-0003-2568-9994}\inst{\ref{aff61}}
\and P.~Schneider\orcid{0000-0001-8561-2679}\inst{\ref{aff70}}
\and M.~Scodeggio\inst{\ref{aff24}}
\and A.~Secroun\orcid{0000-0003-0505-3710}\inst{\ref{aff46}}
\and E.~Sihvola\orcid{0000-0003-1804-7715}\inst{\ref{aff64},\ref{aff65}}
\and P.~Simon\inst{\ref{aff70}}
\and C.~Sirignano\orcid{0000-0002-0995-7146}\inst{\ref{aff88},\ref{aff45}}
\and G.~Sirri\orcid{0000-0003-2626-2853}\inst{\ref{aff9}}
\and L.~Stanco\orcid{0000-0002-9706-5104}\inst{\ref{aff45}}
\and P.~Tallada-Cresp\'{i}\orcid{0000-0002-1336-8328}\inst{\ref{aff25},\ref{aff26}}
\and A.~N.~Taylor\inst{\ref{aff31}}
\and H.~I.~Teplitz\orcid{0000-0002-7064-5424}\inst{\ref{aff94}}
\and I.~Tereno\orcid{0000-0002-4537-6218}\inst{\ref{aff40},\ref{aff41}}
\and S.~Toft\orcid{0000-0003-3631-7176}\inst{\ref{aff60},\ref{aff95}}
\and R.~Toledo-Moreo\orcid{0000-0002-2997-4859}\inst{\ref{aff96}}
\and F.~Torradeflot\orcid{0000-0003-1160-1517}\inst{\ref{aff26},\ref{aff25}}
\and A.~Tsyganov\inst{\ref{aff97}}
\and I.~Tutusaus\orcid{0000-0002-3199-0399}\inst{\ref{aff98},\ref{aff99},\ref{aff90}}
\and J.~Valiviita\orcid{0000-0001-6225-3693}\inst{\ref{aff64},\ref{aff65}}
\and T.~Vassallo\orcid{0000-0001-6512-6358}\inst{\ref{aff11},\ref{aff52}}
\and A.~Veropalumbo\orcid{0000-0003-2387-1194}\inst{\ref{aff6},\ref{aff14},\ref{aff13}}
\and D.~Vibert\orcid{0009-0008-0607-631X}\inst{\ref{aff67}}
\and Y.~Wang\orcid{0000-0002-4749-2984}\inst{\ref{aff56}}
\and J.~Weller\orcid{0000-0002-8282-2010}\inst{\ref{aff48},\ref{aff47}}
\and A.~Zacchei\orcid{0000-0003-0396-1192}\inst{\ref{aff11},\ref{aff12}}
\and G.~Zamorani\orcid{0000-0002-2318-301X}\inst{\ref{aff8}}
\and F.~M.~Zerbi\orcid{0000-0002-9996-973X}\inst{\ref{aff6}}
\and E.~Zucca\orcid{0000-0002-5845-8132}\inst{\ref{aff8}}
\and J.~Garc\'ia-Bellido\orcid{0000-0002-9370-8360}\inst{\ref{aff89}}
\and C.~M.~Gutierrez\orcid{0000-0001-7854-783X}\inst{\ref{aff30},\ref{aff100}}
\and K.~Tanidis\orcid{0000-0001-9843-5130}\inst{\ref{aff101}}
\and D.~Scott\orcid{0000-0002-6878-9840}\inst{\ref{aff102}}}
										   
%%%% please do not edit the affiliation list -- contact ECEB Bureau for changes
\institute{California Institute of Technology, 1200 E California Blvd, Pasadena, CA 91125, USA\label{aff1}
\and
The Observatories of the Carnegie Institution for Science, 813 Santa Barbara Street, Pasadena, CA 91101, USA\label{aff2}
\and
Kavli Institute for Particle Astrophysics \& Cosmology (KIPAC), Stanford University, Stanford, CA 94305, USA\label{aff3}
\and
University of Southern California, 3551 Trousdale Parkway, Los Angeles, CA 90089, USA\label{aff4}
\and
ESAC/ESA, Camino Bajo del Castillo, s/n., Urb. Villafranca del Castillo, 28692 Villanueva de la Ca\~nada, Madrid, Spain\label{aff5}
\and
INAF-Osservatorio Astronomico di Brera, Via Brera 28, 20122 Milano, Italy\label{aff6}
\and
Dipartimento di Fisica e Astronomia, Universit\`a di Bologna, Via Gobetti 93/2, 40129 Bologna, Italy\label{aff7}
\and
INAF-Osservatorio di Astrofisica e Scienza dello Spazio di Bologna, Via Piero Gobetti 93/3, 40129 Bologna, Italy\label{aff8}
\and
INFN-Sezione di Bologna, Viale Berti Pichat 6/2, 40127 Bologna, Italy\label{aff9}
\and
INAF-Osservatorio Astronomico di Padova, Via dell'Osservatorio 5, 35122 Padova, Italy\label{aff10}
\and
INAF-Osservatorio Astronomico di Trieste, Via G. B. Tiepolo 11, 34143 Trieste, Italy\label{aff11}
\and
IFPU, Institute for Fundamental Physics of the Universe, via Beirut 2, 34151 Trieste, Italy\label{aff12}
\and
Dipartimento di Fisica, Universit\`a di Genova, Via Dodecaneso 33, 16146, Genova, Italy\label{aff13}
\and
INFN-Sezione di Genova, Via Dodecaneso 33, 16146, Genova, Italy\label{aff14}
\and
Department of Physics "E. Pancini", University Federico II, Via Cinthia 6, 80126, Napoli, Italy\label{aff15}
\and
INAF-Osservatorio Astronomico di Capodimonte, Via Moiariello 16, 80131 Napoli, Italy\label{aff16}
\and
European Southern Observatory, Karl-Schwarzschild-Str.~2, 85748 Garching, Germany\label{aff17}
\and
Instituto de Astrof\'isica e Ci\^encias do Espa\c{c}o, Universidade do Porto, CAUP, Rua das Estrelas, PT4150-762 Porto, Portugal\label{aff18}
\and
Faculdade de Ci\^encias da Universidade do Porto, Rua do Campo de Alegre, 4150-007 Porto, Portugal\label{aff19}
\and
Dipartimento di Fisica, Universit\`a degli Studi di Torino, Via P. Giuria 1, 10125 Torino, Italy\label{aff20}
\and
INFN-Sezione di Torino, Via P. Giuria 1, 10125 Torino, Italy\label{aff21}
\and
INAF-Osservatorio Astrofisico di Torino, Via Osservatorio 20, 10025 Pino Torinese (TO), Italy\label{aff22}
\and
Leiden Observatory, Leiden University, Einsteinweg 55, 2333 CC Leiden, The Netherlands\label{aff23}
\and
INAF-IASF Milano, Via Alfonso Corti 12, 20133 Milano, Italy\label{aff24}
\and
Centro de Investigaciones Energ\'eticas, Medioambientales y Tecnol\'ogicas (CIEMAT), Avenida Complutense 40, 28040 Madrid, Spain\label{aff25}
\and
Port d'Informaci\'{o} Cient\'{i}fica, Campus UAB, C. Albareda s/n, 08193 Bellaterra (Barcelona), Spain\label{aff26}
\and
INAF-Osservatorio Astronomico di Roma, Via Frascati 33, 00078 Monteporzio Catone, Italy\label{aff27}
\and
INFN -- Sezione di Napoli, Via Cinthia 6, 80126, Napoli, Italy\label{aff28}
\and
Dipartimento di Fisica e Astronomia "Augusto Righi" - Alma Mater Studiorum Universit\`a di Bologna, Viale Berti Pichat 6/2, 40127 Bologna, Italy\label{aff29}
\and
Instituto de Astrof\'{\i}sica de Canarias, E-38205 La Laguna, Tenerife, Spain\label{aff30}
\and
Institute for Astronomy, University of Edinburgh, Royal Observatory, Blackford Hill, Edinburgh EH9 3HJ, UK\label{aff31}
\and
Jodrell Bank Centre for Astrophysics, Department of Physics and Astronomy, University of Manchester, Oxford Road, Manchester M13 9PL, UK\label{aff32}
\and
European Space Agency/ESRIN, Largo Galileo Galilei 1, 00044 Frascati, Roma, Italy\label{aff33}
\and
Universit\'e Lyon 1, CNRS/IN2P3, IP2I Lyon, Villeurbanne, France\label{aff34}
\and
Institut de Ci\`{e}ncies del Cosmos (ICCUB), Universitat de Barcelona (IEEC-UB), Mart\'{i} i Franqu\`{e}s 1, 08028 Barcelona, Spain\label{aff35}
\and
Instituci\'o Catalana de Recerca i Estudis Avan\c{c}ats (ICREA), Passeig de Llu\'{\i}s Companys 23, 08010 Barcelona, Spain\label{aff36}
\and
Institut de Ciencies de l'Espai (IEEC-CSIC), Campus UAB, Carrer de Can Magrans, s/n Cerdanyola del Vall\'es, 08193 Barcelona, Spain\label{aff37}
\and
Universit\'e Lyon 1, CNRS/IN2P3, IUF, IP2I Lyon, Villeurbanne, France \label{aff38}
\and
Mullard Space Science Laboratory, University College London, Holmbury St Mary, Dorking, Surrey RH5 6NT, UK\label{aff39}
\and
Departamento de F\'isica, Faculdade de Ci\^encias, Universidade de Lisboa, Edif\'icio C8, Campo Grande, PT1749-016 Lisboa, Portugal\label{aff40}
\and
Instituto de Astrof\'isica e Ci\^encias do Espa\c{c}o, Faculdade de Ci\^encias, Universidade de Lisboa, Campo Grande, 1749-016 Lisboa, Portugal\label{aff41}
\and
Department of Astronomy, University of Geneva, ch. d'Ecogia 16, 1290 Versoix, Switzerland\label{aff42}
\and
Universit\'e Paris-Saclay, CNRS, Institut d'astrophysique spatiale, 91405, Orsay, France\label{aff43}
\and
Institut universitaire de France (IUF), 1 rue Descartes, 75231 PARIS CEDEX 05, France\label{aff44}
\and
INFN-Padova, Via Marzolo 8, 35131 Padova, Italy\label{aff45}
\and
Aix-Marseille Universit\'e, CNRS/IN2P3, CPPM, Marseille, France\label{aff46}
\and
Max Planck Institute for Extraterrestrial Physics, Giessenbachstr. 1, 85748 Garching, Germany\label{aff47}
\and
Universit\"ats-Sternwarte M\"unchen, Fakult\"at f\"ur Physik, Ludwig-Maximilians-Universit\"at M\"unchen, Scheinerstr.~1, 81679 M\"unchen, Germany\label{aff48}
\and
INAF-Istituto di Astrofisica e Planetologia Spaziali, via del Fosso del Cavaliere, 100, 00100 Roma, Italy\label{aff49}
\and
School of Physics, HH Wills Physics Laboratory, University of Bristol, Tyndall Avenue, Bristol, BS8 1TL, UK\label{aff50}
\and
Department of Physics, University of Oxford, Keble Road, Oxford OX1 3RH, UK\label{aff51}
\and
University Observatory, LMU Faculty of Physics, Scheinerstr.~1, 81679 Munich, Germany\label{aff52}
\and
Dipartimento di Fisica "Aldo Pontremoli", Universit\`a degli Studi di Milano, Via Celoria 16, 20133 Milano, Italy\label{aff53}
\and
INFN-Sezione di Milano, Via Celoria 16, 20133 Milano, Italy\label{aff54}
\and
Institute of Theoretical Astrophysics, University of Oslo, P.O. Box 1029 Blindern, 0315 Oslo, Norway\label{aff55}
\and
Caltech/IPAC, 1200 E. California Blvd., Pasadena, CA 91125, USA\label{aff56}
\and
Jet Propulsion Laboratory, California Institute of Technology, 4800 Oak Grove Drive, Pasadena, CA, 91109, USA\label{aff57}
\and
Felix Hormuth Engineering, Goethestr. 17, 69181 Leimen, Germany\label{aff58}
\and
Technical University of Denmark, Elektrovej 327, 2800 Kgs. Lyngby, Denmark\label{aff59}
\and
Cosmic Dawn Center (DAWN)\label{aff60}
\and
Max-Planck-Institut f\"ur Astronomie, K\"onigstuhl 17, 69117 Heidelberg, Germany\label{aff61}
\and
NASA Goddard Space Flight Center, Greenbelt, MD 20771, USA\label{aff62}
\and
Universit\'e de Gen\`eve, D\'epartement de Physique Th\'eorique and Centre for Astroparticle Physics, 24 quai Ernest-Ansermet, CH-1211 Gen\`eve 4, Switzerland\label{aff63}
\and
Department of Physics, P.O. Box 64, University of Helsinki, 00014 Helsinki, Finland\label{aff64}
\and
Helsinki Institute of Physics, Gustaf H{\"a}llstr{\"o}min katu 2, University of Helsinki, 00014 Helsinki, Finland\label{aff65}
\and
Laboratoire d'etude de l'Univers et des phenomenes eXtremes, Observatoire de Paris, Universit\'e PSL, Sorbonne Universit\'e, CNRS, 92190 Meudon, France\label{aff66}
\and
Aix-Marseille Universit\'e, CNRS, CNES, LAM, Marseille, France\label{aff67}
\and
SKAO, Jodrell Bank, Lower Withington, Macclesfield SK11 9FT, UK\label{aff68}
\and
Centre de Calcul de l'IN2P3/CNRS, 21 avenue Pierre de Coubertin 69627 Villeurbanne Cedex, France\label{aff69}
\and
Universit\"at Bonn, Argelander-Institut f\"ur Astronomie, Auf dem H\"ugel 71, 53121 Bonn, Germany\label{aff70}
\and
INFN-Sezione di Roma, Piazzale Aldo Moro, 2 - c/o Dipartimento di Fisica, Edificio G. Marconi, 00185 Roma, Italy\label{aff71}
\and
Dipartimento di Fisica e Astronomia "Augusto Righi" - Alma Mater Studiorum Universit\`a di Bologna, via Piero Gobetti 93/2, 40129 Bologna, Italy\label{aff72}
\and
Department of Physics, Institute for Computational Cosmology, Durham University, South Road, Durham, DH1 3LE, UK\label{aff73}
\and
Universit\'e Paris Cit\'e, CNRS, Astroparticule et Cosmologie, 75013 Paris, France\label{aff74}
\and
CNRS-UCB International Research Laboratory, Centre Pierre Bin\'etruy, IRL2007, CPB-IN2P3, Berkeley, USA\label{aff75}
\and
Institute of Physics, Laboratory of Astrophysics, Ecole Polytechnique F\'ed\'erale de Lausanne (EPFL), Observatoire de Sauverny, 1290 Versoix, Switzerland\label{aff76}
\and
Dipartimento di Fisica - Sezione di Astronomia, Universit\`a di Trieste, Via Tiepolo 11, 34131 Trieste, Italy\label{aff77}
\and
INFN, Sezione di Trieste, Via Valerio 2, 34127 Trieste TS, Italy\label{aff78}
\and
Telespazio UK S.L. for European Space Agency (ESA), Camino bajo del Castillo, s/n, Urbanizacion Villafranca del Castillo, Villanueva de la Ca\~nada, 28692 Madrid, Spain\label{aff79}
\and
Institut de F\'{i}sica d'Altes Energies (IFAE), The Barcelona Institute of Science and Technology, Campus UAB, 08193 Bellaterra (Barcelona), Spain\label{aff80}
\and
European Space Agency/ESTEC, Keplerlaan 1, 2201 AZ Noordwijk, The Netherlands\label{aff81}
\and
Waterloo Centre for Astrophysics, University of Waterloo, Waterloo, Ontario N2L 3G1, Canada\label{aff82}
\and
Department of Physics and Astronomy, University of Waterloo, Waterloo, Ontario N2L 3G1, Canada\label{aff83}
\and
Perimeter Institute for Theoretical Physics, Waterloo, Ontario N2L 2Y5, Canada\label{aff84}
\and
Space Science Data Center, Italian Space Agency, via del Politecnico snc, 00133 Roma, Italy\label{aff85}
\and
Centre National d'Etudes Spatiales -- Centre spatial de Toulouse, 18 avenue Edouard Belin, 31401 Toulouse Cedex 9, France\label{aff86}
\and
Institute of Space Science, Str. Atomistilor, nr. 409 M\u{a}gurele, Ilfov, 077125, Romania\label{aff87}
\and
Dipartimento di Fisica e Astronomia "G. Galilei", Universit\`a di Padova, Via Marzolo 8, 35131 Padova, Italy\label{aff88}
\and
Instituto de F\'isica Te\'orica UAM-CSIC, Campus de Cantoblanco, 28049 Madrid, Spain\label{aff89}
\and
Institut de Recherche en Astrophysique et Plan\'etologie (IRAP), Universit\'e de Toulouse, CNRS, UPS, CNES, 14 Av. Edouard Belin, 31400 Toulouse, France\label{aff90}
\and
Universit\'e St Joseph; Faculty of Sciences, Beirut, Lebanon\label{aff91}
\and
Departamento de F\'isica, FCFM, Universidad de Chile, Blanco Encalada 2008, Santiago, Chile\label{aff92}
\and
Universit\'e C\^{o}te d'Azur, Observatoire de la C\^{o}te d'Azur, CNRS, Laboratoire Lagrange, Bd de l'Observatoire, CS 34229, 06304 Nice cedex 4, France\label{aff93}
\and
Infrared Processing and Analysis Center, California Institute of Technology, Pasadena, CA 91125, USA\label{aff94}
\and
Niels Bohr Institute, University of Copenhagen, Jagtvej 128, 2200 Copenhagen, Denmark\label{aff95}
\and
Universidad Polit\'ecnica de Cartagena member of European University of Technology EUt+, Departamento de Electronica y Tecnolog\'ia de Computadoras, Plaza del Hospital 1, Cartagena, 30202, Spain\label{aff96}
\and
Centre for Information Technology, University of Groningen, P.O. Box 11044, 9700 CA Groningen, The Netherlands\label{aff97}
\and
Institute of Space Sciences (ICE, CSIC), Campus UAB, Carrer de Can Magrans, s/n, 08193 Barcelona, Spain\label{aff98}
\and
Institut d'Estudis Espacials de Catalunya (IEEC),  Edifici RDIT, Campus UPC, 08860 Castelldefels, Barcelona, Spain\label{aff99}
\and
Universidad de La Laguna, Dpto. Astrof\'\i sica, E-38206 La Laguna, Tenerife, Spain\label{aff100}
\and
Center for Astrophysics and Cosmology, University of Nova Gorica, Nova Gorica, Slovenia\label{aff101}
\and
Department of Physics and Astronomy, University of British Columbia, Vancouver, BC V6T 1Z1, Canada\label{aff102}}

\date{Received; accepted}

\abstract{
We report results from a pipeline to measure radial velocities (RVs) of approximately $2$ million stars down to $\HE\approx 19$ in Euclid Data Release 1 (DR1). RVs are computed by cross-correlating spectra from \Euclid's Near-Infrared Spectrometer and Photometer (NISP) with \texttt{PHOENIX} stellar templates. Comparison with existing RV surveys from {\it Gaia} DR3 and DESI DR1 shows that 50\% (97\%) of stars in the catalogue have an RV error below $35\,{\rm km\,s^{-1}}$ ($45\,{\rm km\,s^{-1}}$). We find a systematic fluctuation in the NISP wavelength solution at the $\pm 20\,{\rm km\,s^{-1}}$ ($\pm 0.1$ nm) level, for which we publish a bias correction. We use our RV catalogue to search for hypervelocity stars (HVSs) on trajectories that are unbound to the Milky Way. We report ground-based follow-up of several sources in the high-velocity tail ($v_{\mathrm{r}} \gtrsim 500\,{\rm km\,s^{-1}}$) and generally find old, metal-poor halo stars on implied retrograde orbits, with velocities below the Galactic escape velocity. We perform simulations of HVSs launched from the Milky Way (MW) and Large Magellanic Cloud (LMC) and apply a mock survey selection function to estimate the number and properties of stars detectable in DR1. Calibrating simulations with discoveries from the HVS Survey, we estimate an upper-bound HVS birth rate of $2\times 10^{-5}\,{\rm yr^{-1}}$ for the MW and $9\times 10^{-6}\,{\rm yr^{-1}}$ for the LMC, predicting up to a few detectable HVSs in the DR1 footprint. Our forecasts suggest that the completed Euclid Wide Survey will find 3--18 HVSs, a significant addition to the roughly 20 currently known unbound stars.}

\keywords{Surveys -- Stars: kinematics and dynamics -- Galaxy: halo -- Techniques: radial velocities -- Methods: data analysis -- catalogues}

\titlerunning{\Euclid\/: Stellar radial velocities in DR1}
\authorrunning{L. Betancourt et al.}

\maketitle

\section{Introduction} 
The \Euclid mission was developed by the European Space Agency (ESA) with the primary goal of mapping the geometry of the dark Universe through measurements of weak gravitational lensing and galaxy clustering \citep{EuclidSkyOverview}. Since its launch in 2023, \Euclid has been surveying the high-latitude sky with its high-resolution optical imager (VIS; \citealt{Cropper16}) and Near-Infrared Spectrometer and Photometer (NISP; \citealt{EuclidSkyNISP}). In its slitless spectroscopy operating mode, NISP simultaneously disperses the light from all objects inside the field of view, allowing for efficient spectroscopic measurement across large swaths of the sky. NISP spectra have moderate resolution ($R \simeq 450$) and broad near-infrared coverage ($0.95 \lesssim \lambda/\mu\mathrm{m} \lesssim 2.02$), allowing \Euclid to measure redshifts of thousands of objects across its field of view ($0.54\,{\rm deg^2}$) in a single pointing. By the end of the nominal mission in 2030, the Euclid Wide Survey (EWS) will obtain grism spectra over $14\,000\,{\rm deg^2}$, or about one third of the sky.

NISP slitless spectroscopy also detects and disperses the light from millions of foreground objects in the Milky Way halo. \Euclid thus produces low-resolution spectra of essentially every star in its footprint. These data have enormous potential to constrain the kinematics and chemistry of the halo \citep{Feltzing_2013}. From 2D grism images, \Euclid's Spectroscopic Instrument and Data Reduction (SIR) pipeline extracts calibrated 1D spectra for each resolved source \citep{Q1-TP006,DR1-TP024}; see also Euclid Collaboration: Scodeggio et al., in prep.. Data Release 1 (DR1; \citealt{DR1cite}) of the mission covers 1900\,deg$^2$ of the halo sky and contains extracted 1D spectra for roughly $5$ million stars classified by the \Euclid Photometric-redshift (PHZ) processing function \citep{Q1-TP005} and with relatively bright magnitudes, $\HE < 19$. Comparison of \Euclid spectra with stellar templates can measure their heliocentric radial velocity (RV), as well as estimate stellar parameters ($T_{\rm eff}$, $\log g$, and [M/H]; e.g. Patil et al. in prep.). Although the relatively low resolution of the spectra limits their utility for science cases where precise RVs are required, the spectra are well-suited for measuring bulk stellar kinematics and for identifying extreme-velocity outliers.

Over the last two decades, several wide-field spectroscopic surveys have obtained spectra of large numbers of stars at high latitude, enabling detailed studies of the halo's stellar populations and kinematics. Data Release 3 (DR3) of the {\it Gaia} mission produced RVs for $\sim34$ million stars and the fourth data release (DR4) will likely increase this \citep{Katz_2023}. The trade-off of {\it Gaia}'s all-sky coverage is its relatively shallow depth, since the RVS pipeline only measures RVs for relatively bright targets ($G_{\rm RVS} \lesssim 14$ in DR3, and $G_{\rm RVS} \lesssim 16$ in DR4; \citealt{Katz_2023}). \cite{Verberne:2024} extended this catalogue to fainter magnitudes using {\it Gaia} XP spectra, measuring RVs for sources down to $G=17.65$ at a lower precision of about $300\,{\rm km\,s^{-1}}$. However, the large RV uncertainty increases the probability of contamination, particularly when searching for extreme-velocity outliers in the tails of the distribution.

Data Release 1 from the Dark Energy Spectroscopic Instrument (DESI) measured RVs for $4$ million stars down to $G=21$, making it the largest multiplexed stellar spectroscopic survey to date \citep{Koposov:2026}. These data have enabled investigations of a variety of halo science questions (e.g., \citealt{Bystrom:2025,Kim:2025}). While DESI measures RVs much fainter than {\it Gaia}, it provides these only for a selected subset of stars. DESI is also limited to coverage in the northern sky. Other spectroscopic surveys targeting halo stars, such as SDSS/SEGUE \citep{SEGUE}, H3 \citep{H3_survey}, SDSS-5 MWM \citep{SDSS-V,SDSS_MWM}, and LAMOST \citep{LAMOST}, have measured spectra for millions of stars across the Galactic halo. Since all of these are multiplexed fibre surveys, they only obtain spectra for specifically targeted sources.

\Euclid is uniquely positioned among spectroscopic surveys, since it offers both large area coverage ($14\,000\,{\rm deg^2}$ by completion of the mission) and comprehensive spectroscopic measurement due to its slitless operating mode. We show in this work that RVs derived from NISP spectra can achieve a precision of at least $30\,{\rm km\,s^{-1}}$. Given their modest resolution, \Euclid spectra are particularly well suited for selecting stars with extreme velocities, such as hypervelocity stars. The first hypervelocity star (HVS) was discovered serendipitously from targeted follow-up observations of photometrically-selected blue horizontal branch stars in the halo \citep{Brown_2005}. With a heliocentric RV of $(853\pm 12)\,{\rm km\,s^{-1}}$, HVS1 is significantly unbound from the Milky Way (MW). Such a high velocity can be explained by tidal disruption of a binary by a supermassive black hole, as first predicted by \cite{Hills_1988}. Under the Hills mechanism, one star is captured onto an eccentric orbit and the other is ejected at velocities that can reach several thousand km\,s$^{-1}$. Since the discovery of HVS1, the search for a statistical sample has expanded to several large spectroscopic surveys. The most comprehensive survey to date, the HVS Survey, identified 21 unbound HVSs selected via SDSS photometry at distances of 50--100\,kpc \citep{Brown_2014}. Subsequent spectroscopic searches using LAMOST \citep{Zheng_2014,Huang:2017}, DESI \citep{Cavieres_2026}, and other facilities uncovered several additional HVS candidates. Perhaps the most compelling HVS discovered yet is S5-HVS1, a nearby A-type star with an inferred Galactic rest frame velocity of about $1700\,{\rm km\,s^{-1}}$, and an ejection trajectory that points unambiguously back to the Galactic centre (GC; \citealt{Koposov:2020}). 

Another notable mechanism for launching stars at high velocities is the thermonuclear explosion of a white dwarf (WD) in a close binary, which can eject its companion at velocities $\gtrsim 1000\,{\rm km\,s^{-1}}$. Recent astrometric and spectroscopic searches have discovered several such high-velocity runaways \citep{Shen_2018_Gaia,El-Badry_2023,El-Badry_2026}. Most are classified as D$^6$ stars, proposed to be the products of `dynamically driven, double-degenerate, double-detonation' supernovae (SNe; \citealt{Shen_2018_D6}). Related candidates include lower-velocity objects (around $600\,{\rm km\,s^{-1}}$) associated with other thermonuclear supernova (SN Ia) channels; LP 40-365 stars are proposed to be the surviving primaries of failed SN explosions (e.g., \citealt{Vennes_2017,Raddi_2019,Bhat_2026}), while runaway helium stars are likely ejected donors from WD + helium star binaries, whose wider separations imply slower orbital velocities than in double-degenerate systems (e.g., \citealt{Geier_2015}). Current evolutionary models that best match the observed population imply a D$^6$ birth rate of a few percent of the Galactic SN Ia rate ($\mathcal{R}_{\rm Ia} \approx 5\times 10^{-3}\,{\rm yr^{-1}}$; e.g., \citealt{Maoz_2017,Shen_2025,El-Badry_2026}). While this is comparable to the inferred HVS rate ($10^{-6}$--$10^{-4}\,{\rm yr^{-1}}$; \citealt{Zhang_2013,Brown_2015}), D$^6$ stars are intrinsically faint and are less common in magnitude-limited samples than stars ejected by the Hills mechanism.

This paper describes a pipeline developed to measure RVs for approximately 2 million stars with NISP spectra released in DR1. We use the results of our pipeline to study several sources in the high-velocity tail, which could be halo stars \citep{Katz_2025}, supernova runaways \citep{Blaauw:1961}, dynamical cluster runaways \citep{Leonard:1991}, or hypervelocity stars ejected by an intermediate-mass or supermassive black hole \citep{Hills_1988,Yu_2003}. We describe the design and implementation of the pipeline, including source selection, RV measurement, and quality cuts, in Sect.~\ref{pipeline}. We present the results of the pipeline and compare its performance to existing RV surveys from {\it Gaia} and DESI in Sect.~\ref{results}. We discuss follow-up spectroscopy for several high-velocity candidates in Sect.~\ref{follow-up}. In Sect.~\ref{detectability}, we use simulations to predict the number and properties of HVSs detectable with \Euclid. We summarize our results in Sect.~\ref{summary}.

\section{Radial velocity pipeline}\label{pipeline}

\subsection{DR1 query}\label{query}
We query point sources from the MER processing function \citep{Q1-TP004} which merges calibrated images from VIS and NISP to produce a catalogue of both resolved and unresolved objects. The relevant table is \verb|catalogue.mer_catalogue_wide_survey| in DR1. We use red-grism spectra from the EWS. Extending the RV pipeline to blue-grism spectra in the Euclid Deep Fields would provide access to additional stellar absorption features and is left for future work. We keep sources with NISP spectra by joining with the \verb|sedm.spectra_source| table, produced by the SIR pipeline \citep{Q1-TP006}, and the {\it Gaia} DR3 \texttt{gaia\_source} table. We use the following ADQL query for this selection:
\begin{lstlisting}[language=SQL, basicstyle=\small\ttfamily, breaklines=true, escapeinside={(*@}{@*)}]
SELECT *
FROM catalogue.mer_catalogue_wide_survey AS m
JOIN catalogue.phz_classification_wide USING 
    (object_id)
JOIN dr1.spectra_source AS s
    ON s.source_id = m.object_id
WHERE
    gaia_id IS NOT NULL
    AND (
        NULLIF(point_like_prob,'NaN') > 0.9 OR
        phz_classification = 1
    )
    AND flux_detection_total > 50(*@.@*)
\end{lstlisting}
We join with \verb|catalogue.phz_classification_wide| to apply star/galaxy separation flags from the \Euclid PHZ processing pipeline \citep{Q1-TP005}. PHZ uses photometry from VIS and NISP to classify a source as a star (+1), galaxy (+2), or quasar (+8). We filter with \texttt{phz\_classification = 1} to select sources classified as stars. We apply the condition \texttt{flux\_detection\_total > 50} to filter out sources with low signal-to-noise ratio (S/N) that lack discernible spectral features for RV fitting; \texttt{flux\_detection\_total > 50} roughly corresponds to the magnitude cut $\HE \lesssim 19$. This query returns 4\,098\,051 \Euclid sources cross-matched with {\it Gaia} DR3. 

\begin{figure}[h!]
    \centering
    \includegraphics[width=\linewidth]{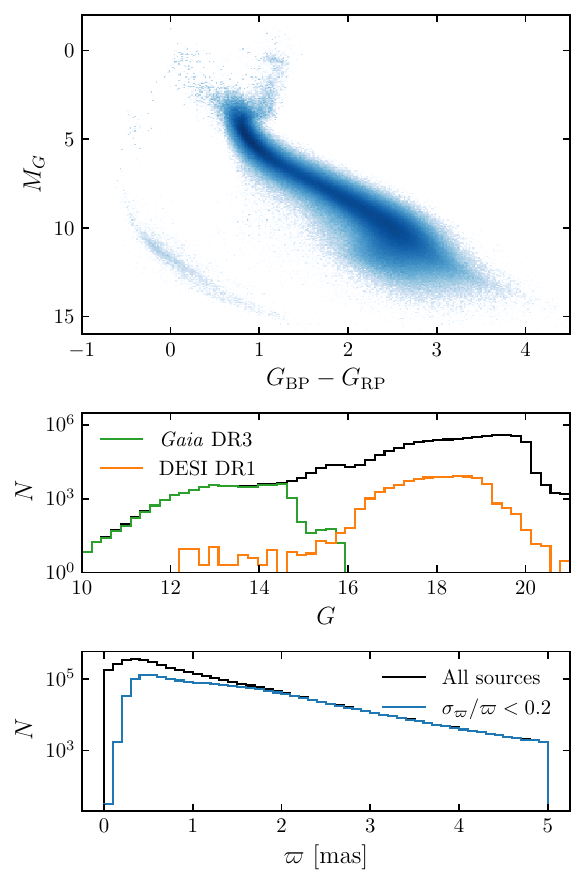}
    \caption{Summary properties of the initial sample of about $4$ million point sources in DR1 cross-matched with {\it Gaia} DR3. The CMD plots all sources that pass a parallax cut $\sigma_\varpi / \varpi < 0.2$, denoted by the blue line in the bottom plot. Black lines denote the full sample without the parallax cut. The green and orange lines are distributions of stars in the DR1 footprint that have measured RVs from {\it Gaia} DR3 or DESI DR1, respectively.}
    \label{fig:summary}
\end{figure}

We plot several basic properties of the initial sample in Fig.~\ref{fig:summary}. The colour--magnitude diagram (CMD) shows only sources with well-constrained parallaxes ($\texttt{parallax\_error}/\texttt{parallax}<0.2$). The vast majority of these sources are cool, red main-sequence stars with $M_* < 1.5\,M_\odot$. Sources with less well constrained parallaxes are preferentially distant and thus more luminous. The initial sample exhibits a broadened main sequence, especially at redder colours, in part because it probes a wide range of metallicities from different stellar populations. Dust reddening contributes a small effect in this sample since the \Euclid footprint lies at high Galactic latitude.

The bottom panels of Fig.~\ref{fig:summary} show that most sources have {\it Gaia} magnitudes in the range $17 < G < 20$. The vast majority have parallaxes $\varpi < 1\,\mathrm{mas}$, suggesting that they lie beyond the Galactic disc and are likely associated with the halo. However, the distribution includes a tail towards larger $\varpi$, corresponding to relatively nearby sources.

Throughout this work, we use $H_{\rm c}$ to denote the combined \Euclid/2MASS $H$-band magnitudes in the AB system, adopting 2MASS photometry at the bright end where \Euclid photometry is affected by saturation. We characterise spectral data quality using two signal-to-noise estimates: $\rm (S/N)_{SIR}$, based on the flux uncertainties supplied by the SIR pipeline, and $\rm (S/N)_{empirical}$, estimated directly from the spectra using DER\_SNR \citep{DER_SNR}. These quantities and the effects of saturation are described in Appendix \ref{appendix_data_quality}.

\subsection{Comparison samples}

We select a sample of reference stars with RVs measured by {\it Gaia} or DESI to evaluate the performance of our RV measurements. The distribution of comparison samples in $G$ magnitude is shown in Fig.~\ref{fig:summary}. Our {\it Gaia} DR3 sample consists of 58\,071 RVs covering the bright magnitudes $G \lesssim 15$. We select sources with RV error less than $10\,{\rm km\,s^{-1}}$ to ensure that noise in the comparison sample is subdominant to \Euclid. To cover the faint end, we select stars from the Value-Added Catalogue (VAC) constructed from DESI DR1 \citep{Koposov:2026}. The VAC has RVs for 70\,647 stars in the DR1 footprint with RV error less than $10\,{\rm km\,s^{-1}}$. We apply the systematic offsets published by \cite{Koposov:2026}, which affect sources in the dark programme. 

\subsection{Cross-correlation with \texttt{PHOENIX} templates}
We run the RV fitting portion of our pipeline directly on ESA Datalabs\footnote{\href{https://euclid.dataspace.esa.int/data-analysis/datalabs}{https://euclid.dataspace.esa.int/data-analysis/datalabs}}, which has direct access to the DR1 data products including extracted 1D spectra. The $\texttt{dr1.spectra\_source}$ table provides the \texttt{file\_name} and $\texttt{file\_path}$ of each 1D spectrum. On ESA Datalabs, these can be combined to load 1D spectra from the internal directory. Spectra are grouped in Flexible Image Transport System (FITS) files organised by tile index, with directory paths of the form:
\begin{align*}
\texttt{/data/euclid/repository\_dr1/DR1/R2/}\\\texttt{SIR\_COMBINED\_SPECTRA/\{tile\_index\}.}
\end{align*}
To prepare for RV fitting, we pseudo-continuum normalise the 1D \Euclid spectra by performing a polynomial fit. The fit is applied to a subset of flux bins to isolate the continuum: First, we exclude flux bins masked by the SIR pipeline; next, we mask pixels with flux values at a standard deviation of $3\sigma$ or more away from the median flux over the entire range. We fit a polynomial of degree five to the resulting masked flux array.

We cross correlate the 1D \Euclid spectra with \texttt{PHOENIX} stellar templates \citep{PHOENIX} and identify the RV as the velocity at the global $\chi ^2$ minimum. We use the $R=10\,000$ spectra with a broad range of metallicities and a solar-scaled abundance pattern. We degrade these to the \Euclid NISP resolution ($R\approx 450$; \citealt{EuclidSkyNISP}) by convolving with a Gaussian kernel. Our grid of templates spans metallicities in the range $-2.0 \leq [\rm Fe/H] \leq 0.5$ and surface gravities $2.5 \leq \log g \leq 6$, each with an interval of 0.5 dex. Effective temperatures range from 2300\,K to 12\,000\,K. We find that the hottest \texttt{PHOENIX} templates perform reasonably well when applied to stars with $T_{\rm eff} > 12\,000\,{\rm K}$, because most stars hotter than this limit have similar near-infrared spectra, dominated by the Paschen and Brackett series, which are only weakly temperature-dependent.

Wavelength solutions of \Euclid spectra are given in the telescope's rest-frame at the second Lagrange point (L2). We report and publish radial velocities corrected to the Solar System barycentre rest-frame. Barycentre corrections are computed using the $\texttt{reference\_observation\_date\_time}$ column provided for each tile index in the $\texttt{dr1.mer\_final\_catalogue}$ table. We use $\texttt{astropy}$'s $\texttt{get\_body\_barycentric\_posvel}$ method to compute the velocity of the L2 point at each observation date, and use this to correct RVs to the barycentric frame.

\subsection{Stage 1 pipeline}\label{section_stage1}
\begin{figure*}
    \centering
    \includegraphics[width=0.9\linewidth]{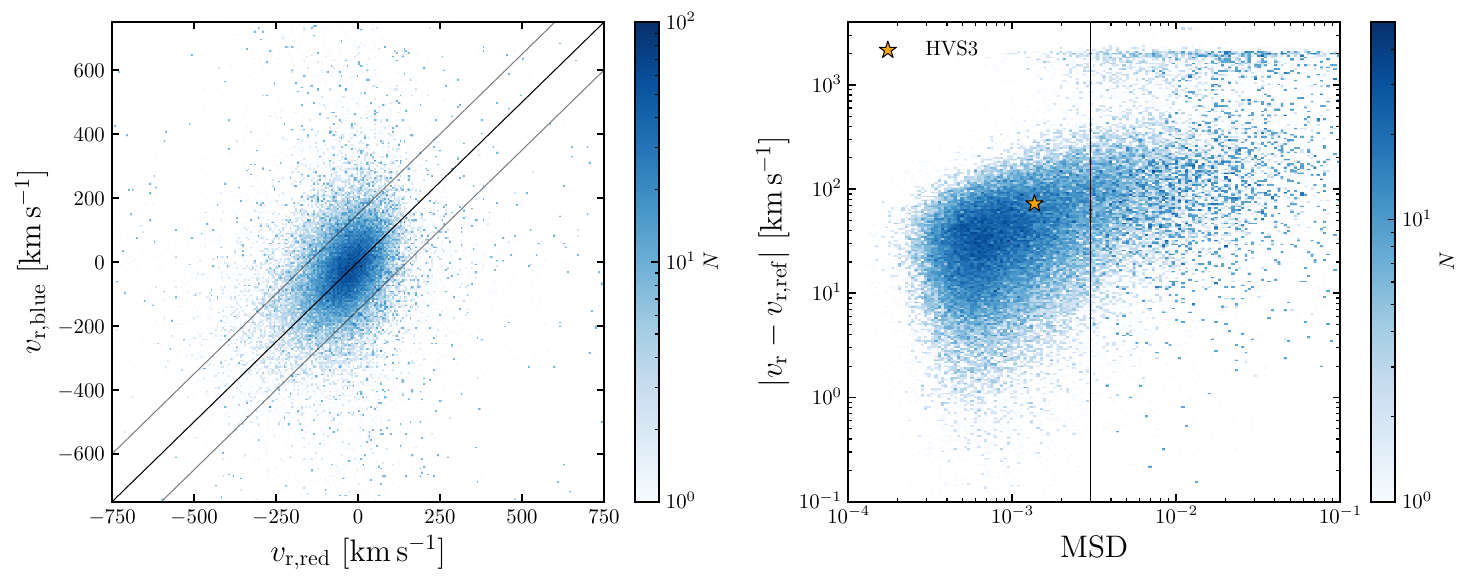}
    \caption{Quality cuts applied to the RV pipeline output. The left plot shows the requirement that the two independent RV fits, $v_{\mathrm{r}, {\rm red}}$ and $v_{\mathrm{r}, {\rm blue}}$, agree to within $150\,{\rm km\,s^{-1}}$. The right plot is the cut on mean squared deviation (MSD), defined in Sect.~\ref{section_stage1}. HVS3 is plotted as a reference star \citep{Edelmann_2005}.}
    \label{fig:stage1}
\end{figure*}
The first RV fitting portion of our pipeline (Stage 1) is applied to the entire set of 4\,098\,051 sources returned by the query. To reduce computational cost, we limit cross-correlation to a single template at a given temperature $T_{\rm eff}$ with solar metallicity $[\rm Fe/H] = 0$ and surface gravity $\log g = 4$. We estimate stellar temperatures from their $G_{\rm BP} - G_{\rm RP}$ colours provided by {\it Gaia}, interpolating on a relation calculated from MIST models for main-sequence stars \citep{MISTModels}. We perform three RV fits on different regions of the spectrum: (1) a blue RV fit on $\lambda < 1.5\,\mu\mathrm{m}$; (2) a red fit on $\lambda \geq 1.5\,\mu\mathrm{m}$; and (3) a joint fit on the entire spectrum. These RV fits help eliminate spurious results as discussed below.

Figure~\ref{fig:stage1} (left) compares RVs measured from the blue and red sides of the spectrum for all sources in the initial sample. We apply a quality cut shown by the diagonal lines, keeping sources that satisfy $|v_{\mathrm{r}, {\rm red}} - v_{\mathrm{r}, {\rm blue}}| < 150\,{\rm km\,s^{-1}}$. This cut is motivated by a conservative estimate of the random RV error for well-behaved sources, which rises to about $75\,{\rm km\,s^{-1}}$ for the faintest hot stars (see Sect.~\ref{section_precision}). We additionally apply a cut on the mean squared deviation ($\rm MSD$) between the best-fit template and the \Euclid spectrum (Fig.~\ref{fig:stage1}, right), defined as
\begin{align*}
    {\rm MSD} = \langle (f_{i,\,\it{Euclid}} - f_{i,\,\rm PHOENIX})^2\rangle \;,
\end{align*}
where $f_i$ denotes normalised flux in pixel $i$. We cut on MSD rather than $\chi^2$ because the SIR pipeline may overestimate flux errors, as suggested by the SIR curve in Fig.~\ref{fig:snr_f_good}. We anchor our cut with HVS3, a B-type hypervelocity star at $G=16.4$, believed to be ejected from the supermassive black hole in the Large Magellanic Cloud (LMC; \citealt{Edelmann_2005,Erkal_2019}). To recover this discovery we cut on $\rm MSD < 3\times 10^{-3}$.

\begin{figure*}
    \centering
     \includegraphics[width=1\linewidth]{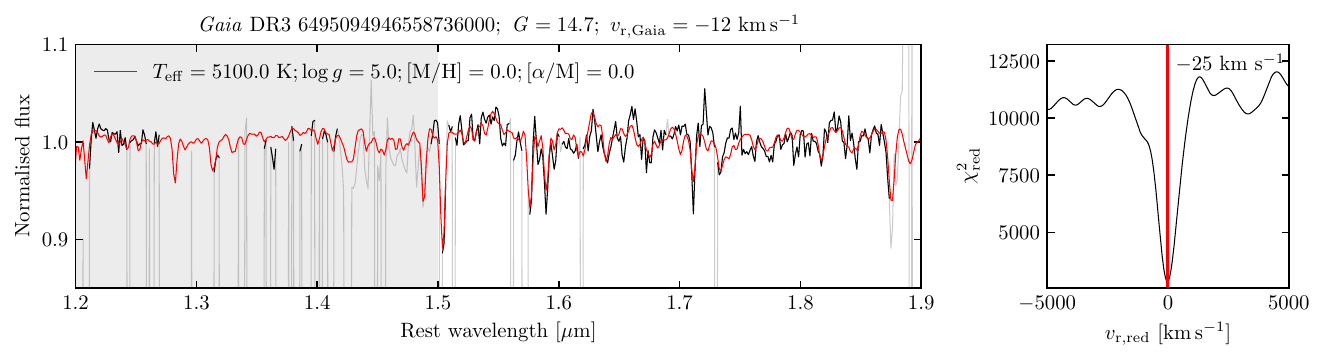}
    \caption{Example RV fit for a \Euclid source with a noisy blue side ($\lambda < 1.5\,\mu\mathrm{m}$) that is almost entirely masked by the SIR pipeline. The grey shaded region denotes the range of wavelengths that are excluded from the $\chi^2$ computation. For this source, Stage 1 of the pipeline yields $v_{\mathrm{r}, {\rm blue}} \approx 510\,{\rm km\,s^{-1}}$ and $v_{\mathrm{r}, {\rm red}} \approx -30\,{\rm km\,s^{-1}}$. The blue RV fit is spurious because almost all pixels are masked, and only the red RV fit is consistent with the reference RV from {\it Gaia}. $v_{\mathrm{r}, {\rm red}}$ is reported as the \Euclid RV of this source.}
    \label{fig:rv_fit_red}
\end{figure*}

Of the 4\,098\,051 sources in the initial sample, we find that 295\,968 have blue-side spectra ($\lambda < 1.5\,\mu\mathrm{m}$) for which more than half of the flux bins are masked by SIR ($N_{\rm masked, blue} > N_{\rm blue}/2$). This is evident from the left panel of Fig.~\ref{fig:stage1}, which has more spread in $v_{\mathrm{r}, {\rm blue}}$ compared to $v_{\mathrm{r}, {\rm red}}$. We show a representative example of one such source in Fig.~\ref{fig:rv_fit_red}. These sources are discarded by the first set of cuts described above, so we recover them with an additional cut on $\rm MSD_{Red} < 3\times 10^{-2}$ computed over wavelengths $\lambda \geq 1.5\,\mu\mathrm{m}$. We only keep those that have less than half of the red pixels masked by SIR, $N_{\rm masked, red} < N_{\rm red}/2$. For the sources that satisfy this cut, we use and report $v_{\mathrm{r}, {\rm red}}$ as opposed to the RV computed from the entire spectrum. Because of the reduced wavelength range, these sources are susceptible to larger RV errors. In the RV catalogue, we include a $\texttt{red\_only}$ flag for these sources (see Appendix \ref{section_RV_Catalog}).

\begin{figure*}
    \centering
    \includegraphics[width=1\linewidth]{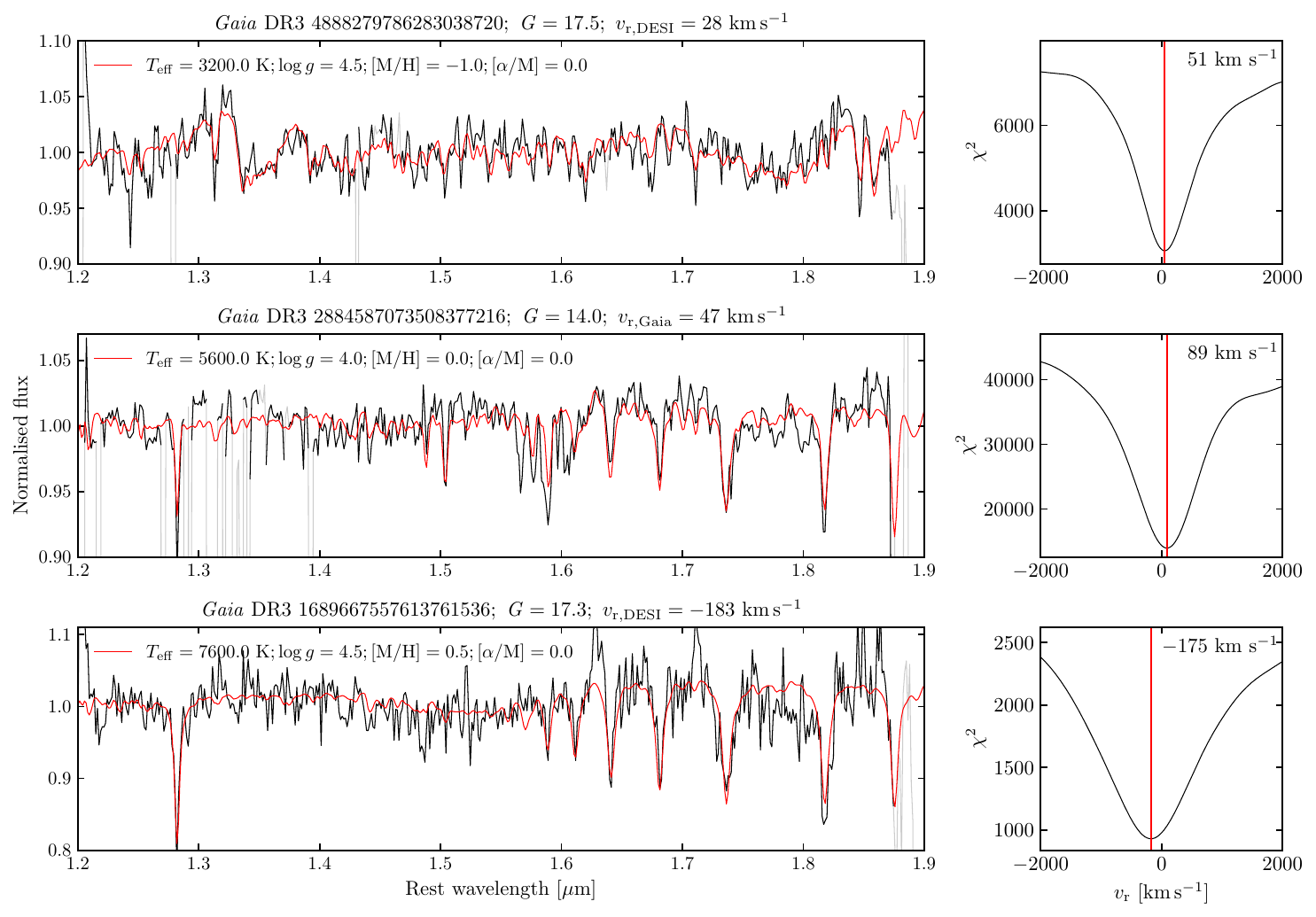}
    \caption{Example RV fits from the pipeline for a typical cool (\emph{top}), warm (\emph{middle}), and hot (\emph{bottom}) star. Grey portions of the spectrum denote bad pixels that are masked by the SIR pipeline and excluded from the $\chi^2$ fit.}
    \label{fig:rv_fits}
\end{figure*}

Figure~\ref{fig:rv_fits} shows \Euclid spectra cross-correlated with \texttt{PHOENIX} templates for a typical cool ($T_{\rm eff} \approx 3400\,{\rm K}$), warm ($T_{\rm eff} \approx 5600\,{\rm K}$), and hot ($T_{\rm eff} \approx 7600\,{\rm K}$) star with $\rm S/N > 30$. Relatively cool stars have spectra dominated by many metal lines. Warmer stars retain some of these metal lines, but their hotter photospheres collisionally excite neutral hydrogen into the $n=3$ and $n=4$ states, producing prominent Paschen and Brackett absorption features, respectively. The hottest star in Fig.~\ref{fig:rv_fits} lacks any prominent metal lines and is dominated by broad hydrogen lines. 

We note that the plotted range in wavelength is narrower than the quoted band of NISP ($0.95\,\mu\mathrm{m} \lesssim \lambda \lesssim 2.02\,\mu\mathrm{m}$), because the edges of the band are entirely masked by the SIR pipeline. We show the template fits that yield the lowest $\chi^2$ across the entire grid of $[\rm Fe/H]$ and $\log g$. These sources have RVs measured by {\it Gaia} or DESI, so we include those for comparison with our results. The high S/N of these stars allows for a good RV fit characterised by an unambiguous $\chi^2$ minimum, where the RV measurement agrees with the reference RV to within $\approx 30\,{\rm km\,s^{-1}}$. We note that the minimum $\chi^2$ tends to be around $\chi^2 \gtrsim 1000$, and dividing by the number of degrees of freedom ($N_{\rm DoF} \approx 500$) gives a reduced $\chi^2$ that varies between 1 and 10 for most fits. While this may formally suggest a poor fit, we argue that the RVs we measure are still reliable, as evidenced by the depth of the minimum in the $\chi^2$ curve, which is consistently several times deeper than the RMS fluctuations at large velocities away from the minimum. Also, the formal requirement that $\chi^2 / N_{\rm DoF} \approx 1$ for a good fit rests on the assumption that the uncertainties are accurate, while Fig.~\ref{fig:snr_f_good} shows that these are likely underestimated. Moreover, residual continuum and template mismatch can contribute to an elevated $\chi^2$. Therefore, we use independent RV measurements from other surveys as an additional assessment of reliability.

\subsection{Stage 2 pipeline: the high-velocity tail}\label{stage2_section}

Stage 1 of the pipeline produces sources with extremely large RVs, $|v_{\mathrm{r}}| > 1000\,{\rm km\,s^{-1}}$, which are mostly spurious. Spurious fits may be caused by bad detector pixels or significant noise due to low S/N. Both effects can produce noise-induced minima in $\chi^2$ that are lower than the minimum corresponding to the star’s true RV, resulting in erroneous RV measurements. The true RV distribution is expected to be sharply peaked near 0 and to decline steeply towards larger velocities (e.g., \citealt{Katz_2023}; see also Fig.~\ref{fig:rv_distribution}). If noise-induced minima are approximately uniformly distributed in RV, as argued by \cite{Katz_2025}, spurious fits should constitute an increasingly large fraction of the sample in the high-velocity tails. Therefore these tails are especially susceptible to contamination and require additional cleaning to produce a pure sample.

To eliminate catastrophic fits among sources with $|v_{\mathrm{r}}| \geq 300\,{\rm km\,s^{-1}}$, we perform a second RV fitting stage, Stage 2, and compare the resulting measurements, $v_{\mathrm{r}, 2}$, with those from Stage 1, $v_{\mathrm{r}, 1}$. Stage 2 uses an expanded grid in velocity ($-5000\,{\rm km\,s^{-1}} \leq v_{\mathrm{r}} \leq 5000\,{\rm km\,s^{-1}}$), metallicity ($-2.0 \leq [\rm M/H] \leq 0.5$), and surface gravity ($2.5 \leq \log g \leq 6$). The motivation for Stage 2 is twofold. First, because spurious fits arise from randomly distributed $\chi^2$ minima, disagreement between $v_{\mathrm{r}, 1}$ and $v_{\mathrm{r}, 2}$ likely indicates an inaccurate measurement. Searching a larger range of RVs and templates increases the probability that a noise-driven $\chi^2$ minimum will be shallower than the minimum corresponding to a source's true RV. Second, applying the expanded template grid to this smaller high-velocity sample yields improved stellar parameters while avoiding the computational cost of applying it to the full catalogue.

\begin{figure}
    \centering
    \includegraphics[width=1\linewidth]{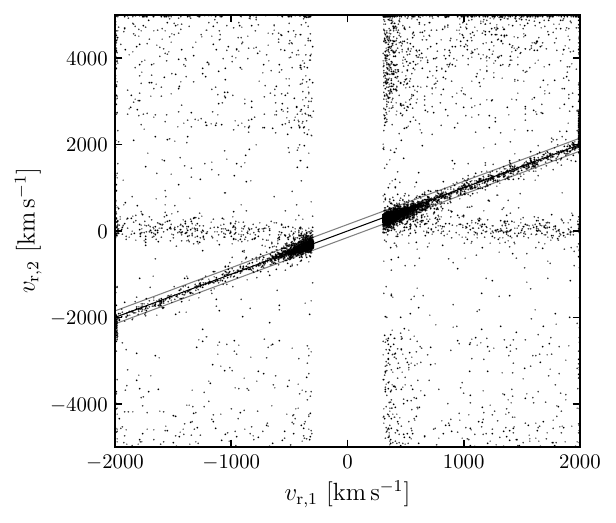}
    \caption{Comparison of RVs measured from Stages 1 and 2. The lack of sources in the middle region is because only those with $v_{\rm r,1}$ are re-fit in Stage 2. Lines show the requirement $|v_{\mathrm{r}, 1} - v_{\mathrm{r}, 2}| < 150\,{\rm km\,s^{-1}}$.}
    \label{fig:stage2}
\end{figure}

We apply Stage 2 to the roughly $20\,000$ sources with $|v_{\mathrm{r}}| \geq 300\,{\rm km\,s^{-1}}$ from Stage 1. The results are shown in Fig.~\ref{fig:stage2}, which compares RVs measured at each stage. We can see that many of the high velocities measured in Stage 1 turn out to be likely outliers as revealed by significantly smaller $|v_{\mathrm{r}, 2}|$. Other sources have $|v_{\mathrm{r}, 2}| \gg |v_{\mathrm{r}, 1}|$; these are cases where Stage 1 and Stage 2 yielded two different noise-driven minima, again indicative of an unstable RV. Keeping sources that satisfy $|v_{\mathrm{r}, 1} - v_{\mathrm{r}, 2}| \leq 150\,{\rm km\,s^{-1}}$, the total number of sources in the high-velocity tail ($|v_{\mathrm{r}}|\geq 300\,{\rm km\,s^{-1}}$) is 14\,431.

We assessed the effects of the larger RV and template grid on sources with good results from Stage 1 by running on a sample of 10\,000 sources with \Euclid RV consistent with measurements from {\it Gaia} and DESI. We found that fewer than 0.5\% of these were discarded in Stage 2, and therefore find that Stage 2 is effective at removing the vast majority of catastrophic fits in the high-velocity tail while keeping good fits.

\section{Results}\label{results}

\subsection{Distribution of RVs}\label{section_RV_distribution}
\begin{figure}
    \centering
    \includegraphics[width=\linewidth]{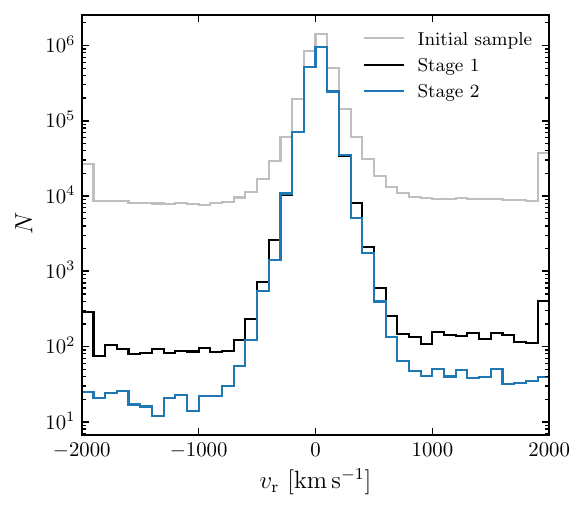}
    \caption{Distribution of RVs in different stages of the pipeline. The grey line is the distribution of all sources in the initial sample with a measured RV. The black line denotes those that pass quality cuts in Stage 1 (see Sect.~\ref{section_stage1}). The blue line shows sources output by Stage 2, where all objects with $|v_{\mathrm{r}}| > 300\,{\rm km\,s^{-1}}$ are refit with an expanded template and RV range (see Sect.~\ref{stage2_section}).}
    \label{fig:rv_distribution}
\end{figure}

\begin{figure*}
    \centering
    \includegraphics[width=\linewidth]{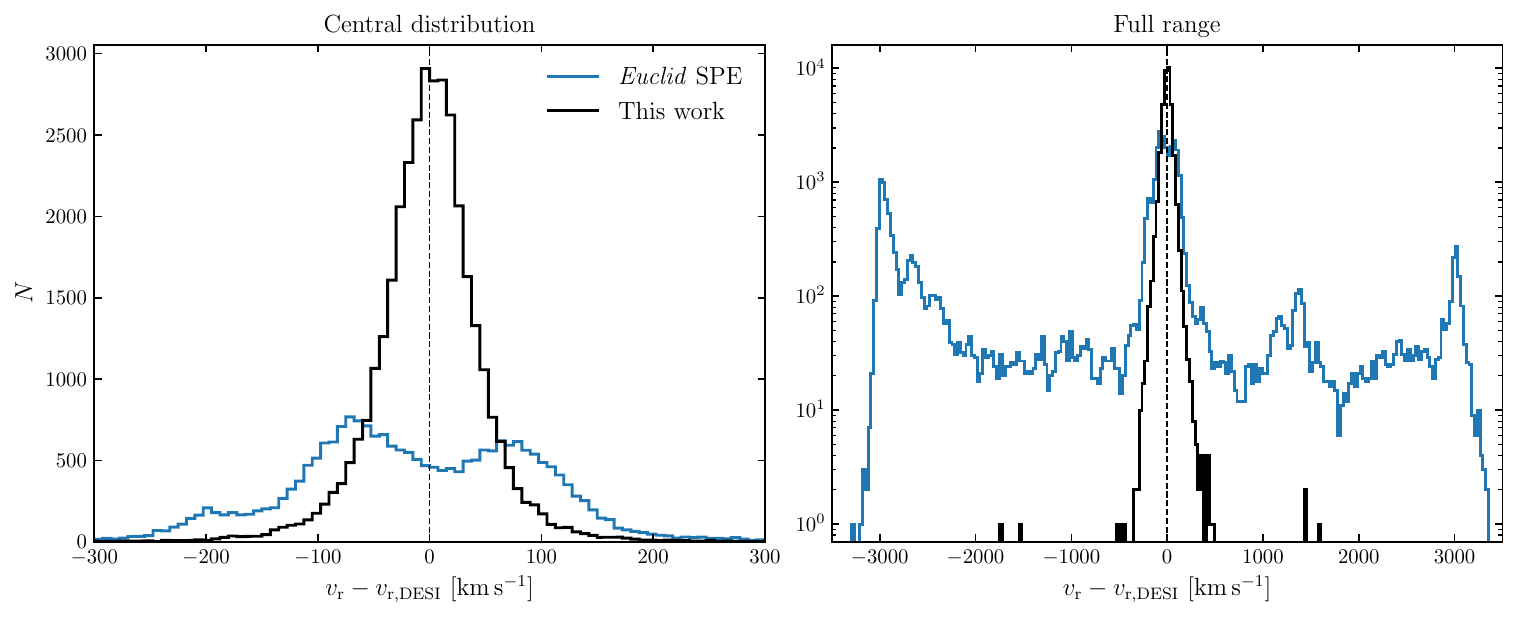}
    \caption{Difference between \Euclid and DESI RVs, comparing this work (black) with RVs measured by the \Euclid SPE pipeline (blue). The SPE RVs have $\sigma_{v_{\mathrm{r}}} = 206\rm\, km\,s^{-1}$, and our pipeline achieves $\sigma_{v_{\mathrm{r}}} = 38\rm\, km\,s^{-1}$ for the sources that overlap with DESI.}
    \label{fig:rv_dist_comparison}
\end{figure*}

We plot the distribution of heliocentric RVs in Fig.~\ref{fig:rv_distribution}. Results from Stage 1 show a sharply peaked distribution around $v_{\mathrm{r}}=0\,{\rm km\,s^{-1}}$, with a tail out to large velocity. As discussed above, these tails are likely dominated by catastrophic fits, which we expect to be uniformly distributed in velocity due to noisy $\chi^2$ minima. Stage 2 appears to be effective at removing the majority of spurious fits, although some false positives likely remain in the distribution. 

The \Euclid SPE pipeline \citep{Q1-TP007,DR1-TP025} measures spectroscopic redshifts from NISP spectra. Stellar RVs are published in DR1 in the \verb|spe_rvel| column of the \verb|spectro_z_spe_star_candidates_wide_survey| catalogue. SPE fits stellar templates over a redshift grid with spacing $\Delta z=10^{-3}$, corresponding to approximately $300\,\mathrm{km\,s^{-1}}$ near $z=0$, and refines the candidate solutions by fitting Gaussian functions to peaks in the redshift
probability distribution.

Figure~\ref{fig:rv_dist_comparison} compares our RVs and the preferred SPE solutions against DESI for a common sample of roughly $35\,000$ stars. Our residual distribution is more sharply concentrated around $v_{\mathrm{r}}-v_{\mathrm{r},\mathrm{DESI}}=0$, whereas the central SPE distribution shows apparent peaks near $\pm80\,\mathrm{km\,s^{-1}}$. The two peaks may be a consequence of the coarse grid used in cross-correlation. The measured RV error using Eq. \eqref{eq:rv_error} is $38\,\mathrm{km\,s^{-1}}$ for our measurements and $206\,\mathrm{km\,s^{-1}}$ for SPE. Our measurements also exhibit substantially weaker extended tails: the fraction with $|\Delta v|>300\,\mathrm{km\,s^{-1}}$ is
$0.09\%$, compared with $36\%$ for SPE. These results demonstrate closer agreement with DESI and a significantly lower fraction of spurious RVs.

\begin{figure}
    \centering
    \includegraphics[width=1\linewidth]{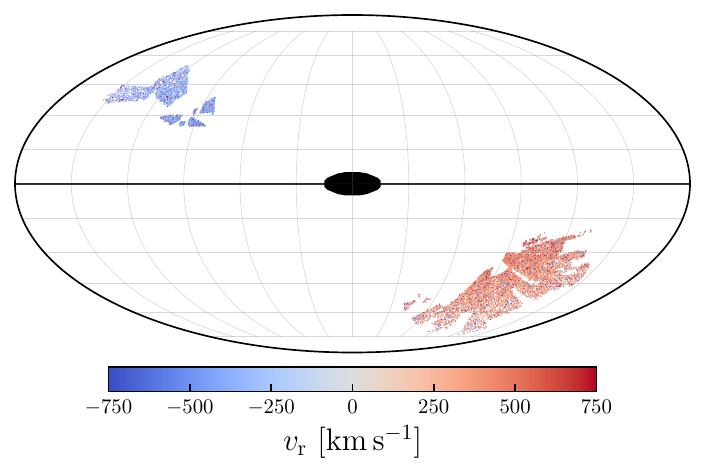}
    \caption{Stage 2 high-velocity candidates with $|v_{\mathrm{r}}| \geq 300\,{\rm km\,s^{-1}}$, plotted in Galactic coordinates. The projection effect of the Sun's motion induces a blueshift for stars at $l < 0$, and a redshift for those at $l > 0$.}
    \label{fig:stage2_galactic}
\end{figure}

Figure~\ref{fig:stage2_galactic} plots sources with $|v_{\mathrm{r}}| \geq 300\,{\rm km\,s^{-1}}$. Stars at positive (negative) Galactic longitude predominantly exhibit negative (positive) heliocentric RVs. Most of these stars are halo stars on eccentric and retrograde orbits, such that the addition of their Galactic velocity, up to about $300\,{\rm km\,s^{-1}}$, and the Sun's prograde orbital motion of around $200\,{\rm km\,s^{-1}}$ \citep{Bovy:2012}, can push their heliocentric RV up to $500\,{\rm km\,s^{-1}}$. This explains why halo stars are a significant contaminant in searches for HVSs, which can have $v_{\mathrm{r}} \gtrsim 500\,{\rm km\,s^{-1}}$. 

\begin{figure*}
    \centering
    \includegraphics[width=\linewidth]{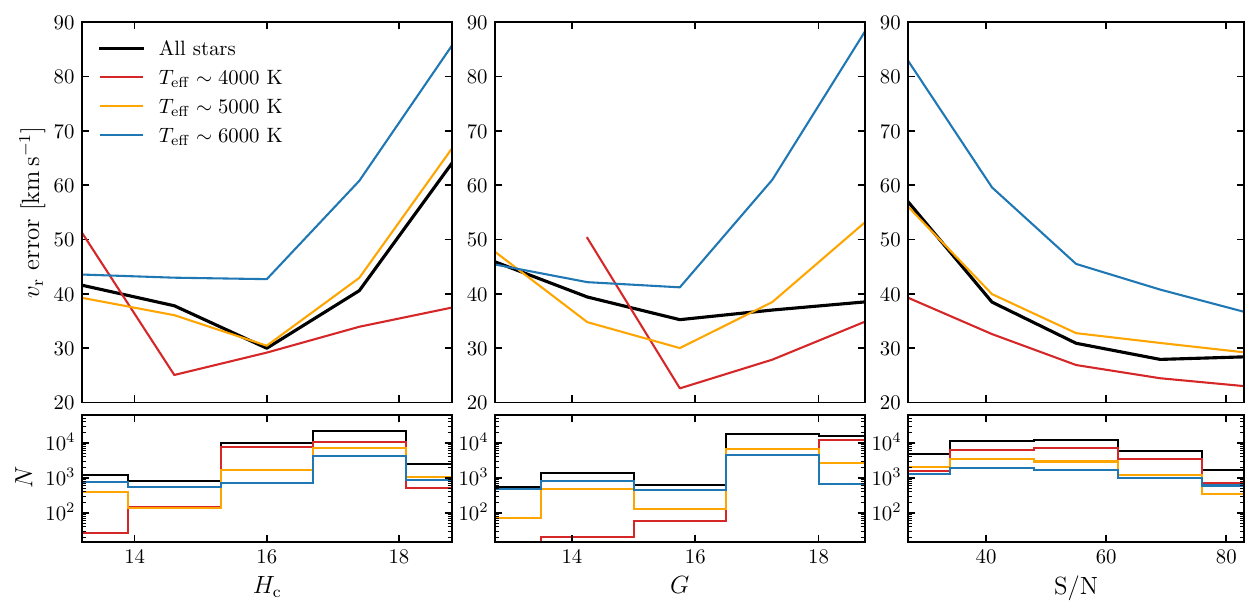}
    \caption{Median absolute deviation versus $H_{\rm c}$ (\emph{left}), $G$ (\emph{middle}), and S/N (\emph{right}). The RV error is defined in Eq.~\eqref{eq:rv_error}. Hotter stars generally exhibit larger uncertainties at fixed S/N, reflecting the fact that their lines are broader. The pipeline yields RVs with typical accuracy of $20$--$40\,{\rm km\,s^{-1}}$ for the majority of stars with $\rm S/N > 40$.}
    \label{fig:rv_precision}
\end{figure*}

\subsection{Radial velocity precision}\label{section_precision}
We report the RV error as
\begin{align}
    \sigma_{v_{\mathrm{r}}} =  1.48\times \operatorname{median}(|v_{\mathrm{r}}-v_{\mathrm{r}, {\rm ref}}|) \;, \label{eq:rv_error}
\end{align}
such that 68\% of sources are within $1\,\sigma$ of the mean. We use the median absolute deviation (MAD) rather than the standard deviation because the latter is more sensitive to a small number of outliers. Figure~\ref{fig:rv_precision} plots RV error as a function of $H_{\rm c}$ and $G$, as well as S/N, for all sources with full spectra (\texttt{red\_only = False}). Reference RVs for faint sources ($G \gtrsim 16$) are obtained from DESI, while those for brighter sources ($G \lesssim 16$) come from {\it Gaia}. At $H_{\rm c} \approx 16$, the RV error reaches a minimum of around $30\,{\rm km\,s^{-1}}$ and increases towards both fainter and brighter magnitudes.

We also find that the RV error is sensitive to the effective temperature of the star. Hotter stars exhibit systematically larger RV uncertainties. This is likely due to broader lines in hotter, massive stars, which have weaker narrow metal lines and stronger broad hydrogen lines.

Figure~\ref{fig:rv_precision} shows that the RV uncertainty rises for sources brighter than $H_{\rm c}\approx 16$. As discussed in Appendix \ref{appendix_data_quality}, this is probably related to a drop in spectral quality for bright sources due to saturation of NISP-P. This is also illustrated in Fig.~\ref{fig:snr_f_good}, which shows that the S/N and fraction of unmasked pixels across the spectrum, $f_{\rm good\ pixels}$, drops brighter than $\HE\approx 16$.

\subsection{Dependence on colour and magnitude}
\begin{figure}
    \centering
    \includegraphics[width=\linewidth]{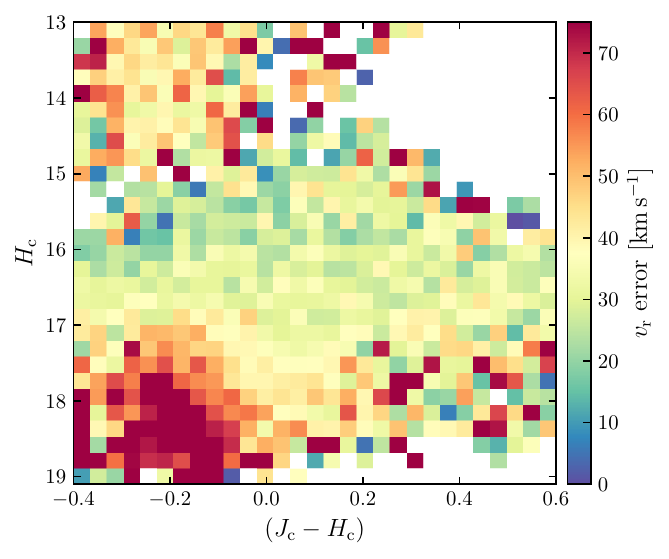}
    \caption{Colour--magnitude diagram in $J_{\rm c}$ and $H_{\rm c}$ for sources with reference RVs from {\it Gaia} or DESI. Here $J_{\rm c}$ and $H_{\rm c}$ are the combined \Euclid and 2MASS magnitudes defined in Appendix~\ref{appendix_data_quality}. Bins are coloured by the RV error computed using Eq.~\eqref{eq:rv_error}. Faint sources generally have larger uncertainties. Redder sources have smaller uncertainties at fixed magnitude. The bright regime $H_{\rm c} \lesssim 16$ has a greater occurrence of spurious RVs due to reduced spectral quality.}
    \label{fig:cmd_sigma_rv}
\end{figure}

Figure~\ref{fig:cmd_sigma_rv} is a CMD in $J_{\rm c}$ and $H_{\rm c}$ coloured by RV error defined in Eq. \eqref{eq:rv_error}. Sources with well-behaved spectra have $H_{\rm c} \gtrsim 16$, as these follow the expected trend between S/N and magnitude (see Fig.~\ref{fig:snr_f_good}). In this regime, fainter sources generally have larger uncertainties, and catastrophic fits due to low S/N begin to occur for the bluer sources with $H_{\rm c} \gtrsim 18$. Redder sources have smaller uncertainties at fixed magnitude. In the bright regime, $H_{\rm c} \lesssim 16$, the RV errors are more susceptible to systematics affecting spectral quality. Here, the fraction of spectral artefacts is higher, making the trend in RV error more noisy. In general, cooler stars saturate at a brighter $H_{\rm c}$ than hotter stars because the former have a smaller fraction of their flux in the near-infrared.

\begin{figure}
    \centering
    \includegraphics[width=\linewidth]{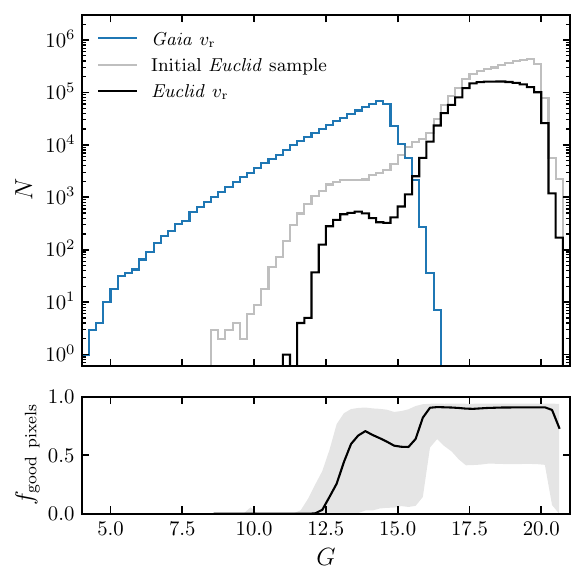}
    \caption{$G$ distribution of stars with RVs measured from {\it Gaia} DR3 or Euclid DR1, over the DR1 footprint (see Fig.~\ref{fig:stage2_galactic}). In the field, {\it Gaia} measures RVs for $N=567\,499$ stars. \Euclid measures $N = 1\,852\,634$ RVs down to $G \approx 20$, increasing the number of RVs by a factor of approximately 4.}
    \label{fig:gaia_vs_euclid}
\end{figure}

Figure~\ref{fig:gaia_vs_euclid} plots the distribution over $G$ magnitudes for sources with a measured RV from {\it Gaia} and \Euclid over the DR1 footprint. The {\it Gaia} pipeline measures RVs for $G \lesssim 15$. Most of these bright sources do not have published \Euclid spectra in DR1, and thus {\it Gaia} dominates the RVs in this range. While the \Euclid RV catalogue is less complete at bright magnitudes ($G \lesssim 15$), nearly all of these sources have RVs measured by {\it Gaia}. With its longer exposures, \Euclid measures RVs significantly deeper than {\it Gaia}, dominating the number of RVs in its footprint for $G=$15--19.

\subsection{Stability of NISP wavelength solution}\label{section_bias}
\begin{figure}
    \centering
    \includegraphics[width=\linewidth]{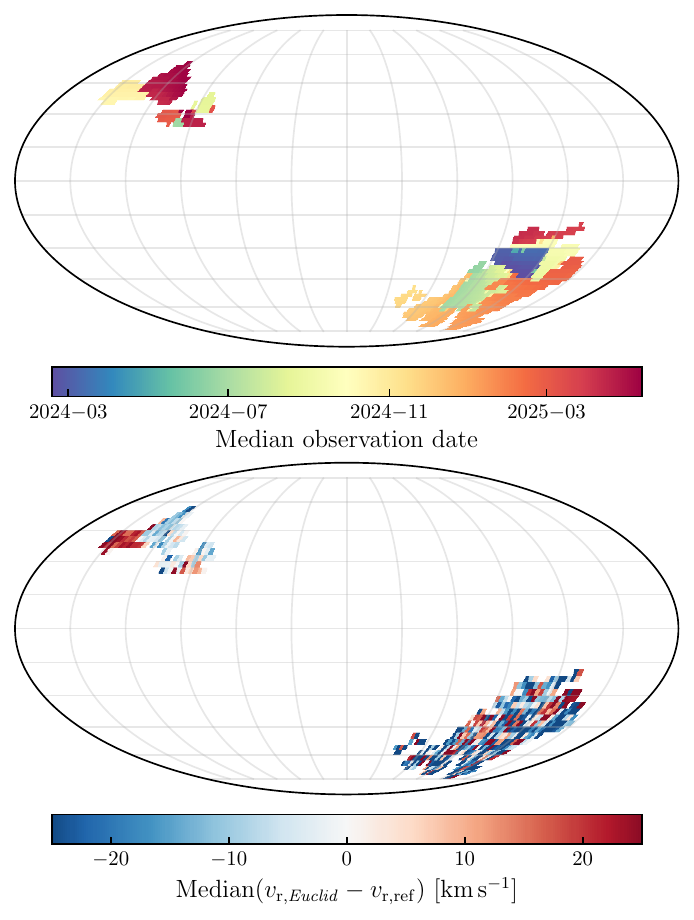}
    \caption{Median observation date and RV offset plotted as a function of sky position (Galactic coordinates). The RV offset in a given field is correlated with the time of observation, which is related to the position on the sky.}
    \label{fig:rv_bias_galactic}
\end{figure}
\begin{figure*}
    \centering
    \includegraphics[width=\linewidth]{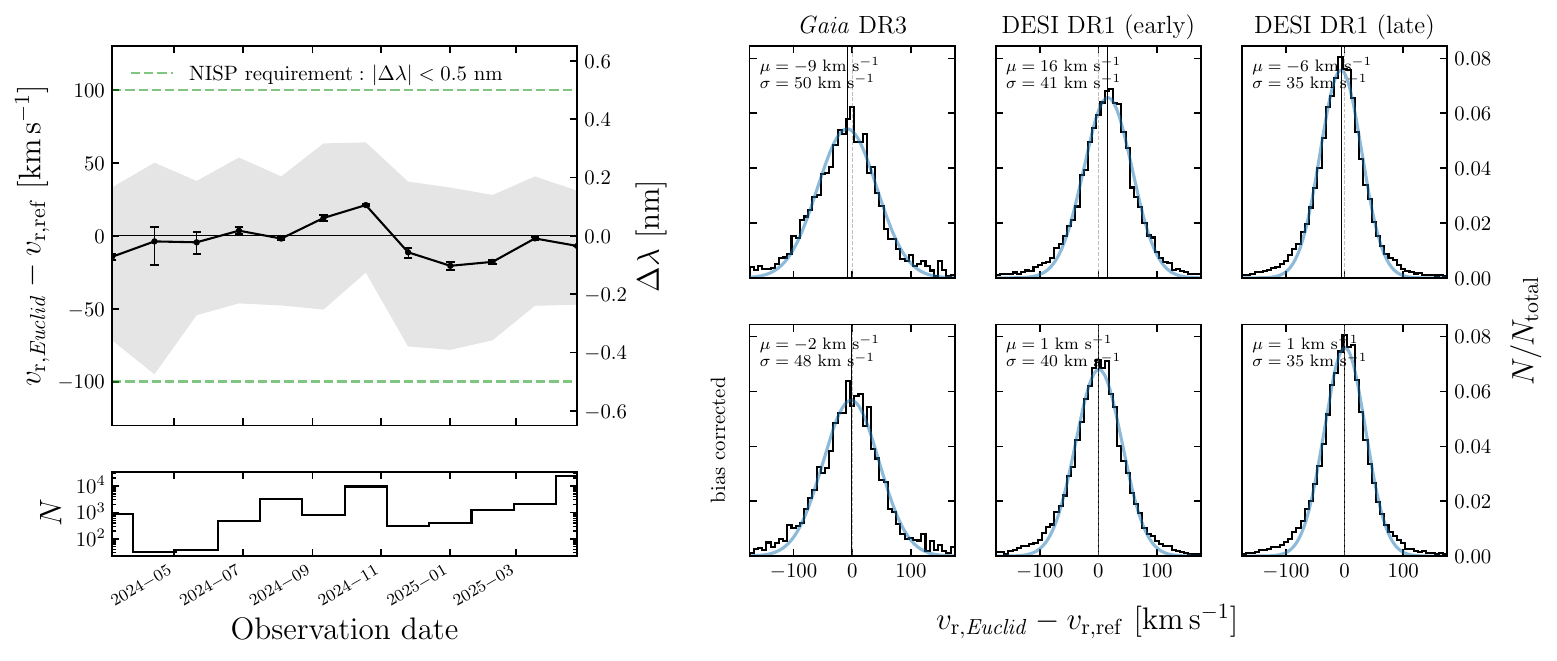}
    \caption{Evaluation of the NISP wavelength solution using RV results from Stage 1 (Sect.~\ref{section_stage1}) compared with RVs from {\it Gaia} DR3 and DESI DR1. The left plot shows the median RV difference between \Euclid and a reference survey as a function of observation time. The grey band denotes the 16th to 84th percentile range in each bin, while the error bars show $\sigma/\sqrt{N}$, i.e., the error on the mean, where $\sigma$ is the standard deviation of the RV differences in the bin and $N$ is the number of stars in that bin. The NISP wavelength solution fluctuates between $\pm 20\,{\rm km\,s^{-1}}$ or $\pm 0.1\,\rm nm$. The panels on the right show the distribution in RV difference split by reference survey. We additionally split the DESI distribution into early (before 2025) and late (after 2025) observations, given the RV offsets observed in the northern field (Fig.~\ref{fig:rv_bias_galactic}). The bottom row plots RVs corrected by the systematic bias estimated from the fluctuation (left). After bias correction, both survey comparisons have a smaller RV offset of $1$--$2\,{\rm km\,s^{-1}}$.}
    \label{fig:rv_bias_date}
\end{figure*}
The ability of \Euclid to meet its science goals depends critically on accurate wavelength calibration. One of NISP's primary objectives, measuring spectroscopic redshifts from emission lines of millions of galaxies, is directly affected by this calibration \citep{EuclidSkyNISP}. The NISP specification requires a wavelength calibration accuracy of $0.5\,\rm nm$ to limit systematic errors in cosmological parameter measurements. The mission plans to recalibrate annually using emission lines from planetary nebulae \citep{Paterson-EP32}.

By comparing \Euclid stellar RVs with those from {\it Gaia} and DESI, we evaluate the stability of the wavelength solution on shorter timescales and with higher precision. Figure~\ref{fig:rv_bias_galactic} compares the median observation date with the median RV offset in Galactic coordinates. The field at positive Galactic latitude shows a systematic bias in RV offset that is correlated with the observation date. The two large patches in this field correspond to observations made months apart, and between these dates the measured radial velocities fluctuate systematically by $\pm 20\,{\rm km\,s^{-1}}$ from perfect calibration (an offset of 0). The bias is clear in this field because these sources have relatively precise RVs from DESI DR1. The southern field, on the other hand, has fewer and less precise RVs from {\it Gaia} DR3, and observation dates that are less spread out in time. Therefore, the systematic bias is hidden in more noise. However, it can be seen for the fields observed at the latest dates, which produced a large negative RV offset (denoted by the orange/red colours in the top plot of Fig.~\ref{fig:rv_bias_galactic}). 

Figure~\ref{fig:rv_bias_date} (left) shows the median RV difference between \Euclid and the reference survey binned by observation date. Observations of the field are sparse around May 2024 due to issues with ice formation on the optical instrument \citep{DR1-TP026b}. In general, the number of sources observed in each bin is not uniform because of scheduling, involving repeated observations of calibration fields. The quantity $\Delta \lambda$ is the corresponding shift in wavelength for a given $\Delta v_{\mathrm{r}}$, with $\lambda = 1.5\,\mu\mathrm{m}$\ chosen as a reference wavelength. We can see that the fluctuation in $\Delta \lambda$ is on the order of $0.1\,\mathrm{nm}$, which is well within the quoted requirement of NISP, $\Delta \lambda < 0.5\,\mathrm{nm}$. This suggests that the NISP calibration procedure has been effective at meeting this specification.

The observed fluctuation corresponds to $\Delta v_{\mathrm{r}} \approx 20\,{\rm km\,s^{-1}}$, which can be significant for velocities of stars in the MW. Figure~\ref{fig:rv_bias_date} (right) plots the distribution of RV differences for the two comparison samples. Here, we split the DESI comparison into early (before 2025) and late (after 2025) observations to highlight the RV offset between the two patches in the northern Galactic field (Fig.~\ref{fig:rv_bias_galactic}). The top row plots distributions that have not been corrected for the observed bias. Here, the systematic offset is largest in the DESI (early) comparison, which reveals a bias of $16\,{\rm km\,s^{-1}}$. The bottom row corrects the \Euclid bias, yielding distributions that are more closely centered around $0\,{\rm km\,s^{-1}}$. The scatter of \Euclid RVs relative to {\it Gaia} is significantly broader than for DESI. Given that we apply a cut on the RV error of $10\,{\rm km\,s^{-1}}$ for our comparison samples, this cannot be confidently attributed to larger RV uncertainties associated with {\it Gaia} RVs. The larger spread in the {\it Gaia} comparison could be due to the fact that observations in this field are spread out over a larger area, and our approximate correction, binned by observation time, is only accounting for some of the biases present.

\subsection{Spurious RVs in close pairs}
\begin{figure*}
    \centering
    \includegraphics[width=1\linewidth]{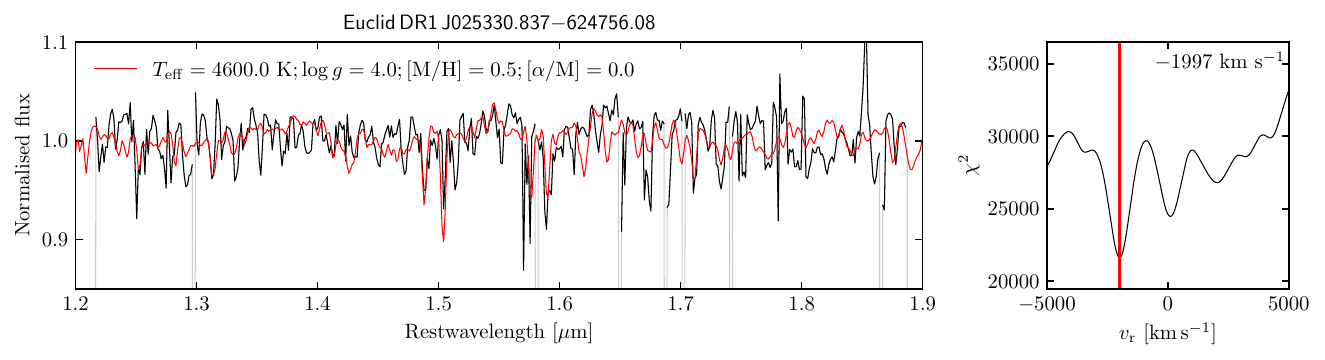}
    \caption{RV fit of Euclid\,DR1\,J025330.837$-$624756.08. Its extremely high RV makes it an HVS candidate, but the spectrum's light is likely dominated by a source only $2''$ away. If this is the case, the spectrum is artificially Doppler shifted by the bright neighbour, producing a spurious RV measurement.}
    \label{fig:rv_fit_-433}
\end{figure*}

\begin{figure}
    \centering
    \includegraphics[width=\linewidth]{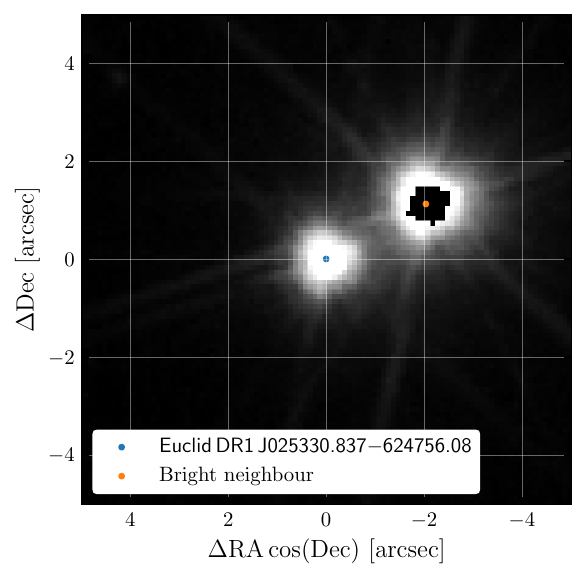}
    \caption{VIS optical image of Euclid\,DR1\,J025330.837$-$624756.08 and its bright neighbour. At a sky separation of $2\farcs35$, the source's spectrum is likely contaminated by the light from the source nearby. Sources with bright neighbours within a few arcseconds are vulnerable to spurious RVs.}
    \label{fig:-433_image}
\end{figure}

Slitless spectroscopy may be susceptible to cross-contamination if the dispersed light from two nearby sources land close to each other on the detector \citep{EuclidSkyNISP}. The SIR pipeline attempts to decontaminate light from nearby stars when extracting individual 1D spectra, aided by the three active grisms on \Euclid and a rotation procedure to mitigate spectral overlap by altering the dispersion angles of stars in the field of view \citep{EuclidSkyNISP}. However, 1D spectra can still be contaminated by another star if it is close enough on the sky. 

As an example of this, we identified a high-velocity candidate from the tail of the distribution, Euclid\,DR1\,J025330.837$-$624756.08, a K-type main sequence star with $G=16.41$. The RV fit for this source is plotted in Fig.~\ref{fig:rv_fit_-433}, with a best-fit $v_{\mathrm{r}}=(-2000\pm 30)\,{\rm km\,s^{-1}}$. The \Euclid VIS optical image \citep{EuclidSkyVIS} is shown in Fig.~\ref{fig:-433_image}, revealing the presence of a bright neighbour. The neighbour ({\it Gaia} DR3 source 4721365915367105664) is not itself a \Euclid source in DR1 because it is bright ($G=15.25$) and saturates NISP-P. The stars are separated on the sky by $2\farcs35$.

Given the grism specifications of NISP, we can calculate the expected shift in velocity assuming that the light from the neighbour dominates the spectrum. NISP's detectors have a plate scale of $0\farcs3\,{\rm pixel^{-1}}$. The spectral resolution of the RGS000 grism is $1.372\,{\rm nm\,pixel^{-1}}$ \citep{EuclidSkyNISP}. At a reference wavelength of $1.5\,\mu\mathrm{m}$, this corresponds to $274.2\,{\rm km\,s^{-1}\,pixel^{-1}}$. Thus the spectral dispersion is $(274.2\,{\rm km\,s^{-1}\,pixel^{-1}})/(0.3\,{\rm arcsec\,pixel^{-1}})=914\,{\rm km\,s^{-1}\,arcsec^{-1}}$. Given a separation of $2\farcs35$, this corresponds to a velocity offset of around $2150\,{\rm km\,s^{-1}}$. If the spectrum is dominated by the light from the neighbour, its RV required to produce this offset is around $(-2000 + 2150)\,{\rm km\,s^{-1}} = 150\,{\rm km\,s^{-1}}$, which is plausible for a halo star. Therefore the extreme measured RV is consistent with contamination by the bright neighbour given the specifications of the grism detector. This likely explains why the $\chi^2$ curve in Fig.~\ref{fig:rv_fit_-433} has two minima, with that closer to $0\,{\rm km\,s^{-1}}$ corresponding to the true RV of the source.

This type of contamination has been identified in past grism surveys and is especially severe in crowded fields, such as near the Galactic bulge. \citet{Boubert_2019} investigated the highest-RV star in {\it Gaia} DR2, with $v_{\mathrm{r}} \approx 614\,{\rm km\,s^{-1}}$, and found that its RVS spectrum was likely dominated by light from a companion $4\farcs3$ away. As discussed here, this likely shifted the wavelength solution of the spectrum, producing an artificial Doppler shift. Although we expect this scenario to be less common in the \Euclid footprint because of the lower stellar density in the outer halo, chance alignments like those affecting the source in Fig.~\ref{fig:rv_fit_-433}, as well as physically bound wide binaries, can still produce spurious RVs. Therefore, inspecting images for close neighbours and $\chi^2$ curves for secondary peaks can provide useful checks in identifying contaminated RV measurements. While 2D spectrograms are not released as data products in DR1, a custom extraction of 1D spectra for close pairs could be made in future data releases. This could be combined with use of multiple grism tilts to aid in extraction of contaminated or bright sources. 

\subsection{HVS3}

\begin{figure*}
    \centering
     \includegraphics[width=1\linewidth]{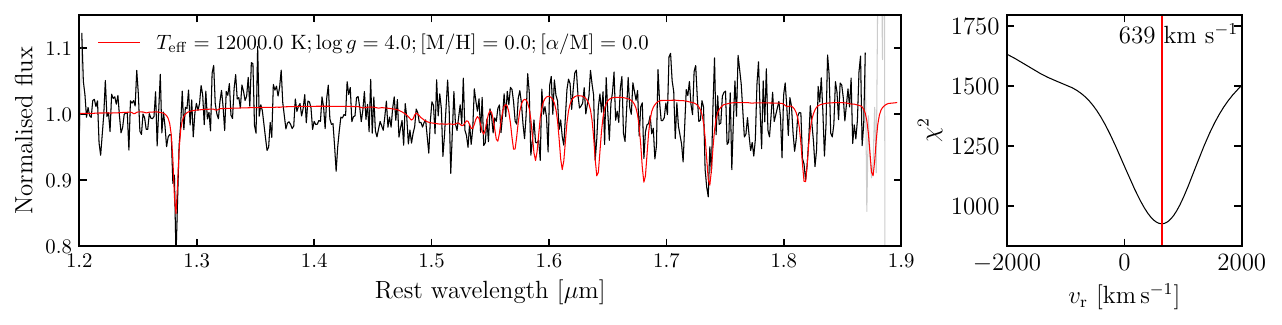}
    \caption{RV fit to the \Euclid spectrum of HVS3, a hypervelocity B star discovered by \cite{Edelmann_2005} that lies in the DR1 footprint.}
    \label{fig:hvs_3_rv_fit}
\end{figure*}
HVS3 (also known as HE~0437$-$5439) is a hypervelocity main-sequence B star at $G=16.4$, discovered by \cite{Edelmann_2005}. HVS3 lies in the DR1 footprint, so the quality cuts described in Sect.~\ref{section_stage1} are calibrated to recover this object. We show its \Euclid spectrum in Fig.~\ref{fig:hvs_3_rv_fit}, which has $\rm S/N\approx 30$. Estimating uncertainties from Fig.~\ref{fig:rv_precision}, our pipeline measures $v_{\mathrm{r}} = (640\pm 80)\,{\rm km\,s^{-1}}$, consistent with the value reported by \citet{Edelmann_2005}, $v_{\mathrm{r}} = (723\pm 3)\,{\rm km\,s^{-1}}$. The best-fit $\log g=4.0$ is also consistent with their measurement of $\log g = 3.77$, given the sparse grid of \texttt{PHOENIX} templates used in our pipeline.

Using the \Euclid measurement, HVS3 has a minimum Galactic rest-frame velocity of $v_{\rm rf}=(488\pm 75)\,{\rm km\,s^{-1}}$. Its parallax, $\varpi = (0.041 \pm 0.041)$\,mas, is consistent with zero, but \cite{Edelmann_2005} derived a heliocentric distance of roughly $60$\,kpc by comparing its properties with stellar isochrones. Its velocity and distance imply a flight time of $100$\,Myr from the GC, much longer than its main-sequence lifetime of $25$\,Myr. Initial proper-motion measurements were consistent with an MW origin \citep{Brown_2010,Brown_2015b}, but astrometry from {\it Gaia} DR2 revealed a more likely LMC origin \citep{Erkal_2019}. Since the discovery of HVS3, many previously identified HVSs have been found to be consistent with ejection from the LMC \citep{Han_2025}. As shown in Fig.~\ref{fig:hvs_simulation_galactic}, a large portion of the EWS DR1 footprint (blue) lies at negative Galactic latitude, close to the current position of the LMC (yellow star). Given its proximity, we may expect similar LMC ejecta to be detectable in our catalogue, as discussed in detail in Sect.~\ref{section_hvs_rate}.

\section{Ground-based follow-up}\label{follow-up}

\begin{table*}
    \caption{HVS follow-up candidates selected from DR1, ordered by $v_{r, {\rm MagE}}$.}
    \label{tab:follow-up-candidates}
    \centering
    \small
    \setlength{\tabcolsep}{4pt}
    \begin{tabular}{llrrrrrrrrr}
        \hline\hline
        \noalign{\smallskip}
        Name & {\it Gaia} DR3 source ID & $G$ & $v_{\rm r,\Euclid}$ & $v_{\rm r, MagE}$ & $T_{\rm eff}$ & [M/H] & $\log g$ & $v_{\rm rf}$ & $d$ & $v_{\rm Galactic}$ \\
         & & & [km\,s$^{-1}$] & [km\,s$^{-1}$] & [K] & & & [km\,s$^{-1}$] & [kpc] & [km\,s$^{-1}$] \\
        \noalign{\smallskip}
        \hline
        \noalign{\smallskip}
        J0539$-$3506 & 2900360289363450624 & 17.12 & $690\pm 60$ & $600\pm 5$ & 5700 & $-1.0$ & 4.0 & 422 & $2.3\pm 0.3$ & $423\pm 5$ \\
        J0411$-$3027 & 4885570623991772544 & 15.78 & $560\pm 40$ & $518\pm 5$ & 15\,000 & 0.3 & 4.0 & 390 & $8.0\pm 2.4$ & $428\pm 5$ \\
        J0630$-$4746 & 5552220428175580544 & 17.54 & $510\pm 65$ & $434\pm 5$ & 7000 & $-2.0$ & 4.0 & 228 & $9.0\pm 0.5$ & $360\pm 12$ \\
        J0552$-$3520 & 2887766105221489408 & 18.31 & $620\pm 90$ & $410\pm 5$ & 6200 & $-1.5$ & 3.5 & 227 & $7.2\pm 5.4$ & $252\pm 9$ \\
        J0539$-$5056 & 4793201579855147776 & 17.98 & $-1470\pm 50$ & $366\pm 5$ & 4700 & $-2.0$ & 5.0 & 174 & $1.9\pm 0.3$ & $300\pm 26$ \\
        J0611$-$3638 & 2885003852837734784 & 18.81 & $830\pm 50$ & $310\pm 5$ & 4400 & $-2.0$ & 3.0 & 118 & $2.2\pm 0.8$ & $132\pm 29$ \\
        J0514$-$3345 & 4826055120436196608 & 17.78 & $510\pm 75$ & $298\pm 5$ & 7000 & $-2.0$ & 4.0 & 133 & $7.1\pm 4.0$ & $141\pm 16$ \\
        J0458$-$3554 & 4824616345047872896 & 16.86 & $-890\pm 60$ & $86\pm 5$ & 8600 & $-2.0$ & 5.0 & $-75$ & $0.1\pm 0.0$ & $159\pm 2$ \\
        \noalign{\smallskip}
        \hline
    \end{tabular}
    \tablefoot{Errors in $v_{r, {\it Euclid}}$ are estimated from Fig.~\ref{fig:rv_precision} and the candidates' $T_{\rm eff}$ and $G$ values. The quantity $v_{\rm rf}$ is the minimum Galactic rest-frame radial velocity estimated from the heliocentric RV using Eq.~\eqref{eq:v_rf}. The quantity $v_{\rm Galactic}$ is an estimate for the star's total velocity in the Galactic rest frame, given a best-fit distance $d$. The uncertainty in $v_{\rm Galactic}$ is estimated from Monte Carlo sampling of the distance, proper motion, and RV uncertainties.}
\end{table*}

To check the reliability of stars with extreme RVs, we observed eight sources using the Magellan Echellette spectrograph (MagE; \citealt{MagE_Spectrograph}) on the 6.5-m Magellan Baade telescope at Las Campanas Observatory. We used a $0\farcs7$ slit for a spectral resolution of $R\approx 5500$ over a wavelength coverage of $0.35$--$1.1\,\mu\mathrm{m}$. We reduced the spectra using \texttt{Pypeit} \citep{Pyepit} to obtain wavelength calibrated 1D spectra.

To compare the data with stellar atmosphere models, we pseudo-continuum normalise the spectra as follows. We first smooth each spectrum with a Savitzky--Golay filter \citep{Savitzky_1964}, using a third-degree polynomial and a window size equal to 10\% of the total wavelength grid. We then sigma-clip flux points whose median absolute deviation differs from the median by a factor of 2.5 or more. Next, we bin the spectrum and select $n$ points in each bin, either using a percentile mask or by choosing the points with the highest flux values. Finally, we fit a third-degree \texttt{SciPy} \texttt{UnivariateSpline}, with smoothing factor $s$, to the selected flux points and divide the spectrum by the spline to obtain the pseudo-continuum-normalised spectrum. For the two candidates discussed below, we adopt slightly different normalisation parameters; these choices are described separately for each source. Once normalised, we compute the $\chi^2$ between observed and model template over a grid of velocities, metallicities, and surface gravities, taking the best fit parameters as those that yield the lowest $\chi^2$.

\subsection{Properties of follow-up candidates}

Candidates for follow-up were selected from the high-velocity tail of the distribution (Fig.~\ref{fig:rv_distribution}) with $v_{\mathrm{r}} > 500\,{\rm km\,s^{-1}}$. Table~\ref{tab:follow-up-candidates} lists basic properties of these sources, including kinematic quantities derived from their RV measurements and {\it Gaia} astrometry. Roughly half of these sources have RVs consistent with the \Euclid measurements. The remaining RVs appear to be spurious, as revealed by different velocities measured from their MagE spectra. Inspection of the \Euclid spectra revealed that some of these candidates have secondary $\chi^2$ minima closer to the MagE RV measurements, whereas others are spurious because anomalous spectral features that were not masked by SIR were fit as absorption lines. Although the implied contamination rate is relatively high in this sample, these sources were selected from the tail of the distribution, where the fraction of spurious RVs is likely orders of magnitude higher than in the full catalogue.

Table~\ref{tab:follow-up-candidates} also includes an estimate of the total Galactic velocity, assuming a best-fit distance $d$ from {\it Gaia} astrometry or isochrone fitting. All stars in the follow-up sample appear to be bound to the MW, with Galactic velocities below the local escape velocity. The cool stars at large distances are likely halo stars; the fastest of these is discussed in Sect.~\ref{j0539-3506}. The hottest candidate, J0411$-$3027, is likely an evolved BHB star rather than a young main-sequence star, as discussed in Sect.~\ref{j0411-3027}.

\subsection{J0539$-$3506}\label{j0539-3506}
\begin{figure*}
    \centering
    \includegraphics[width=\linewidth]{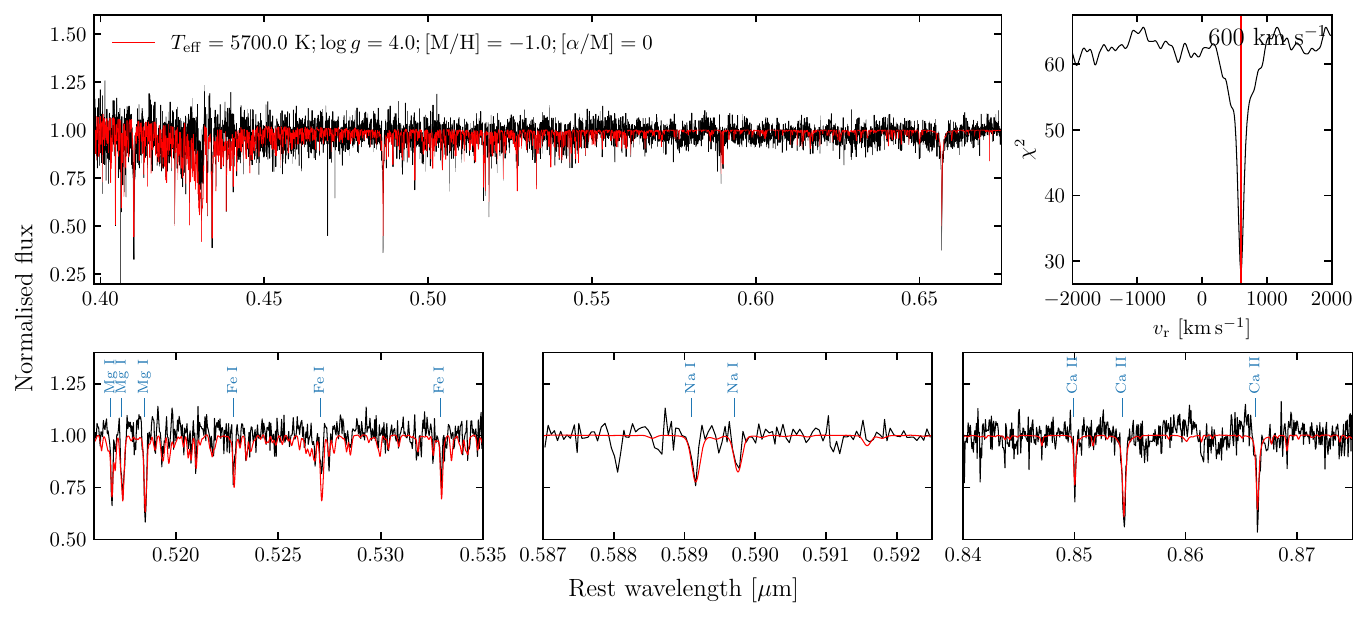}
    \caption{MagE spectrum of follow-up candidate J0539$-$3506 (black line) compared to a \texttt{PHOENIX} stellar template with $T_{\rm eff}=5700\,{\rm K}$ (red line). The \Euclid RV is $(690\pm 60)\,{\rm km\,s^{-1}}$. Using {\it Gaia} astrometry, the inferred Galactic velocity of this star, $v_{\rm Galactic} = (423\pm 5)\,{\rm km\,s^{-1}}$, is below the local escape velocity, and we conclude that J0539$-$3506 is likely a bound halo star.}
    \label{fig:mage_-846}
\end{figure*}

We normalise the MagE spectrum of J0539$-$3506 using the procedure described above, with $n=200$ bins, a 70th-percentile flux mask, and a spline smoothing factor of $s=10^{-4}$. Noise in the observed spectrum requires a lower percentile threshold to trace the continuum, so we adopt slightly different parameters when normalising the model spectrum. For the \texttt{PHOENIX} template, we use $n=400$ bins, a 90th-percentile mask, and $s=10^{-4}$.

Figure~\ref{fig:mage_-846} shows the pseudo-normalised MagE spectrum of J0539$-$3506 fit to the model template, yielding the highest RV of our follow-up candidates, $v_{\mathrm{r}} = (600\pm 5)\,{\rm km\,s^{-1}}$. This source has $G_{\rm BP} - G_{\rm RP} = 0.80$, and we fit its spectrum with a \texttt{PHOENIX} template with $T_{\rm eff}=5700\,{\rm K}$. Its best-fit surface gravity ($\log g = 4.0$) and metallicity (${\rm [M/H]}=-1$) indicate that J0539$-$3506 is a late G-type main-sequence star, consistent with the old halo population.

J0539$-$3506 has a well-constrained {\it Gaia} parallax that places it at a heliocentric distance of $d=(2.3\pm0.3)\,{\rm kpc}$. At this distance, its proper motion of $\mu=(12.6\pm 0.06)\,{\rm mas\,yr^{-1}}$ corresponds to a tangential velocity of $\approx (140\pm 20)\,{\rm km\,s^{-1}}$, and we estimate a total Galactic rest-frame velocity of $v_{\rm Galactic}=(423\pm5)\, {\rm km\,s^{-1}}$. Although its heliocentric radial velocity is extreme, its Galactic rest-frame velocity is well below the local escape velocity. J0539$-$3506 lies $(9.3\pm0.2)\,{\rm kpc}$ from the GC, where the escape velocity is $\approx550\,{\rm km\,s^{-1}}$ (see Fig.~\ref{fig:hvs_simulation_properties}, {\it left}), indicating that it is bound to the MW.

The large observed RV is therefore primarily a projection effect: the star is near the Galactic plane ($z\approx -1.1\,{\rm kpc}$), and its velocity vector is nearly antiparallel to the Sun's motion, producing a large boost in the heliocentric frame. We conclude that J0539$-$3506 is a high-velocity, bound halo star on a retrograde orbit. Its retrograde motion is suggestive of an accreted origin, as expected for some halo stars deposited by past merger events \citep{Haywood:2018}.

\subsection{J0411$-$3027}\label{j0411-3027}
\begin{figure*}
    \centering
    \includegraphics[width=\linewidth]{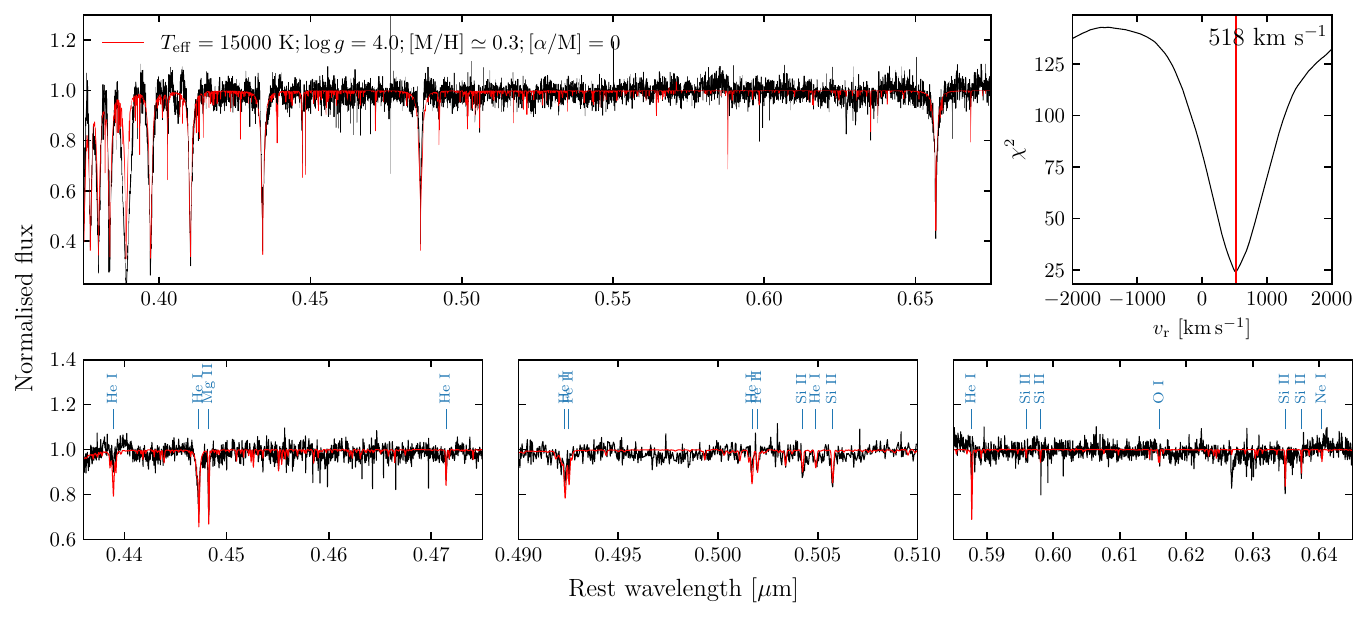}
    \caption{MagE spectrum of follow-up source J0411$-$3027 (black line) compared to a \texttt{Tlusty} stellar template with $T_{\rm eff}=15\,000\,{\rm K}$ (red line; \citealt{BSTAR06}). \Euclid measures an RV of $(560\pm 40)\,{\rm km\,s^{-1}}$, and the inferred Galactic velocity $v_{\rm Galactic} = (428\pm 5)\,{\rm km\,s^{-1}}$ suggests that J0411$-$3027 is bound to the MW. Lower panels plot regions of prominent metal lines that constrain the temperature and metallicity of the star. Weak rotational broadening suggests that J0411$-$3027 is a BHB star (see Fig.~\ref{fig:rotational_broadening}).}
    \label{fig:-6280}
\end{figure*}

We split the MagE spectrum of J0411$-$3027 at $400\,\mathrm{nm}$\ and normalise each side independently, because the Balmer break strongly suppresses the continuum flux at the blue end of the spectrum and requires separate fitting parameters. For $\lambda < 400\,\mathrm{nm}$, we use $n=100$ bins and select the ten highest-flux points in each bin for spline fitting, with a smoothing factor of $s=10^{-3}$. For $\lambda \geq 400\,\mathrm{nm}$, we use $n=150$ bins, select flux points above the 70th percentile in each bin, and use a spline smoothing factor of $s=10^{-4}$. Deep He lines suggest that the star is relatively hot, so we fit its spectrum to \texttt{Tlusty} stellar models \citep{Tlusty_code,BSTAR06}. The model spectrum is normalised using the provided continuum.

The fit to the pseudo-continuum-normalised spectrum of J0411$-$3027 is shown in Fig.~\ref{fig:-6280}, which yields $v_{\mathrm{r}} = (518\pm 5)\,{\rm km\,s^{-1}}$, consistent with the measurement from \Euclid (see Table~\ref{tab:follow-up-candidates}). J0411$-$3027 is a relatively bright blue source with $G_{\rm BP} - G_{\rm RP} = -0.18$. Figure~\ref{fig:-6280} shows the fit to a \texttt{Tlusty} stellar template at $T_{\rm eff} = 15\,000\,{\rm K}$, which has comparable depths of relevant lines of \ion{He}{i}, \ion{Mg}{ii}, \ion{Fe}{ii}, and \ion{O}{i}, constraining J0411$-$3027 as a spectral type B star with approximately solar surface gravity ($\log g = 4.0\pm 0.25$) and slightly supersolar metallicity ($[\rm M/H]= 0.3\pm 0.25$).

The above stellar parameters are consistent with a main-sequence B star but do not rule out a blue horizontal branch (BHB) star. BHB stars begin their lives as low-mass (0.8--2.3\,$M_{\odot}$) stars on the main sequence that eventually ignite helium in their cores after evolving up the red giant branch (e.g., \citealt{Culpan:2021}). In most cases, these stars are in the low-metallicity extension of the red clump.

\begin{figure}
    \centering
    \includegraphics[width=\linewidth]{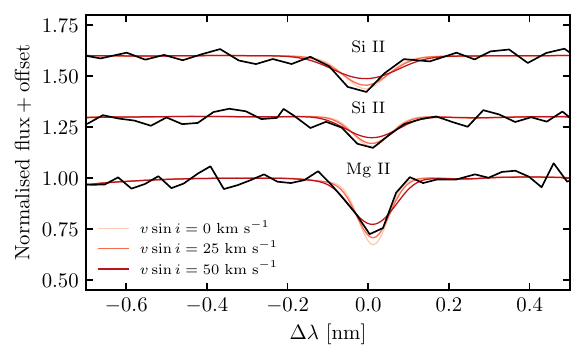}
    \caption{Metal lines of the follow-up candidate J0411$-$3027 (black), overplotted with the rotationally broadened \texttt{Tlusty} template (red), as shown in Fig.~\ref{fig:-6280}. The agreement of the data with the low $v\sin i$ templates allows us to place an upper bound of $v\sin i < 50\,{\rm km\,s^{-1}}$, consistent with an evolved star.}
    \label{fig:rotational_broadening}
\end{figure}

BHB stars are expected to have marginally weaker surface gravities than their main sequence counterparts. As shown in Fig.~\ref{fig:-6280}, the Balmer line widths of the \texttt{Tlusty} model with $\log g = 4$ agree well with the data, but these are sensitive to the continuum normalisation. A clearer discriminant is the star's rotation speed, since BHB stars are expected to rotate more slowly after hydrogen shell burning expands the outer layers of the star \citep[e.g.,][]{Sills_2000}. Therefore, a spectroscopic measurement of $v\sin i$ can better constrain J0411$-$3027's nature as a main sequence or horizontal branch star. We fit three metal lines of J0411$-$3027 to corresponding lines of the \texttt{PHOENIX} template that have been convolved with a kernel for rotational broadening. The result is shown in Fig.~\ref{fig:rotational_broadening}. The given spectral resolution prevents a precise measurement of $v\sin i$, but the agreement of \ion{Si}{ii} lines with the low $v\sin i$ templates suggests the star is rotating relatively slowly. The fits allow us to place an upper bound on the rotation of the star at $v\sin i < 50\,{\rm km\,s^{-1}}$, which could be consistent with a BHB star (\citealt{Peterson_1995,Behr_2003,Mucciarelli_2014,Huang_2010}). However, this does not rule out a main-sequence star, since some B stars rotate slowly \citep{Abt_2002}, and we could be observing the star at low inclination.

If J0411$-$3027 is a BHB star, its elevated metallicity, $\rm [M/H] \simeq 0.3$, appears to be in tension with its location in the predominantly old, metal-poor stellar halo. However, recent abundance studies find evidence for enhanced atomic diffusion in slowly rotating BHB stars, producing vertical stratification of metals \citep{Behr:2000,Kafando:2016}. Metals with strong, numerous absorption transitions can be radiatively levitated into the stellar photosphere by the radiation pressure of the hot star. The strong \ion{Fe}{ii} and \ion{Mg}{ii} lines of J0411$-$3027 shown in Fig.~\ref{fig:-6280} may therefore be a consequence of this process, and could remain consistent with an old stellar age. Despite its relatively high heliocentric RV, the estimated Galactic velocity of J0411$-$3027, $v_{\rm Galactic} = (428\pm 5)\,{\rm km\,s^{-1}}$, is below the escape velocity, making it bound to the MW.

\section{Detectability of hypervelocity stars in \Euclid}\label{detectability}
Despite their high RVs, our follow-up candidates are consistent with being old halo stars and lack strong evidence of being ejected by an interaction with a supermassive black hole. Here we conduct simulations to predict the number and properties of HVSs we expect to find in DR1, given detections of confirmed candidates found by past surveys. The HVS Survey found 21 unbound HVSs in the SDSS DR8 footprint to a depth of $g \simeq 20.25$ \citep{Brown_2014}. Scaling results from this survey gives an estimate for the number of detectable HVSs in the DR1 footprint. Multiplying by the ratio of footprint areas, we find $21\times 1900/14\,055\approx 3$ HVSs. Restricting to the magnitude limit of $G \lesssim 19$, we might expect to find roughly one or two HVSs in DR1.

Scaling detections from past surveys can be reasonable if we expect HVSs to be isotropically distributed on the sky. However, the distribution of known HVSs is highly anisotropic, with more than half of stars from the HVS Survey clustered around the Leo constellation. Recent studies find that these stars trace back to the past location of the LMC, suggesting they were launched by a roughly $6\times 10^5\,M_\odot$ black hole at its centre (\citealt{Erkal_2019,Han_2025}). These stars receive a $300\,{\rm km\,s^{-1}}$ velocity boost from the LMC's orbital motion, launching them on trajectories towards the northern Galactic hemisphere (the `Leo overdensity'; \citealt{Boubert_2016,Han_2025}).

The HVS Survey targeted faint stars with blue colours in the halo, discovering HVSs with masses in the range $M_* \simeq 2.5$--$4\,M_\odot$. Our \Euclid search, on the other hand, is additionally sensitive to low-mass stars. While low-mass HVS candidates exist \citep[e.g.][]{Palladino_2014,Li_2015,Burgasser_2024,Deng_2026,Cavieres_2026}, their inferred ejection velocities are significantly lower than their higher-mass counterparts. A low-mass HVS candidate that is unambiguously unbound to the Galaxy is yet to be discovered.

We use simulations to characterise the properties of HVSs (mass, apparent magnitude, velocity, and distance) in the \Euclid footprint, using launch parameters constrained by the known population. Below we describe the methods and assumptions used in running these simulations, as well as their results in predicting the number and types of HVSs detectable in DR1.

\subsection{Simulated distribution of binaries}\label{section_sim_setup}
We simulate the birth of HVSs from tidally disrupted binaries, sampling from a distribution of orbital parameters: total binary mass $m_{\rm bin}=M_1+M_2$, separation $a_{\rm bin}$, and pericentre distance $r_{\rm peri}$. Our procedure is the following: (1) launch stars from the centre of either the MW or the LMC; (2) integrate their trajectories in the combined Galactic potential; and (3) apply a survey selection function to `observe' the population at present day. We adopt a similar procedure to \cite{Kenyon_2008} and \cite{Han_2025}.

The ejection velocity of a star by Hills breakup is given by
\begin{align}
    v_{\rm ej} \approx 1370\,{\rm km\,s^{-1}} \left(\frac{a_{\rm bin}}{0.1\,\rm AU}\right)^{-1/2} \left(\frac{m_{\rm bin}}{M_\odot}\right)^{1/3}\left(\frac{M_{\rm bh}}{4\times 10^6\,M_\odot}\right)^{1/6}\!f_R \;, \label{Hills_v_ej}
\end{align}
where $M_{\rm bh}$ is the mass of the disrupting black hole and $f_R$ is a normalisation encoding the spectral shape of ejection velocities \citep{Bromley_2006},
\begin{align}
f_R ={}& 0.774 + \left(0.0204 + \left\{-6.23 \times 10^{-4}
+ \left[7.62 \times 10^{-6} \right.\right.\right. \notag\\
&\left.\left.\left.
+ \left(-4.24 \times 10^{-8} + 8.62 \times 10^{-11}D\right)D\right]D\right\}D\right)D \;,
\end{align}
as a function of the dimensionless closest approach parameter,
\begin{align}
    D = \left( \frac{r_{\rm peri}}{a_{\rm bin}} \right)\left( \frac{10^6\,M_\odot}{M_{\rm bh}} \frac{m_{\rm bin}}{2\,M_\odot}\right)^{1/3} \;.
\end{align}
Stars are ejected according to a probability $P_{\rm ej}$ given by
\begin{align}
    P_{\mathrm{ej}} = \begin{cases} 1 - \dfrac{D}{175}, & \text{if } D < 175\\ 0, & \text{otherwise} \end{cases} \;, \label{Hills_P_ej}
\end{align}
where the cutoff $D<175$ follows the approximate ejection-probability prescription of \citet{Bromley_2006}, based on numerical three-body simulations. At larger $D$, the encounter is too distant for the black hole's tidal forces to eject a binary component, and the prescription sets $P_{\rm ej}=0$. We sample stellar masses from a power-law initial mass function (IMF), ${\rm d}N/{\rm d}M_* \propto M_*^{-\alpha}$, using a value of $\alpha$ informed by previous studies of the GC. \cite{Zhang_2013} used simulations of binaries injected onto Sgr A$^*$ and found that $\alpha=1.6$ best reproduces the observed sample of HVSs. \cite{Lu_2013} conducted an independent study of the GC, using observations of a massive young stellar cluster to find $\alpha=1.7\pm 0.2$, in agreement with \cite{Zhang_2013}. We adopt $\alpha = 1.6$. Here $M_*$ denotes an individual stellar mass, and $M_1$ and $M_2$ are the primary and secondary masses, respectively. The primary's mass is sampled directly from the IMF. We then assume a uniform distribution in mass ratio, $q=M_1/M_2$, to set the mass of the secondary \citep[e.g.,][]{Moe_DiStefano_2017}. While \cite{Han_2025} restrict stellar masses to $M_* > 2.5\,M_\odot$, we also simulate low-mass binaries, sampling component masses in the range $0.08\leq M_*/M_{\odot} \leq 100$.

Binary separations $a_{\rm bin}$ are sampled from a log-uniform distribution, following {\"O}pik's law \citep{Opik_1924,Duchene_Kraus_2013}. The minimum $a_{\rm bin}$ is set such that neither star is filling its Roche lobe, $R < R_{\rm L}$, where $R_{\rm L}$ is the Eggleton approximation for the Roche lobe radius \citep{Eggleton_1983}. The maximum $a_{\rm bin}$ is set by the largest binary separation that can still produce an unbound hypervelocity star. For a $10\,M_\odot$ star, $a_{\rm bin, max} \approx 3\,{\rm AU}$.

We sample over a power-law distribution in pericentre distance $r_{\rm peri}$ with index 2, motivated by the forward-model fit conducted by \cite{Han_2025}. This choice should be interpreted only as an effective prescription, since it is somewhat inconsistent with expectations from loss-cone dynamics around BHs \citep{Lightman_1977,Perets_2007,Weissbein_2017}. While \cite{Han_2025} set $r_{\rm peri, max}=r_{\rm t, bin} =a_{\rm bin} \left(3M_{\rm bh}/m_{\rm bin} \right)^{1/3}$, i.e., the tidal disruption radius of the binary, we found that this upper limit produced too large a fraction of extreme velocities ($v_{\rm ej} \gtrsim 1000\,{\rm km\,s^{-1}}$) that is inconsistent with observations. The lack of extreme velocity stars may imply that the distribution of $a_{\rm bin}$ is weighted towards larger separations \citep{Rossi_2014,Generozov_2022}. We found that binaries with $r_{\rm peri} > r_{\rm t, bin}$ can still have $D < 175$, and therefore a nonzero probability of disruption. Therefore, setting $r_{\rm peri, max}=100\,{\rm AU}$ better reproduced the lower velocity population of ejections. We note that $r_{\rm peri, max}$ can be set arbitrarily high, but doing so produces a larger fraction of slow stars that are bound to the Galaxy, requiring a higher binary injection rate and number of simulated stars in order to reproduce the number of observed HVSs.

\begin{figure}
    \centering
    \includegraphics[width=1\linewidth]{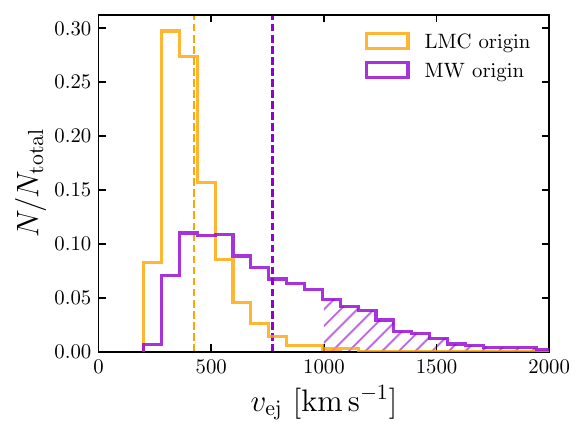}
    \caption{Ejection velocity distribution of unbound stars for the simulation shown in Fig.~\ref{fig:hvs_simulation_galactic}. Dashed lines denote the mean velocity of each distribution, which agree approximately with the HVS Survey \citep{Han_2025}. The hatched region marks the observational deficit of the HVS Survey, which did not detect an HVS with inferred ejection velocity $\gtrsim 1000\,{\rm km\,s^{-1}}$.}
    \label{fig:v_ej_distribution}
\end{figure}

The ejection-velocity distribution of unbound stars is shown in Fig.~\ref{fig:v_ej_distribution}. The median $v_{\rm ej}$ for each population agrees with the HVS Survey: most LMC-origin stars are ejected at around $400\,{\rm km\,s^{-1}}$, while MW-origin stars are ejected at higher velocities, around $900\,{\rm km\,s^{-1}}$. Although the bulk of both populations is consistent with observations, our simulations still produce a tail of extreme-velocity MW stars with $v_{\rm ej} > 1000\,{\rm km\,s^{-1}}$, in tension with the HVS Survey. This high-velocity tail may reflect inaccurate assumptions in the adopted distributions of $a_{\rm bin}$ and $r_{\rm peri}$; we revisit this point when interpreting our mock detections in Sect.~\ref{section_hvs_rate}.

To account for the fact that binaries are not launched instantaneously after being born, we implement a delay time $t_{\rm delay}$ between binary formation and breakup by the BH. Following the results of \cite{Han_2025}, we sample uniformly between a delay time of 0 and 150\,Myr.

\subsection{Galactic potentials and orbit integration}

We take the mass of Sgr A$^*$ to be $4\times 10^6\,M_\odot$ \citep{GRAVITY_2022}, and the mass of the black hole hosted by the LMC to be $6\times 10^5\,M_\odot$ \citep{Han_2025}. We model the MW potential using \texttt{galpy}'s default \texttt{MWPotential2014} \citep{Bovy_2015} which consists of bulge, disc, and halo components. Following \cite{Han_2025}, the LMC potential is modelled with a \texttt{MiyamotoNagaiPotential} disc (total mass $2.5\times 10^9\,M_\odot$, scale length $1.5\,{\rm kpc}$, and scale height $0.5\,{\rm kpc}$) and a \texttt{HernquistPotential} bulge (amplitude $2\times 10^{11}\,M_\odot$ and scale radius $15\,{\rm kpc}$). We perform a backward integration of the LMC over the last $400\,{\rm Myr}$, including the effects of dynamical friction. For this integration, we modified \texttt{MWPotential2014} to make the total mass of the MW $1.2\times 10^{12}\,M_\odot$; this ensures that the LMC is on a bound orbit. We apply a Chandrasekhar dynamical friction force \citep{Chandrasekhar_1943} assuming an LMC mass of $10^{11}\,M_\odot$ and a half-mass radius of $5\,{\rm kpc}$. We checked our orbit against the constraints measured by \cite{Lucchini_2025}, including time and distance of pericentre passage as well as velocity of the LMC at present day. We find that our orbit shows good agreement for the purposes of this work.

We sample binaries at a fiducial rate, propagate their orbital parameters through Eqs.~\eqref{Hills_v_ej}--\eqref{Hills_P_ej}, and launch them at $v_{\rm ej}$ from the centre of either the MW or the LMC. The launch angle is isotropically distributed in the respective galaxy's rest-frame. We use \texttt{galpy} to integrate the launched stars over a period of 400\,Myr. We use the \texttt{minimint} package \citep{MISTModels,minimint} to query stellar isochrones and derive photometric properties of the stars at their given age. Synthetic $H_{\rm 2MASS}$ magnitudes are converted to the AB system as in Appendix~\ref{appendix_data_quality} and adopted as a proxy for $\HE$. Finally, we apply survey selection functions for the HVS Survey and our DR1 search to `observe' the population at present day.

\subsection{Mock surveys}
The HVS Survey selection function is implemented with the constraints given in \cite{Han_2025}. The \Euclid selection function is implemented as follows:
\begin{enumerate}
    \item The star is unbound to the MW, $v_{\rm Galactic} \geq v_{\rm escape}$,
    \item passes the \Euclid magnitude cut, $\HE < 19$,
    \item has a heliocentric RV $> 600\,{\rm km\,s^{-1}}$, chosen as a lower limit above which contamination by halo stars is minimised, and
    \item falls in the DR1 footprint.
\end{enumerate}

\begin{figure*}
    \centering
    \includegraphics[width=1\linewidth]{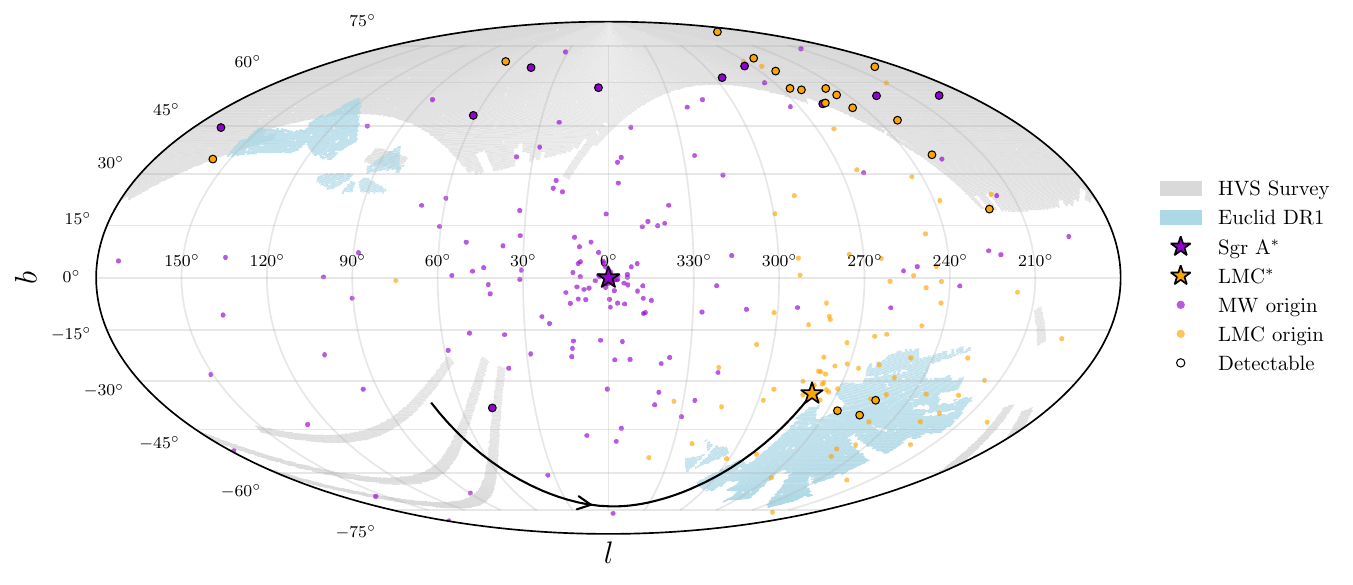}
    \caption{Simulated HVSs launched from the centres of the MW and LMC, plotted in Galactic coordinates. The orbit of the LMC integrated over the last 400\,Myr is plotted as the black arrow. We plot stars that pass the \Euclid RV magnitude limit ($\HE < 19$) and are unbound from the MW potential. Tidally disrupted binaries are sampled from a distribution in $a_{\rm bin}$ and $r_{\rm peri}$, as described in Sect.~\ref{section_sim_setup}. Detectable HVSs with a MW origin are distributed isotropically on the sky, while stars launched from the LMC are clustered above the Leo constellation (the `Leo overdensity'), due to a velocity boost from the LMC's orbital motion. Circles with black edges are stars detectable by either the HVS Survey (grey footprint) or \Euclid (blue footprint).}
    \label{fig:hvs_simulation_galactic}
\end{figure*}

Figure~\ref{fig:hvs_simulation_galactic} plots the results from one of our simulations, showing all stars that are unbound to the MW and have $\HE < 19$. Circles with a black outline denote those that pass the survey selection functions outlined above.

First, we discuss our mock HVS Survey. We note that the stars launched from Sgr A$^*$ are roughly isotropically distributed over the SDSS DR8 footprint. On the other hand, LMC-origin stars reproduce the `Leo' overdensity around Galactic coordinates $l=270^\circ$ and $b=60^\circ$. While this simulation approximately reproduces the total number and ratio of detections from the MW and LMC, we calibrate our results to the observed sample more precisely in Sect.~\ref{section_hvs_rate}. All detectable stars are massive ($M_* \gtrsim 2\,M_\odot$) main-sequence stars. Therefore the sky anisotropy and properties of simulated stars are in good agreement with results from the HVS Survey.

We then apply the \Euclid selection function to the simulated sample. The mock \Euclid survey yields three detections from the LMC and none from the MW. All of these stars are more massive than the HVS Survey detections ($M_* > 3\,M_\odot$), reflecting \Euclid's shallower magnitude limit; HVSs of lower mass are more numerous given the IMF, but are fainter than $\HE=19$. All of the detected stars are on the main sequence; luminous red giants should be detectable out to larger distance, but have shorter lifetimes than main-sequence stars, and thus there are none in the detectable sample.

\begin{figure*}
    \centering
    \includegraphics[width=1\linewidth]{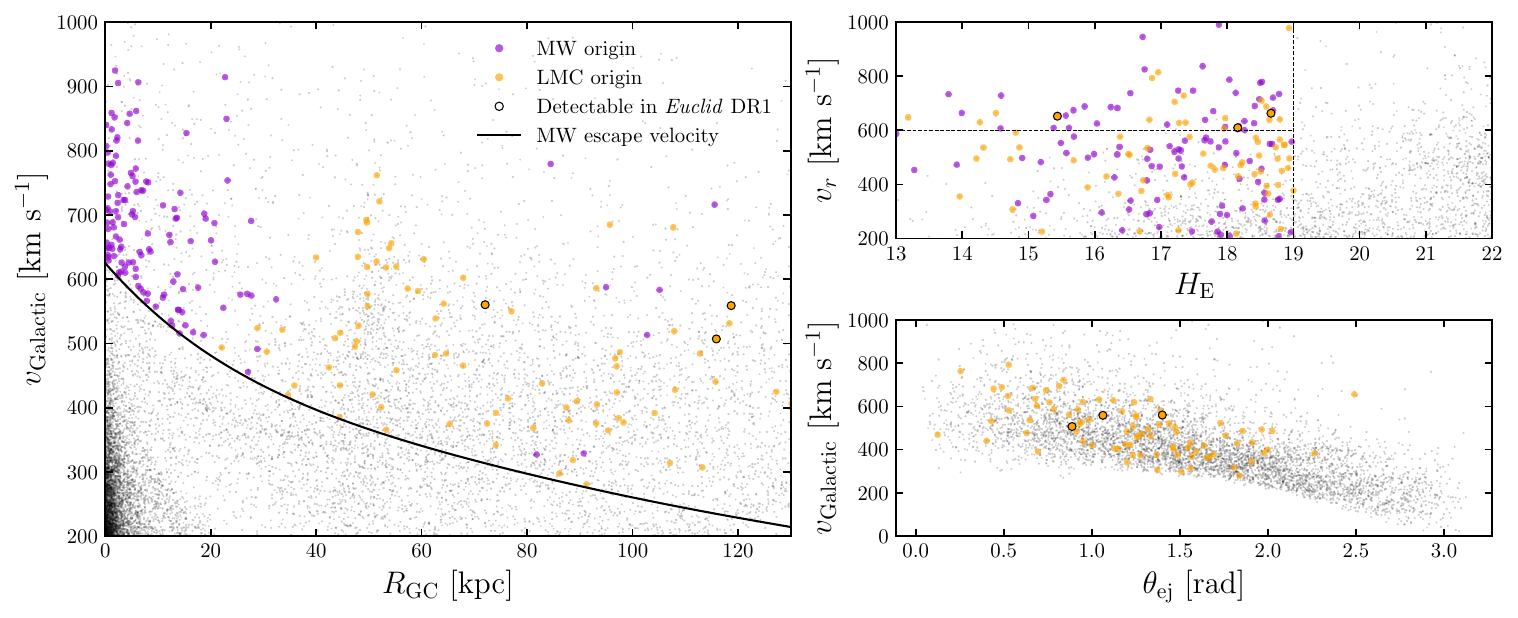}
    \caption{Properties of the simulated HVSs. Coloured points denote stars that pass \Euclid's magnitude limit for reliable RVs ($\HE < 19$) and that are unbound from the MW potential (left). The top right panel shows the \Euclid mock survey cuts on $\HE$ and heliocentric RV applied to the simulated population. The bottom right panel plots the total Galactic velocity of stars ejected from the LMC as a function of their launch angle $\theta_{\rm ej}$ with respect to the velocity vector of the LMC's orbit.}
    \label{fig:hvs_simulation_properties}
\end{figure*}

We show some general properties of these stars in Fig.~\ref{fig:hvs_simulation_properties}. In black are all simulated stars, and in colour are those that have $\HE<19$ and are unbound to the MW. The detected stars are plotted with a black outline, as in Fig.~\ref{fig:hvs_simulation_galactic}. The left panel plots the total velocity in the MW rest frame versus the distance from the GC. We can see a clear separation between stars of different origin. HVSs launched from the MW are generally at closer distances to the GC and have higher Galactic velocities. A velocity of $1000\,{\rm km\,s^{-1}} \approx 1\,{\rm kpc\,Myr^{-1}}$ could in principle carry these stars out to $R_{\rm GC} > 100\,{\rm kpc}$, but the implied flight times mean that massive stars evolve off the main sequence before reaching such distances. Less massive stars with longer lifetimes travel further out, but are too faint to be detectable.

At larger separations ($R_{\rm GC} \gtrsim 30\,{\rm kpc}$) and slower velocities we find HVSs ejected by the LMC. Their slower velocities are due to the lower mass of LMC$^*$, the black hole at the centre of the LMC with mass around $15\%$ that of Sgr A$^*$ \citep{Han_2025}. Still, the LMC is efficient at producing unbound stars due to its orbital motion. This effect is shown in the bottom right panel, which shows the Galactic velocity versus the launch angle $\theta_{\rm ej}$, measured with respect to the velocity vector of the LMC's orbital motion. Stars launched in the direction of the LMC orbit (small $\theta_{\rm ej}$) receive a roughly $300\,{\rm km\,s^{-1}}$ boost in the Galactic frame; these stars are more likely to be unbound. Thus most of the detectable stars have $\theta_{\rm ej} < \pi / 2$.

The top right panel shows the \Euclid survey selection cuts on $\HE$ and $v_{\mathrm{r}, {\rm helio}}$ applied to the simulated population. First, the distribution of MW stars suggests that the \Euclid survey is limited by footprint area, not magnitude limit. For ten MW stars detected in the HVS Survey, only one is detectable in DR1. However, the plot shows that many stars pass the survey cuts, denoted by the top left region of the plot bounded by the dashed lines. This is because the DR1 footprint area is only $13\%$ that of the HVS Survey. On the other hand, the distribution of unbound LMC stars peaks at lower $v_{\mathrm{r}, {\rm helio}}$, and therefore the \Euclid selection function only captures the tail of the distribution $v_{\mathrm{r}, {\rm helio}} > 600\,{\rm km\,s^{-1}}$. Although there are many unbound stars with $v_{\mathrm{r}, {\rm helio}} < 600\,{\rm km\,s^{-1}}$, contamination with halo stars makes it difficult to select them. Finding these stars may require a more comprehensive selection function, incorporating estimates for distance and metallicity using higher-resolution spectroscopy.

\subsection{Estimating the HVS birth rate}\label{section_hvs_rate}
\begin{figure}
    \centering
    \includegraphics[width=\linewidth]{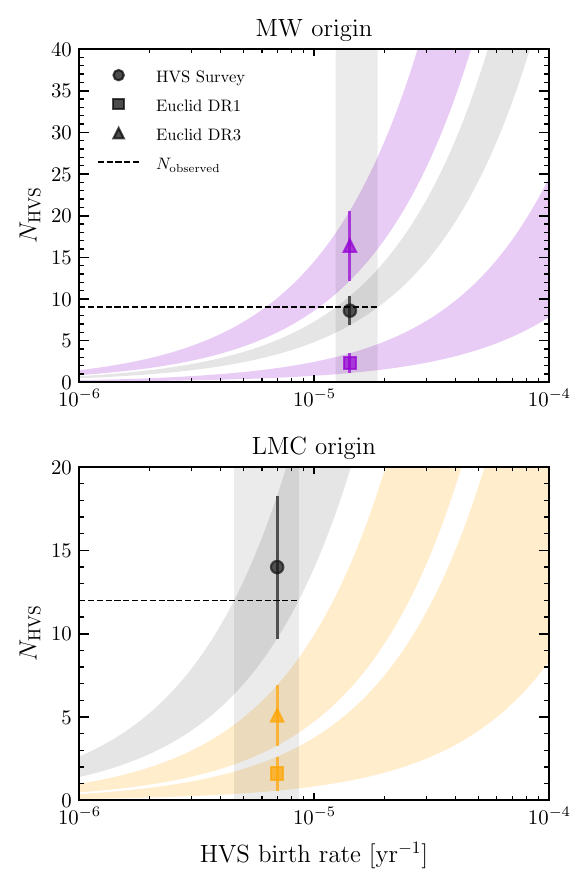}
    \caption{Number of expected HVS detections versus average birth rate, estimated from simulations. Points represent the mean number of HVSs detected in each mock survey, with $1\,\sigma$ uncertainties estimated from ten Monte Carlo realisations of our simulations. Shaded bands extrapolate the simulation results assuming the proportionality $N_{\rm HVS} \propto {\rm d}N_{\rm HVS}/{\rm d}t$. Grey bands represent the constraint on HVS birth rate estimated by calibrating simulation results with the HVS Survey.}
    \label{fig:hvs_birth_rate}
\end{figure}
\begin{figure}
    \centering
    \includegraphics[width=\linewidth]{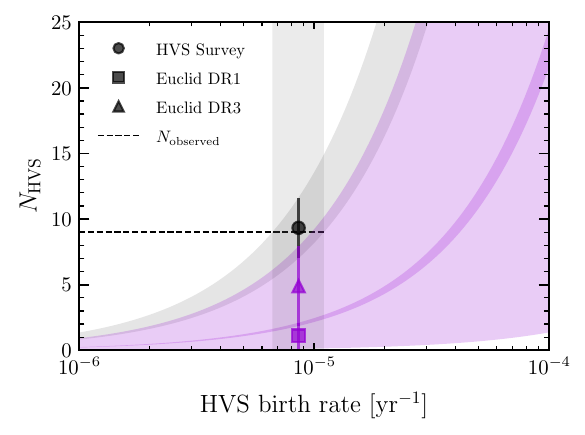}
    \caption{Same as Fig.~\ref{fig:hvs_birth_rate} for the MW, but with an empirical cut applied to the ejection velocity distribution at $v_{\rm ej} < 1000\,{\rm km\,s^{-1}}$. As a result, for the implied birth rate we would expect 0--2 detections in DR1 and 1--10 detections in DR3.}
    \label{fig:hvs_birth_rate_mw_cut}
\end{figure}
We performed ten Monte Carlo realisations of our simulations and measured the number of HVSs detected by survey and origin, estimating $1\,\sigma$ uncertainties as the standard deviation over all simulations. We measure the HVS birth rate from each simulation as the total number of unbound stars launched divided by the integration period. Past studies have taken the HVS birth rate to be equal in the MW and LMC, but we treat these as independent variables. Taking all other simulation parameters as constant, we assume the number of detected HVSs is proportional to the birth rate, $N_{\rm HVS} \propto \langle \dot{N}_{\rm HVS} \rangle$. Therefore, we can calibrate $N_{\rm HVS}$ measured from our simulations to the results of the HVS Survey, and obtain an estimate for the number of HVSs detectable in DR1 and the implied birth rate $\langle \dot{N}_{\rm HVS} \rangle$. Figure~\ref{fig:hvs_birth_rate} plots the number of HVSs detected by survey and origin from simulation results. The points represent the mean over all realisations with error bars for the $1\,\sigma$ spread. Coloured bands denote the expected number of detections as a function of birth rate, extrapolating from the simulation points and assuming $N_{\rm HVS} \propto \langle \dot{N}_{\rm HVS} \rangle$.

\cite{Han_2025} found that, of the 21 unbound HVSs discovered in the HVS Survey, seven can be confidently traced back to the MW and nine to the LMC centre. This leaves five stars with an ambiguous origin. For the purposes of this study, we assume the same ratio and take the total number to be nine and 12 from the MW and LMC, respectively. These are plotted as horizontal dashed lines in Fig.~\ref{fig:hvs_birth_rate}. We can now read off the range of birth rates over which our simulations would reproduce these detections. This yields $1.5^{+0.4}_{-0.3} \times 10^{-5}\,{\rm yr^{-1}}$ for the MW and $6.0^{+2.6}_{-1.4} \times 10^{-6}\,{\rm yr^{-1}}$ for the LMC. The LMC launches HVSs at a lower birth rate primarily because its central black hole is less massive than Sgr A$^*$. In the Hills mechanism, the characteristic ejection velocity scales as $v_{\rm ej} \propto M_{\rm bh}^{1/6}$, so an LMC black hole of mass \(6\times10^5\,M_\odot\) shifts the ejection velocity scale downward by a factor of $(6\times10^5/4\times10^6)^{1/6} \approx 0.73$ relative to the MW. Because the high-velocity tail of the ejection distribution is steep, this modest shift produces a much smaller fraction of unbound stars. This dominates over two effects that favor LMC-launched HVSs: the LMC's orbital motion, which can provide a \(300\,{\rm km\,s^{-1}}\) boost for stars ejected along its direction of motion but reduces the velocities of stars ejected in the opposite direction, and the LMC's Galactocentric distance of \(\approx 50\)\,kpc, which lowers the velocity required for a star to become unbound from the MW by only about \(200\,{\rm km\,s^{-1}}\).

The square points in Fig.~\ref{fig:hvs_birth_rate} show the number of expected detections in the DR1 survey. Given the constraints on birth rates estimated from the HVS Survey, we would expect 1--5 MW-origin and 0--3 LMC-origin detections in DR1. While the $1\,\sigma$ range of LMC stars is consistent with current detections (one, HVS3; \citealt{Edelmann_2005}), the implied MW birth rate predicts more MW stars in DR1 than have been identified so far in this study. For comparison, we perform the same calculation with a modified distribution of MW ejection velocities. We cut the distribution at $v_{\rm ej} = 1000\,{\rm km\,s^{-1}}$, as shown in Fig.~\ref{fig:v_ej_distribution}, motivated by an empirical lack of HVSs in this region. The result is shown in Fig.~\ref{fig:hvs_birth_rate_mw_cut}. The calibrated HVS birth rate becomes $8.3^{+2.7}_{-1.6}\times 10^{-6}\,{\rm yr^{-1}}$, and the expected number of detections in DR1 is 0--2.

\subsection{Predictions for Euclid DR3}
The 6-year nominal \Euclid survey, which began in February 2024, is expected to conclude in 2030, with its third and final data release (DR3) in 2031 \citep{EuclidSkyOverview}. The footprint of the EWS will exclude the Galactic and ecliptic planes (see Figure 14 in \citealt{EuclidSkyOverview}), providing grism spectra over 14\,000\,deg$^2$ of the halo sky.

Extending our mock DR1 survey selection function to the projected DR3 footprint, we can predict the number of detectable HVSs in the completed EWS. These predictions are denoted in Figs.~\ref{fig:hvs_birth_rate} and \ref{fig:hvs_birth_rate_mw_cut} with the triangle markers. For the calibrated birth rates, our conservative estimate predicts a $1\,\sigma$ detection range of 1--10 MW stars and 2--8 LMC stars in DR3. This implies a total detected sample of 3--18 HVSs.

We note that these estimates have relatively large fractional uncertainties, and the confirmed sample depends sensitively on the survey selection function, RV completeness, and contamination from fast-moving halo stars. Moreover, our simulations are subject to modelling uncertainties associated with assumptions about the LMC's orbital trajectory, the mass of its central BH and gravitational interactions with other structures near the GC. While we have based our simulations on measurements from existing work, a full MCMC fit incorporating uncertainties for all these measurements may provide more accurate uncertainties on our detection predictions. Thus far, all of our follow-up candidates have turned out to be fast-moving halo stars, or slow stars with spurious RVs in \Euclid; however, we have additional candidates from our RV catalogue (see Appendix \ref{section_candidates}) that we plan to follow up to confirm or deny their nature as HVSs. Therefore, the discrepancies between simulation and observation should not yet be interpreted as strong tension with the model. In future work, we plan to extend our search out to larger volume by incorporating estimates for distances to stars using stellar parameters measured from \Euclid spectroscopy. Our simulations suggest that this strategy may be sensitive to a larger fraction of the HVS population from both LMC and MW origins.

\section{Summary}\label{summary}
In this work, we have described the design and implementation of a pipeline to measure RVs of stars in DR1. We publish RV measurements for approximately 2 million stars in the footprint, consisting mostly of late-type halo stars, down to $\HE\approx 19$. We summarise our main results below.
\begin{itemize}
    \item We validate the performance of the pipeline by comparing with RV surveys from {\it Gaia} DR3 and DESI DR1, which probe bright and faint magnitudes, respectively. We find that 50\% (97\%) of stars in the catalogue have an RV error below 35\,km\,s$^{-1}$ (45\,km\,s$^{-1}$). The error rises for hotter stars due to broader spectral lines. The minimum RV error occurs for cool stars at $H_{\rm c}\approx 16$. At brighter magnitudes, saturation in the NISP photometry channel reduces the quality of extracted 1D spectra (Fig.~\ref{fig:snr_f_good}). At fainter magnitudes, the RV error rises due to lower S/N (Fig.~\ref{fig:rv_precision}).

    \item Validation of RVs reveals a systematic fluctuation in the NISP wavelength solution that is correlated with position on the sky (Fig.~\ref{fig:rv_bias_galactic}) and, equivalently, the time of observation (Fig.~\ref{fig:rv_bias_date}). We publish a correction to this bias by calculating offsets from {\it Gaia} and DESI RVs. A fix to this bias is being implemented in the SIR pipeline and will be applied in DR2. 

    \item We find that stars at close separations ($\lesssim 3''$) can be vulnerable to spurious RVs in \Euclid due to the slitless spectroscopy operating mode. We identify one such star with an extreme velocity [$v_{\mathrm{r}} = (-2000\pm 30)\,{\rm km\,s^{-1}}$], which is likely contaminated by the light from its neighbour (Figs.~\ref{fig:rv_fit_-433} and \ref{fig:-433_image}).

    \item We search for early-type HVSs consistent with a Hills ejection, selecting stars in the high-velocity tails of the distribution ($v_{\mathrm{r}} > 500\,{\rm km\,s^{-1}}$). We report on ground-based follow-up of eight candidates (Table~\ref{tab:follow-up-candidates}, Figs.~\ref{fig:mage_-846} and \ref{fig:-6280}), finding that all of our candidates are either fast-moving halo stars or stars with spurious fits caused by noisy \Euclid spectra or anomalous spectral features. Follow-up spectroscopy revealed that all eight of our candidates thus far are bound to the Galaxy.

    \item We perform simulations of HVS ejections from the MW and LMC, and apply a mock survey selection function to predict the detectability of HVSs in \Euclid. Calibrating detections with the HVS Survey, we derive an upper bound birth rate from each origin and make predictions for the number of detections. In DR1, our search should detect 0--5 HVSs with heliocentric $v_{\mathrm{r}} > 600\,{\rm km\,s^{-1}}$ and $\HE <19$ (Figs.~\ref{fig:hvs_birth_rate} and \ref{fig:hvs_birth_rate_mw_cut}). The completed EWS will find 3--18 stars. Simulations reveal that our \Euclid search is limited by footprint area for MW stars, and by magnitude depth for LMC stars (Fig.~\ref{fig:hvs_simulation_properties}). These results motivate a more comprehensive search strategy that incorporates estimates for distance using \Euclid spectroscopy.
\end{itemize}

\begin{acknowledgements}
The authors thank Else Starkenburg for a detailed referee report that improved the quality of this manuscript. We thank Hagai Perets for valuable discussions surrounding the dynamics and detectability of hypervelocity stars. This work has made use of data from the European Space Agency (ESA) missions \Euclid (\href{https://www.cosmos.esa.int/euclid}{https://www.cosmos.esa.int/euclid}), processed by the Euclid Consortium (\href{https://www.euclid-ec.org/}{https://www.euclid-ec.org/}), and {\it Gaia} (\href{https://www.cosmos.esa.int/web/gaia}{https://www.cosmos.esa.int/web/gaia}), processed by the {\it Gaia} Data Processing and Analysis Consortium (DPAC, esa.int). Funding for the DPAC has been provided by national institutions, in particular the institutions participating in the {\it Gaia} Multilateral Agreement.
\AckDRone
\AckDatalabs
\AckEC
\end{acknowledgements}

\bibliography{Euclid,main,DR1-extra}

@ARTICLE{DR1-TP024,
        author ={{Euclid Collaboration: Fumana}, M. and {Copin}, Y. and {Appleton}, P. and others},
        title = "{Euclid Data Release 1 (DR1). SIR spectroscopic calibration}",
        journal = {A\&A, submitted},
        year = 2026,
        archivePrefix = {arXiv},
        eprint = {2611.17305},
        url = {https://arxiv.org/abs/2611.17305}
        }

@ARTICLE{DR1-TP025,
        author ={{Euclid Collaboration: Le Brun}, V. and {Bethermin}, M. and {Moresco}, M. and others},
        title = "{Euclid Data Release 1 (DR1). Performance of the redshift measurement and spectroscopic analysis}",
        journal = {A\&A, submitted},
        year = 2026,
        archivePrefix = {arXiv},
        eprint = {2611.17960},
        url = {https://arxiv.org/abs/2611.17960}
        }

@ARTICLE{DR1-TP026b,
        author ={{Euclid Collaboration: Schirmer}, M. and {Paterson}, K. and {Altieri}, B.  and others},
        title = "{Euclid Data Release (DR1). Spacecraft performance in the L2 environment}",
        journal = {A\&A, submitted},
        year = 2026
        }

@ARTICLE{Q1-TP004,
       author = {{Euclid Collaboration: Romelli}, E. and {K\"ummel}, M. and {Dole}, H. and others},
       title = "{Euclid Quick Data Release (Q1). IV. From images to multi-wavelength catalogues: The Euclid MERge processing function}",
      journal = {\aap},
         year = 2026,
        month = jun,
       volume = {711},
          eid = {A4},
        pages = {A4},
          doi = {10.1051/0004-6361/202554586},
       adsurl = {https://ui.adsabs.harvard.edu/abs/2026A&A...711A...4E}
}

@ARTICLE{Q1-TP005,
       author = {{Euclid Collaboration: Tucci}, M. and {Paltani}, S. and {Hartley}, W.~G. and others},
       title = "{Euclid Quick Data Release (Q1). V. Photometric redshifts and physical properties of galaxies through the PHZ processing function}",
      journal = {\aap},
         year = 2026,
        month = jun,
       volume = {711},
          eid = {A5},
        pages = {A5},
          doi = {10.1051/0004-6361/202554588},
       adsurl = {https://ui.adsabs.harvard.edu/abs/2026A&A...711A...5E}
}

@ARTICLE{Q1-TP006,
       author = {{Euclid Collaboration: Copin}, Y. and {Fumana}, M. and {Mancini}, C. and others},
       title = "{Euclid Quick Data Release (Q1). VI. From spectrograms to spectra: The SIR spectroscopic processing function}",
      journal = {\aap},
         year = 2026,
        month = jun,
       volume = {711},
          eid = {A6},
        pages = {A6},
          doi = {10.1051/0004-6361/202554627},
       adsurl = {https://ui.adsabs.harvard.edu/abs/2026A&A...711A...6E}
}

@ARTICLE{Q1-TP007,
       author = {{Euclid Collaboration: Le Brun}, V. and {Bethermin}, M. and {Moresco}, M. and others},
       title = "{Euclid Quick Data Release (Q1). VII. Characteristics and limitations of the spectroscopic measurements}",
      journal = {\aap},
         year = 2026,
        month = jun,
       volume = {711},
          eid = {A7},
        pages = {A7},
          doi = {10.1051/0004-6361/202554607},
       adsurl = {https://ui.adsabs.harvard.edu/abs/2026A&A...711A...7E}
}

@ARTICLE{EuclidSkyOverview,
author = {{Euclid Collaboration: Mellier}, Y. and {Abdurro'uf} and {Acevedo~Barroso}, J.A. and others},
	title = {Euclid - I. Overview of the Euclid mission},
	DOI= "10.1051/0004-6361/202450810",
	url= "https://doi.org/10.1051/0004-6361/202450810",
	journal = {A\&A},
	year = 2025,
	volume = 697,
	pages = "A1",
}

@ARTICLE{EuclidSkyVIS,
author = {{Euclid Collaboration: Cropper}, M. and {Al-Bahlawan}, A. and {Amiaux}, J. and others},
	title = {Euclid - II. The VIS instrument},
	DOI= "10.1051/0004-6361/202450996",
	url= "https://doi.org/10.1051/0004-6361/202450996",
	journal = {A\&A},
	year = 2025,
	volume = 697,
	pages = "A2",
}

@ARTICLE{EuclidSkyNISP,
author = {{Euclid Collaboration: Jahnke}, K. and {Gillard}, W. and {Schirmer}, M. and others},
	title = {Euclid - III. The NISP Instrument},
	DOI= "10.1051/0004-6361/202450786",
	url= "https://doi.org/10.1051/0004-6361/202450786",
	journal = {A\&A},
	year = 2025,
	volume = 697,
	pages = "A3",
}

@misc{DR1cite,
author = "{Euclid Data Release 1}",
howpublished = "\url{https://doi.org/10.57780/esa-d079c51}",
year = 2026
}

@ARTICLE{Paterson-EP32,
       author = {{Euclid Collaboration: Paterson}, K. and {Schirmer}, M. and {Copin}, Y. and others},
        title = "{Euclid preparation. XXVII. A UV-NIR spectral atlas of compact planetary nebulae for wavelength calibration}",
      journal = {\aap},
         year = 2023,
        month = jun,
       volume = {674},
          eid = {A172},
        pages = {A172},
          doi = {10.1051/0004-6361/202346252},
archivePrefix = {arXiv},
       eprint = {2303.15525},
 primaryClass = {astro-ph.GA},
       adsurl = {https://ui.adsabs.harvard.edu/abs/2023A&A...674A.172E}
}

@ARTICLE{Schirmer-EP18,
       author = {{Euclid Collaboration: Schirmer}, M. and {Jahnke}, K. and {Seidel}, G. and others},
        title = "{Euclid preparation. XVIII. The NISP photometric system}",
      journal = {\aap},
         year = 2022,
        month = jun,
       volume = {662},
          eid = {A92},
        pages = {A92},
          doi = {10.1051/0004-6361/202142897},
archivePrefix = {arXiv},
       eprint = {2203.01650},
 primaryClass = {astro-ph.IM},
       adsurl = {https://ui.adsabs.harvard.edu/abs/2022A&A...662A..92E}
}

@INPROCEEDINGS{Cropper16,
       author = {{Cropper}, Mark and {Pottinger}, S. and {Niemi}, S. and {Azzollini}, R. and {Denniston}, J. and {Szafraniec}, M. and {Awan}, S. and {Mellier}, Y. and {Berthe}, M. and {Martignac}, J. and {Cara}, C. and {Di Giorgio}, A. -M. and {Sciortino}, A. and {Bozzo}, E. and {Genolet}, L. and {Cole}, R. and {Philippon}, A. and {Hailey}, M. and {Hunt}, T. and {Swindells}, I. and {Holland}, A. and {Gow}, J. and {Murray}, N. and {Hall}, D. and {Skottfelt}, J. and {Amiaux}, J. and {Laureijs}, R. and {Racca}, G. and {Salvignol}, J. -C. and {Short}, A. and {Lorenzo Alvarez}, J. and {Kitching}, T. and {Hoekstra}, H. and {Massey}, R. and {Israel}, H.},
        title = "{VIS: the visible imager for Euclid}",
    booktitle = {Space Telescopes and Instrumentation 2016: Optical, Infrared, and Millimeter Wave},
         year = 2016,
       editor = {{MacEwen}, Howard A. and {Fazio}, Giovanni G. and {Lystrup}, Makenzie and {Batalha}, Natalie and {Siegler}, Nicholas and {Tong}, Edward C.},
       series = {SPIE Conf. Ser.},
       volume = {9904},
        month = jul,
          eid = {99040Q},
        pages = {99040Q},
          doi = {10.1117/12.2234739},
archivePrefix = {arXiv},
       eprint = {1608.08603},
 primaryClass = {astro-ph.IM},
       adsurl = {https://ui.adsabs.harvard.edu/abs/2016SPIE.9904E..0QC}
}

@ARTICLE{Brown_2006,
       author = {{Brown}, Warren R. and {Geller}, Margaret J. and {Kenyon}, Scott J. and {Kurtz}, Michael J.},
        title = "{Hypervelocity Stars. I. The Spectroscopic Survey}",
      journal = {\apj},
         year = 2006,
        month = aug,
       volume = {647},
       number = {1},
        pages = {303-311},
          doi = {10.1086/505165},
archivePrefix = {arXiv},
       eprint = {astro-ph/0604111},
 primaryClass = {astro-ph},
       adsurl = {https://ui.adsabs.harvard.edu/abs/2006ApJ...647..303B}
}

@ARTICLE{Edelmann_2005,
       author = {{Edelmann}, H. and {Napiwotzki}, R. and {Heber}, U. and {Christlieb}, N. and {Reimers}, D.},
        title = "{HE 0437-5439: An Unbound Hypervelocity Main-Sequence B-Type Star}",
      journal = {\apjl},
         year = 2005,
        month = dec,
       volume = {634},
       number = {2},
        pages = {L181-L184},
          doi = {10.1086/498940},
archivePrefix = {arXiv},
       eprint = {astro-ph/0511321},
 primaryClass = {astro-ph},
       adsurl = {https://ui.adsabs.harvard.edu/abs/2005ApJ...634L.181E}
}

@ARTICLE{Hills_1988,
       author = {{Hills}, J.~G.},
        title = "{Hyper-velocity and tidal stars from binaries disrupted by a massive Galactic black hole}",
      journal = {\nat},
         year = 1988,
        month = feb,
       volume = {331},
       number = {6158},
        pages = {687-689},
          doi = {10.1038/331687a0},
       adsurl = {https://ui.adsabs.harvard.edu/abs/1988Natur.331..687H}
}

@ARTICLE{Katz_2025,
       author = {{Katz}, D. and {G{\'o}mez}, A. and {Caffau}, E. and {Bonifacio}, P. and {Hottier}, C. and {Vanel}, O. and {Soubiran}, C. and {Panuzzo}, P. and {Chosson}, D. and {Sartoretti}, P. and {Lallement}, R. and {Di Matteo}, P. and {Haywood}, M. and {Robichon}, N. and {Baker}, S. and {Barbier}, A. and {Bashi}, D. and {Benson}, K. and {Blomme}, R. and {Brouillet}, N. and {Casamiquella}, L. and {Chemin}, L. and {Cropper}, M. and {Damerdji}, Y. and {Dolding}, C. and {Faigler}, S. and {Fr{\'e}mat}, Y. and {Gosset}, E. and {Guerrier}, A. and {Haigron}, R. and {Huckle}, H.~E. and {Leclerc}, N. and {Lobel}, A. and {Marchal}, O. and {Mazeh}, T. and {Mints}, A. and {Royer}, F. and {Seabroke}, G.~M. and {Smith}, M. and {Snaith}, O. and {Th{\'e}venin}, F. and {Weingrill}, K.},
        title = "{Gaia DR3 high radial velocity stars: Genuine fast-moving objects or outliers?}",
      journal = {\aap},
         year = 2025,
        month = dec,
       volume = {704},
          eid = {A294},
        pages = {A294},
          doi = {10.1051/0004-6361/202556602},
archivePrefix = {arXiv},
       eprint = {2603.02850},
 primaryClass = {astro-ph.SR},
       adsurl = {https://ui.adsabs.harvard.edu/abs/2025A&A...704A.294K}
}

@ARTICLE{Blaauw:1961,
       author = {{Blaauw}, A.},
        title = "{On the origin of the O- and B-type stars with high velocities (the ``run-away'' stars), and some related problems}",
      journal = {\bain},
         year = 1961,
        month = may,
       volume = {15},
        pages = {265},
       adsurl = {https://ui.adsabs.harvard.edu/abs/1961BAN....15..265B}
}

@ARTICLE{Leonard:1991,
       author = {{Leonard}, Peter J.~T.},
        title = "{The Maximum Possible Velocity of Dynamically Ejected Runaway Stars}",
      journal = {\aj},
         year = 1991,
        month = feb,
       volume = {101},
        pages = {562},
          doi = {10.1086/115704},
       adsurl = {https://ui.adsabs.harvard.edu/abs/1991AJ....101..562L}
}

@ARTICLE{PHOENIX,
       author = {{Husser}, T.-O. and {Wende-von Berg}, S. and {Dreizler}, S. and {Homeier}, D. and {Reiners}, A. and {Barman}, T. and {Hauschildt}, P.~H.},
        title = "{A new extensive library of PHOENIX stellar atmospheres and synthetic spectra}",
      journal = {\aap},
         year = 2013,
        month = may,
       volume = {553},
          eid = {A6},
        pages = {A6},
          doi = {10.1051/0004-6361/201219058},
archivePrefix = {arXiv},
       eprint = {1303.5632},
 primaryClass = {astro-ph.SR},
       adsurl = {https://ui.adsabs.harvard.edu/abs/2013A&A...553A...6H}
}

@ARTICLE{Erkal_2019,
       author = {{Erkal}, Denis and {Boubert}, Douglas and {Gualandris}, Alessia and {Evans}, N. Wyn and {Antonini}, Fabio},
        title = "{A hypervelocity star with a Magellanic origin}",
      journal = {\mnras},
         year = 2019,
        month = feb,
       volume = {483},
       number = {2},
        pages = {2007-2013},
          doi = {10.1093/mnras/sty2674},
archivePrefix = {arXiv},
       eprint = {1804.10197},
 primaryClass = {astro-ph.GA},
       adsurl = {https://ui.adsabs.harvard.edu/abs/2019MNRAS.483.2007E}
}

@ARTICLE{Katz_2023,
       author = {{Katz}, D. and {Sartoretti}, P. and {Guerrier}, A. and {Panuzzo}, P. and {Seabroke}, G.~M. and {Th{\'e}venin}, F. and {Cropper}, M. and {Benson}, K. and {Blomme}, R. and {Haigron}, R. and {Marchal}, O. and {Smith}, M. and {Baker}, S. and {Chemin}, L. and {Damerdji}, Y. and {David}, M. and {Dolding}, C. and {Fr{\'e}mat}, Y. and {Gosset}, E. and {Jan{\ss}en}, K. and {Jasniewicz}, G. and {Lobel}, A. and {Plum}, G. and {Samaras}, N. and {Snaith}, O. and {Soubiran}, C. and {Vanel}, O. and {Zwitter}, T. and {Antoja}, T. and {Arenou}, F. and {Babusiaux}, C. and {Brouillet}, N. and {Caffau}, E. and {Di Matteo}, P. and {Fabre}, C. and {Fabricius}, C. and {Fragkoudi}, F. and {Haywood}, M. and {Huckle}, H.~E. and {Hottier}, C. and {Lasne}, Y. and {Leclerc}, N. and {Mastrobuono-Battisti}, A. and {Royer}, F. and {Teyssier}, D. and {Zorec}, J. and {Crifo}, F. and {Jean-Antoine Piccolo}, A. and {Turon}, C. and {Viala}, Y.},
        title = "{Gaia Data Release 3. Properties and validation of the radial velocities}",
      journal = {\aap},
         year = 2023,
        month = jun,
       volume = {674},
          eid = {A5},
        pages = {A5},
          doi = {10.1051/0004-6361/202244220},
archivePrefix = {arXiv},
       eprint = {2206.05902},
 primaryClass = {astro-ph.GA},
       adsurl = {https://ui.adsabs.harvard.edu/abs/2023A&A...674A...5K}
}

@ARTICLE{Brown_2015,
       author = {{Brown}, Warren R.},
        title = "{Hypervelocity Stars}",
      journal = {\araa},
         year = 2015,
        month = aug,
       volume = {53},
        pages = {15-49},
          doi = {10.1146/annurev-astro-082214-122230},
       adsurl = {https://ui.adsabs.harvard.edu/abs/2015ARA&A..53...15B}
}

@ARTICLE{Boubert_2019,
       author = {{Boubert}, D. and {Strader}, J. and {Aguado}, D. and {Seabroke}, G. and {Koposov}, S.~E. and {Sanders}, J.~L. and {Swihart}, S. and {Chomiuk}, L. and {Evans}, N.~W.},
        title = "{Lessons from the curious case of the `fastest' star in Gaia DR2}",
      journal = {\mnras},
         year = 2019,
        month = jun,
       volume = {486},
       number = {2},
        pages = {2618-2630},
          doi = {10.1093/mnras/stz253},
archivePrefix = {arXiv},
       eprint = {1901.10460},
 primaryClass = {astro-ph.SR},
       adsurl = {https://ui.adsabs.harvard.edu/abs/2019MNRAS.486.2618B}
}

@ARTICLE{Brown_2005,
       author = {{Brown}, Warren R. and {Geller}, Margaret J. and {Kenyon}, Scott J. and {Kurtz}, Michael J.},
        title = "{Discovery of an Unbound Hypervelocity Star in the Milky Way Halo}",
      journal = {\apjl},
         year = 2005,
        month = mar,
       volume = {622},
       number = {1},
        pages = {L33-L36},
          doi = {10.1086/429378},
archivePrefix = {arXiv},
       eprint = {astro-ph/0501177},
 primaryClass = {astro-ph},
       adsurl = {https://ui.adsabs.harvard.edu/abs/2005ApJ...622L..33B}
}

@ARTICLE{Brown_2014,
       author = {{Brown}, Warren R. and {Geller}, Margaret J. and {Kenyon}, Scott J.},
        title = "{MMT Hypervelocity Star Survey. III. The Complete Survey}",
      journal = {\apj},
         year = 2014,
        month = may,
       volume = {787},
       number = {1},
          eid = {89},
        pages = {89},
          doi = {10.1088/0004-637X/787/1/89},
archivePrefix = {arXiv},
       eprint = {1401.7342},
 primaryClass = {astro-ph.SR},
       adsurl = {https://ui.adsabs.harvard.edu/abs/2014ApJ...787...89B}
}

@ARTICLE{Zheng_2014,
       author = {{Zheng}, Zheng and {Carlin}, Jeffrey L. and {Beers}, Timothy C. and {Deng}, Licai and {Grillmair}, Carl J. and {Guhathakurta}, Puragra and {L{\'e}pine}, S{\'e}bastien and {Newberg}, Heidi Jo and {Yanny}, Brian and {Zhang}, Haotong and {Liu}, Chao and {Jin}, Ge and {Zhang}, Yong},
        title = "{The First Hypervelocity Star from the LAMOST Survey}",
      journal = {\apjl},
         year = 2014,
        month = apr,
       volume = {785},
       number = {2},
          eid = {L23},
        pages = {L23},
          doi = {10.1088/2041-8205/785/2/L23},
archivePrefix = {arXiv},
       eprint = {1401.5063},
 primaryClass = {astro-ph.GA},
       adsurl = {https://ui.adsabs.harvard.edu/abs/2014ApJ...785L..23Z}
}

@ARTICLE{Cavieres_2026,
       author = {{Cavieres}, Manuel and {Koposov}, Sergey E. and {Rossi}, Elena Maria and {Penoyre}, Zephyr and {Verberne}, Sill},
        title = "{Discovery of Galactic-centre-ejected star in DESI DR1}",
      journal = {\aap},
         year = 2026,
        month = may,
       volume = {709},
          eid = {A117},
        pages = {A117},
          doi = {10.1051/0004-6361/202659104},
archivePrefix = {arXiv},
       eprint = {2601.19866},
 primaryClass = {astro-ph.GA},
       adsurl = {https://ui.adsabs.harvard.edu/abs/2026A&A...709A.117C}
}

@inproceedings{MagE_Spectrograph,
  author    = {Marshall, J. L. and Burles, S. and Thompson, I. B. and
               Shectman, S. A. and Bigelow, B. C. and Burley, G. and
               Birk, C. and Estrada, J. and Jones, P. and Smith, M. and
               Kowal, V. and Castillo, J. and Storts, R. and Ortiz, G. and
               McLean, I. S. and Casali, M. M.},
  title     = {The MagE Spectrograph},
  booktitle = {Ground-based and Airborne Instrumentation for Astronomy II},
  editor    = {McLean, Ian S. and Casali, Mark M.},
  series    = {SPIE Conf. Ser.},
  volume     = {7014},
  pages      = {70140F},
  year       = {2008},
  doi        = {10.1117/12.789972},
  publisher  = {SPIE},
  address    = {Marseille, France}
}

@ARTICLE{Pyepit,
       author = {{Prochaska}, J. and {Hennawi}, Joseph and {Westfall}, Kyle and {Cooke}, Ryan and {Wang}, Feige and {Hsyu}, Tiffany and {Davies}, Frederick and {Farina}, Emanuele and {Pelliccia}, Debora},
        title = "{PypeIt: The Python Spectroscopic Data Reduction Pipeline}",
      journal = {JOSS},
         year = 2020,
        month = dec,
       volume = {5},
       number = {56},
          eid = {2308},
        pages = {2308},
          doi = {10.21105/joss.02308},
archivePrefix = {arXiv},
       eprint = {2005.06505},
 primaryClass = {astro-ph.IM},
       adsurl = {https://ui.adsabs.harvard.edu/abs/2020JOSS....5.2308P}
}

@ARTICLE{Tlusty,
       author = {{Lanz}, Thierry and {Hubeny}, Ivan},
        title = "{A Grid of NLTE Line-blanketed Model Atmospheres of Early B-Type Stars}",
      journal = {\apjs},
         year = 2007,
        month = mar,
       volume = {169},
       number = {1},
        pages = {83-104},
          doi = {10.1086/511270},
archivePrefix = {arXiv},
       eprint = {astro-ph/0611891},
 primaryClass = {astro-ph},
       adsurl = {https://ui.adsabs.harvard.edu/abs/2007ApJS..169...83L}
}

@ARTICLE{Koposov:2026,
       author = {{Koposov}, Sergey and {Li}, Ting S. and {Allende Prieto}, C. and {Medina}, G.~E. and {Sandford}, N. and {Aguado}, D. and {Beraldo e Silva}, L. e. and {Bystr{\"o}m}, A. and {Cooper}, A.~P. and {Dey}, Arjun and {Frenk}, C.~S. and {Kizhuprakkat}, N. and {Li}, S. and {Najita}, J. and {Riley}, A.~H. and {Silva}, D.~R. and {Thomas}, G. and {Valluri}, M. and {Aguilar}, J. and {Ahlen}, S. and {Bianchi}, D. and {Brooks}, D. and {Claybaugh}, T. and {Cole}, S. and {Cuceu}, A. and {de la Macorra}, A. and {Della Costa}, J. and {Dey}, Biprateep and {Doel}, P. and {Font-Ribera}, A. and {Edelstein}, J. and {Forero-Romero}, J.~E. and {Gazta{\~n}aga}, E. and {Gontcho a Gontcho}, S. and {Gutierrez}, G. and {Guy}, J. and {Honscheid}, K. and {Jimenez}, J. and {Kehoe}, R. and {Kirkby}, D. and {Kisner}, T. and {Kremin}, A. and {Lahav}, O. and {Landriau}, M. and {Guillou}, L. Le and {Leauthaud}, A. and {Levi}, M.~E. and {Manera}, M. and {Meisner}, A. and {Miquel}, R. and {Moustakas}, J. and {Nadathur}, S. and {Palanque-Delabrouille}, N. and {Percival}, W.~J. and {Prada}, F. and {P{\'e}rez-R{\`a}fols}, I. and {Rossi}, G. and {Sanchez}, E. and {Schlafly}, E.~F. and {Schlegel}, D. and {Seo}, H. and {Sharples}, R. and {Silber}, J. and {Sprayberry}, D. and {Tarl'e}, G. and {Weaver}, B.~A. and {Zhou}, R. and {Zou}, H.},
        title = "{DESI Data Release 1: Stellar Catalogue}",
      journal = {OJAp},
         year = 2026,
        month = jan,
       volume = {9},
        pages = {55260},
          doi = {10.33232/001c.155260},
archivePrefix = {arXiv},
       eprint = {2505.14787},
 primaryClass = {astro-ph.GA},
       adsurl = {https://ui.adsabs.harvard.edu/abs/2026OJAp....955260K}
}

@ARTICLE{Culpan:2021,
       author = {{Culpan}, R. and {Pelisoli}, I. and {Geier}, S.},
        title = "{Clean catalogues of blue horizontal-branch stars using Gaia EDR3}",
      journal = {\aap},
         year = 2021,
        month = oct,
       volume = {654},
          eid = {A107},
        pages = {A107},
          doi = {10.1051/0004-6361/202040074},
archivePrefix = {arXiv},
       eprint = {2108.05172},
 primaryClass = {astro-ph.SR},
       adsurl = {https://ui.adsabs.harvard.edu/abs/2021A&A...654A.107C}
}

@ARTICLE{Behr:2000,
       author = {{Behr}, Bradford B. and {Cohen}, Judith G. and {McCarthy}, James K.},
        title = "{Rotations and Abundances of Blue Horizontal-Branch Stars in Globular Cluster M15}",
      journal = {\apjl},
         year = 2000,
        month = mar,
       volume = {531},
       number = {1},
        pages = {L37-L40},
          doi = {10.1086/312524},
archivePrefix = {arXiv},
       eprint = {astro-ph/0002119},
 primaryClass = {astro-ph},
       adsurl = {https://ui.adsabs.harvard.edu/abs/2000ApJ...531L..37B}
}

@ARTICLE{Kafando:2016,
       author = {{Kafando}, I. and {LeBlanc}, F. and {Robert}, C.},
        title = "{Detailed abundance analysis of five field blue horizontal-branch stars}",
      journal = {\mnras},
         year = 2016,
        month = jun,
       volume = {459},
       number = {1},
        pages = {871-879},
          doi = {10.1093/mnras/stw653},
       adsurl = {https://ui.adsabs.harvard.edu/abs/2016MNRAS.459..871K}
}

@ARTICLE{Huang:2017,
       author = {{Huang}, Y. and {Liu}, X.-W. and {Zhang}, H.-W. and {Chen}, B.-Q. and {Xiang}, M.-S. and {Wang}, C. and {Yuan}, H.-B. and {Tian}, Z.-J. and {Li}, Y.-B. and {Wang}, B.},
        title = "{Discovery of Two New Hypervelocity Stars from the LAMOST Spectroscopic Surveys}",
      journal = {\apjl},
         year = 2017,
        month = sep,
       volume = {847},
       number = {1},
          eid = {L9},
        pages = {L9},
          doi = {10.3847/2041-8213/aa894b},
archivePrefix = {arXiv},
       eprint = {1708.08602},
 primaryClass = {astro-ph.GA},
       adsurl = {https://ui.adsabs.harvard.edu/abs/2017ApJ...847L...9H}
}

@ARTICLE{Koposov:2020,
       author = {{Koposov}, Sergey E. and {Boubert}, Douglas and {Li}, Ting S. and {Erkal}, Denis and {Da Costa}, Gary S. and {Zucker}, Daniel B. and {Ji}, Alexander P. and {Kuehn}, Kyler and {Lewis}, Geraint F. and {Mackey}, Dougal and {Simpson}, Jeffrey D. and {Shipp}, Nora and {Wan}, Zhen and {Belokurov}, Vasily and {Bland-Hawthorn}, Joss and {Martell}, Sarah L. and {Nordlander}, Thomas and {Pace}, Andrew B. and {De Silva}, Gayandhi M. and {Wang}, Mei-Yu and {S5 Collaboration}},
        title = "{Discovery of a nearby 1700 km s$^{-1}$ star ejected from the Milky Way by Sgr A*}",
      journal = {\mnras},
         year = 2020,
        month = jan,
       volume = {491},
       number = {2},
        pages = {2465-2480},
          doi = {10.1093/mnras/stz3081},
archivePrefix = {arXiv},
       eprint = {1907.11725},
 primaryClass = {astro-ph.GA},
       adsurl = {https://ui.adsabs.harvard.edu/abs/2020MNRAS.491.2465K}
}

@ARTICLE{Bovy:2012,
       author = {{Bovy}, Jo and {Allende Prieto}, Carlos and {Beers}, Timothy C. and {Bizyaev}, Dmitry and {da Costa}, Luiz N. and {Cunha}, Katia and {Ebelke}, Garrett L. and {Eisenstein}, Daniel J. and {Frinchaboy}, Peter M. and {Garc{\'\i}a P{\'e}rez}, Ana Elia and {Girardi}, L{\'e}o and {Hearty}, Fred R. and {Hogg}, David W. and {Holtzman}, Jon and {Maia}, Marcio A.~G. and {Majewski}, Steven R. and {Malanushenko}, Elena and {Malanushenko}, Viktor and {M{\'e}sz{\'a}ros}, Szabolcs and {Nidever}, David L. and {O'Connell}, Robert W. and {O'Donnell}, Christine and {Oravetz}, Audrey and {Pan}, Kaike and {Rocha-Pinto}, Helio J. and {Schiavon}, Ricardo P. and {Schneider}, Donald P. and {Schultheis}, Mathias and {Skrutskie}, Michael and {Smith}, Verne V. and {Weinberg}, David H. and {Wilson}, John C. and {Zasowski}, Gail},
        title = "{The Milky Way's Circular-velocity Curve between 4 and 14 kpc from APOGEE data}",
      journal = {\apj},
         year = 2012,
        month = nov,
       volume = {759},
       number = {2},
          eid = {131},
        pages = {131},
          doi = {10.1088/0004-637X/759/2/131},
archivePrefix = {arXiv},
       eprint = {1209.0759},
 primaryClass = {astro-ph.GA},
       adsurl = {https://ui.adsabs.harvard.edu/abs/2012ApJ...759..131B}
}

@ARTICLE{Hogg:2005,
       author = {{Hogg}, David W. and {Blanton}, Michael R. and {Roweis}, Sam T. and {Johnston}, Kathryn V.},
        title = "{Modeling Complete Distributions with Incomplete Observations: The Velocity Ellipsoid from Hipparcos Data}",
      journal = {\apj},
         year = 2005,
        month = aug,
       volume = {629},
       number = {1},
        pages = {268-275},
          doi = {10.1086/431572},
archivePrefix = {arXiv},
       eprint = {astro-ph/0505057},
 primaryClass = {astro-ph},
       adsurl = {https://ui.adsabs.harvard.edu/abs/2005ApJ...629..268H}
}

@ARTICLE{Haywood:2018,
       author = {{Haywood}, M. and {Di Matteo}, P. and {Lehnert}, M.~D. and {Snaith}, O. and {Khoperskov}, S. and {G{\'o}mez}, A.},
        title = "{In Disguise or Out of Reach: First Clues about In Situ and Accreted Stars in the Stellar Halo of the Milky Way from Gaia DR2}",
      journal = {\apj},
         year = 2018,
        month = aug,
       volume = {863},
       number = {2},
          eid = {113},
        pages = {113},
          doi = {10.3847/1538-4357/aad235},
archivePrefix = {arXiv},
       eprint = {1805.02617},
 primaryClass = {astro-ph.GA},
       adsurl = {https://ui.adsabs.harvard.edu/abs/2018ApJ...863..113H}
}

@ARTICLE{Bystrom:2025,
       author = {{Bystr{\"o}m}, Amanda and {Koposov}, Sergey E. and {Lilleengen}, Sophia and {Li}, Ting S. and {Bell}, Eric and {Beraldo e Silva}, Leandro and {Carrillo}, Andreia and {Chandra}, Vedant and {Gnedin}, Oleg Y. and {Han}, Jiwon Jesse and {Medina}, Gustavo E. and {Najita}, Joan and {Riley}, Alexander H. and {Thomas}, Guillaume and {Valluri}, Monica and {Aguilar}, Jessica N. and {Ahlen}, Steven and {Allende Prieto}, Carlos and {Brooks}, David and {Claybaugh}, Todd and {Cole}, Shaun and {Dawson}, Kyle and {de la Macorra}, Axel and {Font-Ribera}, Andreu and {Forero-Romero}, Jaime E. and {Gazta{\~n}aga}, Enrique and {Gontcho}, Satya Gontcho A. and {Kremin}, Anthony and {Lambert}, Andrew and {Landriau}, Martin and {Le Guillou}, Laurent and {Levi}, Michael E. and {Meisner}, Aaron and {Miquel}, Ramon and {Moustakas}, John and {Prada}, Francisco and {P{\'e}rez-R{\`a}fols}, Ignasi and {Rossi}, Graziano and {Sanchez}, Eusebio and {Schlegel}, David and {Schubnell}, Michael and {Sprayberry}, David and {Tarl{\'e}}, Gregory and {Weaver}, Benjamin A. and {Zou}, Hu},
        title = "{Exploring the interaction between the MW and LMC with a large sample of blue horizontal branch stars from the DESI survey}",
      journal = {\mnras},
         year = 2025,
        month = sep,
       volume = {542},
       number = {2},
        pages = {560-582},
          doi = {10.1093/mnras/staf1219},
archivePrefix = {arXiv},
       eprint = {2410.09149},
 primaryClass = {astro-ph.GA},
       adsurl = {https://ui.adsabs.harvard.edu/abs/2025MNRAS.542..560B}
}

@ARTICLE{Kim:2025,
       author = {{Kim}, Bokyoung and {Koposov}, Sergey E. and {Li}, Ting S. and {Lilleengen}, Sophia and {Cooper}, Andrew P. and {Carrillo}, Andreia and {Valluri}, Monica and {Riley}, Alexander H. and {Han}, Jiwon Jesse and {Aguilar}, Jessica Nicole and {Ahlen}, Steven and {Beraldo e Silva}, Leandro and {Bianchi}, Davide and {Brooks}, David and {Bystr{\"o}m}, Amanda and {Claybaugh}, Todd and {Cole}, Shaun and {Dawson}, Kyle and {de la Macorra}, Axel and {Forero-Romero}, Jaime and {Gnedin}, Oleg Y. and {Gontcho A Gontcho}, Satya and {Gutierrez}, Gaston and {Guy}, Julien and {Honscheid}, Klaus and {Kehoe}, Robert and {Kizhuprakkat}, Namitha and {Landriau}, Martin and {Le Guillou}, Laurent and {Levi}, Michael and {Medina}, Gustavo E. and {Meisner}, Aaron and {Miquel}, Ramon and {Moustakas}, John and {Poppett}, Claire and {Prada}, Francisco and {Rossi}, Graziano and {S{\'a}nchez}, Eusebio and {Schubnell}, Michael and {Sharples}, Ray and {Sprayberry}, David and {Trelles Hern{\'a}ndez}, Jos{\'e} Arturo and {Weaver}, Benjamin Alan and {Zou}, Hu},
        title = "{Nearby stellar substructures in the Galactic halo from DESI Milky Way Survey Year 1 Data Release}",
      journal = {\mnras},
         year = 2025,
        month = jun,
       volume = {540},
       number = {1},
        pages = {264-288},
          doi = {10.1093/mnras/staf705},
archivePrefix = {arXiv},
       eprint = {2504.20327},
 primaryClass = {astro-ph.GA},
       adsurl = {https://ui.adsabs.harvard.edu/abs/2025MNRAS.540..264K}
}

@ARTICLE{Verberne:2024,
       author = {{Verberne}, Sill and {Koposov}, Sergey E. and {Rossi}, Elena Maria and {Marchetti}, Tommaso and {Kuijken}, Konrad and {Penoyre}, Zephyr},
        title = "{Radial velocities from Gaia BP/RP spectra}",
      journal = {\aap},
         year = 2024,
        month = apr,
       volume = {684},
          eid = {A29},
        pages = {A29},
          doi = {10.1051/0004-6361/202348406},
archivePrefix = {arXiv},
       eprint = {2310.18101},
 primaryClass = {astro-ph.GA},
       adsurl = {https://ui.adsabs.harvard.edu/abs/2024A&A...684A..29V}
}

@ARTICLE{MISTModels,
       author = {{Choi}, Jieun and {Dotter}, Aaron and {Conroy}, Charlie and {Cantiello}, Matteo and {Paxton}, Bill and {Johnson}, Benjamin D.},
        title = "{Mesa Isochrones and Stellar Tracks (MIST). I. Solar-scaled Models}",
      journal = {\apj},
         year = 2016,
        month = jun,
       volume = {823},
       number = {2},
          eid = {102},
        pages = {102},
          doi = {10.3847/0004-637X/823/2/102},
archivePrefix = {arXiv},
       eprint = {1604.08592},
 primaryClass = {astro-ph.SR},
       adsurl = {https://ui.adsabs.harvard.edu/abs/2016ApJ...823..102C}
}

@ARTICLE{Boubert_2016,
       author = {{Boubert}, Douglas and {Evans}, N. Wyn},
        title = "{A Dipole on the Sky: Predictions for Hypervelocity Stars from the Large Magellanic Cloud}",
      journal = {\apjl},
         year = 2016,
        month = jul,
       volume = {825},
       number = {1},
          eid = {L6},
        pages = {L6},
          doi = {10.3847/2041-8205/825/1/L6},
archivePrefix = {arXiv},
       eprint = {1606.02548},
 primaryClass = {astro-ph.GA},
       adsurl = {https://ui.adsabs.harvard.edu/abs/2016ApJ...825L...6B}
}

@INPROCEEDINGS{DER_SNR,
       author = {{Stoehr}, F. and {White}, R. and {Smith}, M. and {Kamp}, I. and {Thompson}, R. and {Durand}, D. and {Freudling}, W. and {Fraquelli}, D. and {Haase}, J. and {Hook}, R. and {Kimball}, T. and {K{\"u}mmel}, M. and {Levay}, K. and {Lombardi}, M. and {Micol}, A. and {Rogers}, T.},
        title = "{DER\_SNR: A Simple \& General Spectroscopic Signal-to-Noise Measurement Algorithm}",
    booktitle = {Astronomical Data Analysis Software and Systems XVII},
         year = 2008,
       editor = {{Argyle}, R.~W. and {Bunclark}, P.~S. and {Lewis}, J.~R.},
       series = {ASP Conf. Ser.},
       volume = {394},
        month = aug,
        pages = {505},
       adsurl = {https://ui.adsabs.harvard.edu/abs/2008ASPC..394..505S}
}

@ARTICLE{2MASS,
       author = {{Skrutskie}, M.~F. and {Cutri}, R.~M. and {Stiening}, R. and {Weinberg}, M.~D. and {Schneider}, S. and {Carpenter}, J.~M. and {Beichman}, C. and {Capps}, R. and {Chester}, T. and {Elias}, J. and {Huchra}, J. and {Liebert}, J. and {Lonsdale}, C. and {Monet}, D.~G. and {Price}, S. and {Seitzer}, P. and {Jarrett}, T. and {Kirkpatrick}, J.~D. and {Gizis}, J.~E. and {Howard}, E. and {Evans}, T. and {Fowler}, J. and {Fullmer}, L. and {Hurt}, R. and {Light}, R. and {Kopan}, E.~L. and {Marsh}, K.~A. and {McCallon}, H.~L. and {Tam}, R. and {Van Dyk}, S. and {Wheelock}, S.},
        title = "{The Two Micron All Sky Survey (2MASS)}",
      journal = {\aj},
         year = 2006,
        month = feb,
       volume = {131},
       number = {2},
        pages = {1163-1183},
          doi = {10.1086/498708},
       adsurl = {https://ui.adsabs.harvard.edu/abs/2006AJ....131.1163S}
}

@ARTICLE{SEGUE,
       author = {{Yanny}, Brian and {Rockosi}, Constance and {Newberg}, Heidi Jo and {Knapp}, Gillian R. and {Adelman-McCarthy}, Jennifer K. and {Alcorn}, Bonnie and {Allam}, Sahar and {Allende Prieto}, Carlos and {An}, Deokkeun and {Anderson}, Kurt S.~J. and {Anderson}, Scott and {Bailer-Jones}, Coryn A.~L. and {Bastian}, Steve and {Beers}, Timothy C. and {Bell}, Eric and {Belokurov}, Vasily and {Bizyaev}, Dmitry and {Blythe}, Norm and {Bochanski}, John J. and {Boroski}, William N. and {Brinchmann}, Jarle and {Brinkmann}, J. and {Brewington}, Howard and {Carey}, Larry and {Cudworth}, Kyle M. and {Evans}, Michael and {Evans}, N.~W. and {Gates}, Evalyn and {G{\"a}nsicke}, B.~T. and {Gillespie}, Bruce and {Gilmore}, Gerald and {Nebot Gomez-Moran}, Ada and {Grebel}, Eva K. and {Greenwell}, Jim and {Gunn}, James E. and {Jordan}, Cathy and {Jordan}, Wendell and {Harding}, Paul and {Harris}, Hugh and {Hendry}, John S. and {Holder}, Diana and {Ivans}, Inese I. and {Ivezi{\v{c}}}, {\v{Z}}eljko and {Jester}, Sebastian and {Johnson}, Jennifer A. and {Kent}, Stephen M. and {Kleinman}, Scot and {Kniazev}, Alexei and {Krzesinski}, Jurek and {Kron}, Richard and {Kuropatkin}, Nikolay and {Lebedeva}, Svetlana and {Lee}, Young Sun and {French Leger}, R. and {L{\'e}pine}, S{\'e}bastien and {Levine}, Steve and {Lin}, Huan and {Long}, Daniel C. and {Loomis}, Craig and {Lupton}, Robert and {Malanushenko}, Olena and {Malanushenko}, Viktor and {Margon}, Bruce and {Martinez-Delgado}, David and {McGehee}, Peregrine and {Monet}, Dave and {Morrison}, Heather L. and {Munn}, Jeffrey A. and {Neilsen}, Jr., Eric H. and {Nitta}, Atsuko and {Norris}, John E. and {Oravetz}, Dan and {Owen}, Russell and {Padmanabhan}, Nikhil and {Pan}, Kaike and {Peterson}, R.~S. and {Pier}, Jeffrey R. and {Platson}, Jared and {Re Fiorentin}, Paola and {Richards}, Gordon T. and {Rix}, Hans-Walter and {Schlegel}, David J. and {Schneider}, Donald P. and {Schreiber}, Matthias R. and {Schwope}, Axel and {Sibley}, Valena and {Simmons}, Audrey and {Snedden}, Stephanie A. and {Allyn Smith}, J. and {Stark}, Larry and {Stauffer}, Fritz and {Steinmetz}, M. and {Stoughton}, C. and {SubbaRao}, Mark and {Szalay}, Alex and {Szkody}, Paula and {Thakar}, Aniruddha R. and {Sivarani}, Thirupathi and {Tucker}, Douglas and {Uomoto}, Alan and {Vanden Berk}, Dan and {Vidrih}, Simon and {Wadadekar}, Yogesh and {Watters}, Shannon and {Wilhelm}, Ron and {Wyse}, Rosemary F.~G. and {Yarger}, Jean and {Zucker}, Dan},
        title = "{SEGUE: A Spectroscopic Survey of 240,000 Stars with g = 14-20}",
      journal = {\aj},
         year = 2009,
        month = may,
       volume = {137},
       number = {5},
        pages = {4377-4399},
          doi = {10.1088/0004-6256/137/5/4377},
archivePrefix = {arXiv},
       eprint = {0902.1781},
 primaryClass = {astro-ph.GA},
       adsurl = {https://ui.adsabs.harvard.edu/abs/2009AJ....137.4377Y}
}

@ARTICLE{H3_survey,
       author = {{Conroy}, Charlie and {Bonaca}, Ana and {Cargile}, Phillip and {Johnson}, Benjamin D. and {Caldwell}, Nelson and {Naidu}, Rohan P. and {Zaritsky}, Dennis and {Fabricant}, Daniel and {Moran}, Sean and {Rhee}, Jaehyon and {Szentgyorgyi}, Andrew and {Berlind}, Perry and {Calkins}, Michael L. and {Kattner}, ShiAnne and {Ly}, Chun},
        title = "{Mapping the Stellar Halo with the H3 Spectroscopic Survey}",
      journal = {\apj},
         year = 2019,
        month = sep,
       volume = {883},
       number = {1},
          eid = {107},
        pages = {107},
          doi = {10.3847/1538-4357/ab38b8},
archivePrefix = {arXiv},
       eprint = {1907.07684},
 primaryClass = {astro-ph.GA},
       adsurl = {https://ui.adsabs.harvard.edu/abs/2019ApJ...883..107C}
}

@INPROCEEDINGS{SDSS-V,
       author = {{Kollmeier}, Juna and {Anderson}, S.~F. and {Blanc}, G.~A. and {Blanton}, M.~R. and {Covey}, K.~R. and {Crane}, J. and {Drory}, N. and {Frinchaboy}, P.~M. and {Froning}, C.~S. and {Johnson}, J.~A. and {Kneib}, J.-P. and {Kreckel}, K. and {Merloni}, A. and {Pellegrini}, E.~W. and {Pogge}, R.~W. and {Ramirez}, S.~V. and {Rix}, H.~W. and {Sayres}, C. and {S{\'a}nchez-Gallego}, Jos{\'e} and {Shen}, Yue and {Tkachenko}, A. and {Trump}, J.~R. and {Tuttle}, S.~E. and {Weijmans}, A. and {Zasowski}, G. and {Barbuy}, B. and {Beaton}, R.~L. and {Bergemann}, M. and {Bochanski}, J.~J. and {Brandt}, W.~N. and {Casey}, A.~R. and {Cherinka}, B.~A. and {Eracleous}, M. and {Fan}, X. and {Garc{\'\i}a}, R.~A. and {Green}, P.~J. and {Hekker}, S. and {Lane}, R.~R. and {Longa-Pe{\~n}a}, P. and {Mathur}, S. and {Meza}, A. and {Minchev}, I. and {Myers}, A.~D. and {Nidever}, D.~L. and {Nitschelm}, C. and {O'Connell}, J.~E. and {Price-Whelan}, A.~M. and {Raddick}, M.~J. and {Rossi}, G. and {Sankrit}, R. and {Simon}, J.~D. and {Stutz}, A.~M. and {Ting}, Y.-S. and {Trakhtenbrot}, B. and {Weaver}, B.~A. and {Willmer}, C.~N.~A. and {Weinberg}, D.~H.},
        title = "{SDSS-V Pioneering Panoptic Spectroscopy}",
    booktitle = {BAAS},
         year = 2019,
       volume = {51},
        month = sep,
          eid = {274},
        pages = {274},
       adsurl = {https://ui.adsabs.harvard.edu/abs/2019BAAS...51g.274K}
}

@ARTICLE{SDSS_MWM,
       author = {{M{\'e}sz{\'a}ros}, Szabolcs and {Jofr{\'e}}, Paula and {Johnson}, Jennifer A. and {Bird}, Jonathan C. and {Bovy}, Jo and {Casey}, Andrew R. and {Chanam{\'e}}, Julio and {Cunha}, Katia and {De Lee}, Nathan and {Frinchaboy}, Peter and {Guiglion}, Guillaume and {Heged{\H{u}}s}, Viola and {Ji}, Alex P. and {Kollmeier}, Juna A. and {Ness}, Melissa K. and {Otto}, Jonah and {Pinsonneault}, Marc H. and {Roman-Lopes}, Alexandre and {Saydjari}, Andrew and {Sinha}, Amaya and {Song}, Ying-Yi and {Stringfellow}, Guy S. and {Stassun}, Keivan G. and {Tayar}, Jamie and {Tkachenko}, Andrew and {Valentini}, Marica and {Way}, Zachary and {Weingrill}, J{\"o}rg},
        title = "{SDSS-V Milky Way Mapper (MWM): ASPCAP Stellar Parameters and Abundances in SDSS-V Data Release 19}",
      journal = {\aj},
         year = 2025,
        month = aug,
       volume = {170},
       number = {2},
          eid = {96},
        pages = {96},
          doi = {10.3847/1538-3881/ade4b9},
archivePrefix = {arXiv},
       eprint = {2506.07845},
 primaryClass = {astro-ph.SR},
       adsurl = {https://ui.adsabs.harvard.edu/abs/2025AJ....170...96M}
}

@ARTICLE{LAMOST,
       author = {{Zhao}, Gang and {Zhao}, Yong-Heng and {Chu}, Yao-Quan and {Jing}, Yi-Peng and {Deng}, Li-Cai},
        title = "{LAMOST spectral survey {\textemdash} An overview}",
      journal = {RAA},
         year = 2012,
        month = jul,
       volume = {12},
       number = {7},
        pages = {723-734},
          doi = {10.1088/1674-4527/12/7/002},
       adsurl = {https://ui.adsabs.harvard.edu/abs/2012RAA....12..723Z}
}

@ARTICLE{Shen_2018_D6,
       author = {{Shen}, Ken J. and {Kasen}, Daniel and {Miles}, Broxton J. and {Townsley}, Dean M.},
        title = "{Sub-Chandrasekhar-mass White Dwarf Detonations Revisited}",
      journal = {\apj},
         year = 2018,
        month = feb,
       volume = {854},
       number = {1},
          eid = {52},
        pages = {52},
          doi = {10.3847/1538-4357/aaa8de},
archivePrefix = {arXiv},
       eprint = {1706.01898},
 primaryClass = {astro-ph.HE},
       adsurl = {https://ui.adsabs.harvard.edu/abs/2018ApJ...854...52S}
}

@ARTICLE{Shen_2018_Gaia,
       author = {{Shen}, Ken J. and {Boubert}, Douglas and {G{\"a}nsicke}, Boris T. and {Jha}, Saurabh W. and {Andrews}, Jennifer E. and {Chomiuk}, Laura and {Foley}, Ryan J. and {Fraser}, Morgan and {Gromadzki}, Mariusz and {Guillochon}, James and {Kotze}, Marissa M. and {Maguire}, Kate and {Siebert}, Matthew R. and {Smith}, Nathan and {Strader}, Jay and {Badenes}, Carles and {Kerzendorf}, Wolfgang E. and {Koester}, Detlev and {Kromer}, Markus and {Miles}, Broxton and {Pakmor}, R{\"u}diger and {Schwab}, Josiah and {Toloza}, Odette and {Toonen}, Silvia and {Townsley}, Dean M. and {Williams}, Brian J.},
        title = "{Three Hypervelocity White Dwarfs in Gaia DR2: Evidence for Dynamically Driven Double-degenerate Double-detonation Type Ia Supernovae}",
      journal = {\apj},
         year = 2018,
        month = sep,
       volume = {865},
       number = {1},
          eid = {15},
        pages = {15},
          doi = {10.3847/1538-4357/aad55b},
archivePrefix = {arXiv},
       eprint = {1804.11163},
 primaryClass = {astro-ph.SR},
       adsurl = {https://ui.adsabs.harvard.edu/abs/2018ApJ...865...15S}
}

@ARTICLE{El-Badry_2023,
       author = {{El-Badry}, Kareem and {Shen}, Ken J. and {Chandra}, Vedant and {Bauer}, Evan B. and {Fuller}, Jim and {Strader}, Jay and {Chomiuk}, Laura and {Naidu}, Rohan P. and {Caiazzo}, Ilaria and {Rodriguez}, Antonio C. and {Nagarajan}, Pranav and {Yamaguchi}, Natsuko and {Vanderbosch}, Zachary P. and {Roulston}, Benjamin R. and {G{\"a}nsicke}, Boris and {Han}, Jiwon Jesse and {Burdge}, Kevin B. and {Filippenko}, Alexei V. and {Brink}, Thomas G. and {Zheng}, WeiKang},
        title = "{The fastest stars in the Galaxy}",
      journal = {OJAp},
         year = 2023,
        month = jul,
       volume = {6},
          eid = {28},
        pages = {28},
          doi = {10.21105/astro.2306.03914},
archivePrefix = {arXiv},
       eprint = {2306.03914},
 primaryClass = {astro-ph.SR},
       adsurl = {https://ui.adsabs.harvard.edu/abs/2023OJAp....6E..28E}
}

@ARTICLE{El-Badry_2026,
       author = {{El-Badry}, Kareem and {Werner}, Klaus and {Shen}, Ken J. and {Strader}, Jay and {Rodriguez}, Antonio C. and {Han}, Jiwon Jesse and {Chandra}, Vedant and {Chomiuk}, Laura and {Vanderbosch}, Zachary P. and {Blomberg}, Lisa and {Yamaguchi}, Natsuko and {Nagarajan}, Pranav and {Caiazzo}, Ilaria and {van Roestel}, Jan and {Glanz}, Hila and {Wong}, Tin Long Sunny and {Bhat}, Aakash and {Hollands}, Mark A. and {G{\"a}nsicke}, Boris T.},
        title = "{A systematic survey for hypervelocity runaways from thermonuclear supernovae}",
      journal = {OJAp},
         year = 2026,
        month = jun,
       volume = {9},
        pages = {64326},
          doi = {10.33232/001c.164326},
archivePrefix = {arXiv},
       eprint = {2606.11293},
 primaryClass = {astro-ph.SR},
       adsurl = {https://ui.adsabs.harvard.edu/abs/2026OJAp....964326E}
}

@ARTICLE{Vennes_2017,
       author = {{Vennes}, S. and {Nemeth}, P. and {Kawka}, A. and {Thorstensen}, J.~R. and {Khalack}, V. and {Ferrario}, L. and {Alper}, E.~H.},
        title = "{An unusual white dwarf star may be a surviving remnant of a subluminous Type Ia supernova}",
      journal = {Sci},
         year = 2017,
        month = aug,
       volume = {357},
       number = {6352},
        pages = {680-683},
          doi = {10.1126/science.aam8378},
archivePrefix = {arXiv},
       eprint = {1708.05568},
 primaryClass = {astro-ph.SR},
       adsurl = {https://ui.adsabs.harvard.edu/abs/2017Sci...357..680V}
}

@ARTICLE{Bhat_2026,
       author = {{Bhat}, A. and {Hollands}, M. and {Dorsch}, M. and {Geier}, S. and {Heber}, U. and {Koester}, D. and {Pakmor}, R. and {Shen}, K.~J.},
        title = "{Discovery of a runaway star likely ejected by a Type Iax supernova}",
      journal = {\aap},
         year = 2026,
        month = apr,
       volume = {708},
          eid = {A177},
        pages = {A177},
          doi = {10.1051/0004-6361/202558578},
archivePrefix = {arXiv},
       eprint = {2602.23900},
 primaryClass = {astro-ph.SR},
       adsurl = {https://ui.adsabs.harvard.edu/abs/2026A&A...708A.177B}
}

@ARTICLE{Maoz_2017,
       author = {{Maoz}, Dan and {Mannucci}, Filippo and {Nelemans}, Gijs},
        title = "{Observational Clues to the Progenitors of Type Ia Supernovae}",
      journal = {\araa},
         year = 2014,
        month = aug,
       volume = {52},
        pages = {107-170},
          doi = {10.1146/annurev-astro-082812-141031},
archivePrefix = {arXiv},
       eprint = {1312.0628},
 primaryClass = {astro-ph.CO},
       adsurl = {https://ui.adsabs.harvard.edu/abs/2014ARA&A..52..107M}
}

@ARTICLE{Zhang_2013,
       author = {{Zhang}, Fupeng and {Lu}, Youjun and {Yu}, Qingjuan},
        title = "{The Galactic Center S-stars and the Hypervelocity Stars in the Galactic Halo: Two Faces of the Tidal Breakup of Stellar Binaries by the Central Massive Black Hole?}",
      journal = {\apj},
         year = 2013,
        month = may,
       volume = {768},
       number = {2},
          eid = {153},
        pages = {153},
          doi = {10.1088/0004-637X/768/2/153},
archivePrefix = {arXiv},
       eprint = {1210.1901},
 primaryClass = {astro-ph.GA},
       adsurl = {https://ui.adsabs.harvard.edu/abs/2013ApJ...768..153Z}
}

@ARTICLE{Geier_2015,
       author = {{Geier}, S. and {F{\"u}rst}, F. and {Ziegerer}, E. and {Kupfer}, T. and {Heber}, U. and {Irrgang}, A. and {Wang}, B. and {Liu}, Z. and {Han}, Z. and {Sesar}, B. and {Levitan}, D. and {Kotak}, R. and {Magnier}, E. and {Smith}, K. and {Burgett}, W.~S. and {Chambers}, K. and {Flewelling}, H. and {Kaiser}, N. and {Wainscoat}, R. and {Waters}, C.},
        title = "{The fastest unbound star in our Galaxy ejected by a thermonuclear supernova}",
      journal = {Sci},
         year = 2015,
        month = mar,
       volume = {347},
       number = {6226},
        pages = {1126-1128},
          doi = {10.1126/science.1259063},
archivePrefix = {arXiv},
       eprint = {1503.01650},
 primaryClass = {astro-ph.SR},
       adsurl = {https://ui.adsabs.harvard.edu/abs/2015Sci...347.1126G}
}

@ARTICLE{Deng_2026,
       author = {{Deng}, Shunhong and {Huang}, Yang and {Fu}, Haozhu and {Sun}, Yongkang and {Feng}, Qikang and {Chen}, Guoyang and {Zhang}, Huawei},
        title = "{An Old, Low-mass, Metal-poor Hypervelocity Star Candidate Consistent with a Galactic Center Origin}",
      journal = {\apjl},
         year = 2026,
        month = may,
       volume = {1003},
       number = {1},
          eid = {L9},
        pages = {L9},
          doi = {10.3847/2041-8213/ae6505},
archivePrefix = {arXiv},
       eprint = {2604.21646},
 primaryClass = {astro-ph.GA},
       adsurl = {https://ui.adsabs.harvard.edu/abs/2026ApJ..1003L...9D}
}

@ARTICLE{Han_2025,
       author = {{Han}, Jiwon Jesse and {El-Badry}, Kareem and {Lucchini}, Scott and {Hernquist}, Lars and {Brown}, Warren and {Garavito-Camargo}, Nico and {Conroy}, Charlie and {Sari}, Re'em},
        title = "{Hypervelocity Stars Trace a Supermassive Black Hole in the Large Magellanic Cloud}",
      journal = {\apj},
         year = 2025,
        month = apr,
       volume = {982},
       number = {2},
          eid = {188},
        pages = {188},
          doi = {10.3847/1538-4357/adb967},
archivePrefix = {arXiv},
       eprint = {2502.00102},
 primaryClass = {astro-ph.GA},
       adsurl = {https://ui.adsabs.harvard.edu/abs/2025ApJ...982..188H}
}

@ARTICLE{Palladino_2014,
       author = {{Palladino}, Lauren E. and {Schlesinger}, Katharine J. and {Holley-Bockelmann}, Kelly and {Allende Prieto}, Carlos and {Beers}, Timothy C. and {Lee}, Young Sun and {Schneider}, Donald P.},
        title = "{Hypervelocity Star Candidates in the SEGUE G and K Dwarf Sample}",
      journal = {\apj},
         year = 2014,
        month = jan,
       volume = {780},
       number = {1},
          eid = {7},
        pages = {7},
          doi = {10.1088/0004-637X/780/1/7},
archivePrefix = {arXiv},
       eprint = {1308.3495},
 primaryClass = {astro-ph.GA},
       adsurl = {https://ui.adsabs.harvard.edu/abs/2014ApJ...780....7P}
}

@ARTICLE{Li_2015,
       author = {{Li}, Yin-Bi and {Luo}, A.-Li and {Zhao}, Gang and {Lu}, You-Jun and {Wei}, Peng and {Du}, Bing and {Li}, Xiang and {Zhao}, Yong-Heng and {Han}, Zhan-Wen and {Wang}, Bo and {Wu}, Yue and {Zhang}, Yong and {Hou}, Yong-Hui and {Wang}, Yue-Fei and {Yang}, Ming},
        title = "{19 low mass hypervelocity star candidates from the first data release of the LAMOST survey}",
      journal = {RAA},
         year = 2015,
        month = aug,
       volume = {15},
       number = {8},
          eid = {1364},
        pages = {1364},
          doi = {10.1088/1674-4527/15/8/018},
archivePrefix = {arXiv},
       eprint = {1506.01818},
 primaryClass = {astro-ph.GA},
       adsurl = {https://ui.adsabs.harvard.edu/abs/2015RAA....15.1364L}
}

@ARTICLE{Bromley_2006,
       author = {{Bromley}, Benjamin C. and {Kenyon}, Scott J. and {Geller}, Margaret J. and {Barcikowski}, Elliott and {Brown}, Warren R. and {Kurtz}, Michael J.},
        title = "{Hypervelocity Stars: Predicting the Spectrum of Ejection Velocities}",
      journal = {\apj},
         year = 2006,
        month = dec,
       volume = {653},
       number = {2},
        pages = {1194-1202},
          doi = {10.1086/508419},
archivePrefix = {arXiv},
       eprint = {astro-ph/0608159},
 primaryClass = {astro-ph},
       adsurl = {https://ui.adsabs.harvard.edu/abs/2006ApJ...653.1194B}
}

@ARTICLE{Kenyon_2008,
       author = {{Kenyon}, Scott J. and {Bromley}, Benjamin C. and {Geller}, Margaret J. and {Brown}, Warren R.},
        title = "{Hypervelocity Stars: From the Galactic Center to the Halo}",
      journal = {\apj},
         year = 2008,
        month = jun,
       volume = {680},
       number = {1},
        pages = {312-327},
          doi = {10.1086/587738},
archivePrefix = {arXiv},
       eprint = {0801.3479},
 primaryClass = {astro-ph},
       adsurl = {https://ui.adsabs.harvard.edu/abs/2008ApJ...680..312K}
}

@ARTICLE{Savitzky_1964,
       author = {{Savitzky}, A. and {Golay}, M.~J.~E.},
        title = "{Smoothing and differentiation of data by simplified least squares procedures}",
      journal = {Anal. Chem.},
         year = 1964,
        month = jan,
       volume = {36},
        pages = {1627-1639},
          doi = {10.1021/ac60214a047},
       adsurl = {https://ui.adsabs.harvard.edu/abs/1964AnaCh..36.1627S}
}

@ARTICLE{Peterson_1995,
       author = {{Peterson}, Ruth C. and {Rood}, Robert T. and {Crocker}, Deborah A.},
        title = "{Rotation and Oxygen Line Strengths in Blue Horizontal-Branch Stars}",
      journal = {\apj},
         year = 1995,
        month = nov,
       volume = {453},
        pages = {214},
          doi = {10.1086/176381},
       adsurl = {https://ui.adsabs.harvard.edu/abs/1995ApJ...453..214P}
}

@ARTICLE{Mucciarelli_2014,
       author = {{Mucciarelli}, A. and {Lovisi}, L. and {Ferraro}, F.~R. and {Dalessandro}, E. and {Lanzoni}, B. and {Monaco}, L.},
        title = "{Spinning Like a Blue Straggler: The Population of Fast Rotating Blue Straggler Stars in {\ensuremath{\omega}} Centauri}",
      journal = {\apj},
         year = 2014,
        month = dec,
       volume = {797},
       number = {1},
          eid = {43},
        pages = {43},
          doi = {10.1088/0004-637X/797/1/43},
archivePrefix = {arXiv},
       eprint = {1410.2275},
 primaryClass = {astro-ph.SR},
       adsurl = {https://ui.adsabs.harvard.edu/abs/2014ApJ...797...43M}
}

@ARTICLE{Huang_2010,
       author = {{Huang}, Wenjin and {Gies}, D.~R. and {McSwain}, M.~V.},
        title = "{A Stellar Rotation Census of B Stars: From ZAMS to TAMS}",
      journal = {\apj},
         year = 2010,
        month = oct,
       volume = {722},
       number = {1},
        pages = {605-619},
          doi = {10.1088/0004-637X/722/1/605},
archivePrefix = {arXiv},
       eprint = {1008.1761},
 primaryClass = {astro-ph.SR},
       adsurl = {https://ui.adsabs.harvard.edu/abs/2010ApJ...722..605H}
}

@ARTICLE{Lu_2013,
       author = {{Lu}, J.~R. and {Do}, T. and {Ghez}, A.~M. and {Morris}, M.~R. and {Yelda}, S. and {Matthews}, K.},
        title = "{Stellar Populations in the Central 0.5 pc of the Galaxy. II. The Initial Mass Function}",
      journal = {\apj},
         year = 2013,
        month = feb,
       volume = {764},
       number = {2},
          eid = {155},
        pages = {155},
          doi = {10.1088/0004-637X/764/2/155},
archivePrefix = {arXiv},
       eprint = {1301.0540},
 primaryClass = {astro-ph.SR},
       adsurl = {https://ui.adsabs.harvard.edu/abs/2013ApJ...764..155L}
}

@ARTICLE{Eggleton_1983,
       author = {{Eggleton}, P.~P.},
        title = "{Aproximations to the radii of Roche lobes.}",
      journal = {\apj},
         year = 1983,
        month = may,
       volume = {268},
        pages = {368-369},
          doi = {10.1086/160960},
       adsurl = {https://ui.adsabs.harvard.edu/abs/1983ApJ...268..368E}
}

@ARTICLE{Rossi_2014,
       author = {{Rossi}, Elena M. and {Kobayashi}, Shiho and {Sari}, Re'em},
        title = "{The Velocity Distribution of Hypervelocity Stars}",
      journal = {\apj},
         year = 2014,
        month = nov,
       volume = {795},
       number = {2},
          eid = {125},
        pages = {125},
          doi = {10.1088/0004-637X/795/2/125},
archivePrefix = {arXiv},
       eprint = {1307.1134},
 primaryClass = {astro-ph.GA},
       adsurl = {https://ui.adsabs.harvard.edu/abs/2014ApJ...795..125R}
}

@software{minimint,
  author       = {Sergey Koposov},
  title        = {segasai/minimint: Minimint v0.5.1},
  month        = apr,
  year         = 2026,
  publisher    = {Zenodo},
  version      = {v0.5.1},
  doi          = {10.5281/zenodo.19581935},
  url          = {https://doi.org/10.5281/zenodo.19581935},
  swhid        = {swh:1:dir:ae2739cfb114edcdbd8fb990258d3bb19f3793ef
                   ;origin=https://doi.org/10.5281/zenodo.4002971;vis
                   it=swh:1:snp:1b1e54dafe42d737c1eda6511f6470ace3f98
                   483;anchor=swh:1:rel:cc7920371786bc72bf7db258f54e8
                   0a031b2c19c;path=segasai-minimint-954f231
                  },
}

@ARTICLE{Bovy_2015,
       author = {{Bovy}, Jo},
        title = "{galpy: A python Library for Galactic Dynamics}",
      journal = {\apjs},
         year = 2015,
        month = feb,
       volume = {216},
       number = {2},
          eid = {29},
        pages = {29},
          doi = {10.1088/0067-0049/216/2/29},
archivePrefix = {arXiv},
       eprint = {1412.3451},
 primaryClass = {astro-ph.GA},
       adsurl = {https://ui.adsabs.harvard.edu/abs/2015ApJS..216...29B}
}

@ARTICLE{Lucchini_2025,
       author = {{Lucchini}, Scott and {Han}, Jiwon Jesse},
        title = "{Threading the Magellanic Needle: Hypervelocity Stars Trace the Past Location of the LMC}",
      journal = {\apjl},
         year = 2025,
        month = nov,
       volume = {993},
       number = {1},
          eid = {L10},
        pages = {L10},
          doi = {10.3847/2041-8213/ae109d},
archivePrefix = {arXiv},
       eprint = {2510.03393},
 primaryClass = {astro-ph.GA},
       adsurl = {https://ui.adsabs.harvard.edu/abs/2025ApJ...993L..10L}
}

@article{Chandrasekhar_1943,
  author  = {Chandrasekhar, S.},
  title   = {Dynamical Friction. I. General Considerations: The Coefficient of Dynamical Friction},
  journal = {\apj},
  volume  = {97},
  pages   = {255--262},
  year    = {1943},
  doi     = {10.1086/144517}
}

@ARTICLE{Lightman_1977,
       author = {{Lightman}, A.~P. and {Shapiro}, S.~L.},
        title = "{The distribution and consumption rate of stars around a massive, collapsed object.}",
      journal = {\apj},
         year = 1977,
        month = jan,
       volume = {211},
        pages = {244-262},
          doi = {10.1086/154925},
       adsurl = {https://ui.adsabs.harvard.edu/abs/1977ApJ...211..244L}
}

@ARTICLE{Generozov_2022,
       author = {{Generozov}, Aleksey and {Perets}, Hagai B.},
        title = "{Constraints on the origins of hypervelocity stars: velocity distribution, mergers, and star formation history}",
      journal = {\mnras},
         year = 2022,
        month = jul,
       volume = {513},
       number = {3},
        pages = {4257-4266},
          doi = {10.1093/mnras/stac1108},
archivePrefix = {arXiv},
       eprint = {2112.13864},
 primaryClass = {astro-ph.GA},
       adsurl = {https://ui.adsabs.harvard.edu/abs/2022MNRAS.513.4257G}
}

@ARTICLE{Weissbein_2017,
       author = {{Weissbein}, Amir and {Sari}, Re'em},
        title = "{How empty is an empty loss cone?}",
      journal = {\mnras},
         year = 2017,
        month = jun,
       volume = {468},
       number = {2},
        pages = {1760-1768},
          doi = {10.1093/mnras/stx485},
archivePrefix = {arXiv},
       eprint = {1705.02603},
 primaryClass = {astro-ph.GA},
       adsurl = {https://ui.adsabs.harvard.edu/abs/2017MNRAS.468.1760W}
}

@ARTICLE{Perets_2007,
       author = {{Perets}, Hagai B. and {Hopman}, Clovis and {Alexander}, Tal},
        title = "{Massive Perturber-driven Interactions between Stars and a Massive Black Hole}",
      journal = {\apj},
         year = 2007,
        month = feb,
       volume = {656},
       number = {2},
        pages = {709-720},
          doi = {10.1086/510377},
archivePrefix = {arXiv},
       eprint = {astro-ph/0606443},
 primaryClass = {astro-ph},
       adsurl = {https://ui.adsabs.harvard.edu/abs/2007ApJ...656..709P}
}

@ARTICLE{Yu_2003,
       author = {{Yu}, Qingjuan and {Tremaine}, Scott},
        title = "{Ejection of Hypervelocity Stars by the (Binary) Black Hole in the Galactic Center}",
      journal = {\apj},
         year = 2003,
        month = dec,
       volume = {599},
       number = {2},
        pages = {1129-1138},
          doi = {10.1086/379546},
archivePrefix = {arXiv},
       eprint = {astro-ph/0309084},
 primaryClass = {astro-ph},
       adsurl = {https://ui.adsabs.harvard.edu/abs/2003ApJ...599.1129Y}
}

@ARTICLE{Feltzing_2013,
       author = {{Feltzing}, Sofia and {Chiba}, Masashi},
        title = "{Elemental abundances in the Milky Way stellar disk(s), bulge, and halo}",
      journal = {\nar},
         year = 2013,
        month = sep,
       volume = {57},
       number = {3-4},
        pages = {80-99},
          doi = {10.1016/j.newar.2013.06.001},
       adsurl = {https://ui.adsabs.harvard.edu/abs/2013NewAR..57...80F}
}

@ARTICLE{Moe_DiStefano_2017,
       author = {{Moe}, Maxwell and {Di Stefano}, Rosanne},
        title = "{Mind Your Ps and Qs: The Interrelation between Period (P) and Mass-ratio (Q) Distributions of Binary Stars}",
      journal = {\apjs},
         year = 2017,
        month = jun,
       volume = {230},
       number = {2},
          eid = {15},
        pages = {15},
          doi = {10.3847/1538-4365/aa6fb6},
archivePrefix = {arXiv},
       eprint = {1606.05347},
 primaryClass = {astro-ph.SR},
       adsurl = {https://ui.adsabs.harvard.edu/abs/2017ApJS..230...15M}
}

@ARTICLE{Duchene_Kraus_2013,
       author = {{Duch{\^e}ne}, Gaspard and {Kraus}, Adam},
        title = "{Stellar Multiplicity}",
      journal = {\araa},
         year = 2013,
        month = aug,
       volume = {51},
       number = {1},
        pages = {269-310},
          doi = {10.1146/annurev-astro-081710-102602},
archivePrefix = {arXiv},
       eprint = {1303.3028},
 primaryClass = {astro-ph.SR},
       adsurl = {https://ui.adsabs.harvard.edu/abs/2013ARA&A..51..269D}
}

@ARTICLE{Opik_1924,
       author = {{{\"O}pik}, E.},
        title = "{Statistical Studies of Double Stars: On the Distribution of Relative Luminosities and Distances of Double Stars in the Harvard Revised Photometry North of Declination -31{\textdegree}}",
      journal = {Publications of the Tartu Astrofizica Observatory},
         year = 1924,
        month = jan,
       volume = {25},
        pages = {1},
       adsurl = {https://ui.adsabs.harvard.edu/abs/1924PTarO..25f...1O}
}

@ARTICLE{Raddi_2019,
       author = {{Raddi}, R. and {Hollands}, M.~A. and {Koester}, D. and {Hermes}, J.~J. and {G{\"a}nsicke}, B.~T. and {Heber}, U. and {Shen}, K.~J. and {Townsley}, D.~M. and {Pala}, A.~F. and {Reding}, J.~S. and {Toloza}, O.~F. and {Pelisoli}, I. and {Geier}, S. and {Gentile Fusillo}, N.~P. and {Munari}, U. and {Strader}, J.},
        title = "{Partly burnt runaway stellar remnants from peculiar thermonuclear supernovae}",
      journal = {\mnras},
         year = 2019,
        month = oct,
       volume = {489},
       number = {2},
        pages = {1489-1508},
          doi = {10.1093/mnras/stz1618},
archivePrefix = {arXiv},
       eprint = {1902.05061},
 primaryClass = {astro-ph.SR},
       adsurl = {https://ui.adsabs.harvard.edu/abs/2019MNRAS.489.1489R}
}

@ARTICLE{Shen_2025,
       author = {{Shen}, Ken J.},
        title = "{The Evolution of Hypervelocity Supernova Survivors and the Outcomes of Interacting Double White Dwarf Binaries}",
      journal = {\apj},
         year = 2025,
        month = mar,
       volume = {982},
       number = {1},
          eid = {6},
        pages = {6},
          doi = {10.3847/1538-4357/adb42e},
archivePrefix = {arXiv},
       eprint = {2502.04451},
 primaryClass = {astro-ph.SR},
       adsurl = {https://ui.adsabs.harvard.edu/abs/2025ApJ...982....6S}
}

@ARTICLE{BSTAR06,
       author = {{Lanz}, Thierry and {Hubeny}, Ivan},
        title = "{A Grid of NLTE Line-blanketed Model Atmospheres of Early B-Type Stars}",
      journal = {\apjs},
         year = 2007,
        month = mar,
       volume = {169},
       number = {1},
        pages = {83-104},
          doi = {10.1086/511270},
archivePrefix = {arXiv},
       eprint = {astro-ph/0611891},
 primaryClass = {astro-ph},
       adsurl = {https://ui.adsabs.harvard.edu/abs/2007ApJS..169...83L}
}

@ARTICLE{Tlusty_code,
       author = {{Hubeny}, I. and {Lanz}, T.},
        title = "{Non-LTE Line-blanketed Model Atmospheres of Hot Stars. I. Hybrid Complete Linearization/Accelerated Lambda Iteration Method}",
      journal = {\apj},
         year = 1995,
        month = feb,
       volume = {439},
        pages = {875},
          doi = {10.1086/175226},
       adsurl = {https://ui.adsabs.harvard.edu/abs/1995ApJ...439..875H}
}

@ARTICLE{Behr_2003,
       author = {{Behr}, Bradford B.},
        title = "{Chemical Abundances and Rotation Velocities of Blue Horizontal-Branch Stars in Six Globular Clusters}",
      journal = {\apjs},
         year = 2003,
        month = nov,
       volume = {149},
       number = {1},
        pages = {67-99},
          doi = {10.1086/377509},
archivePrefix = {arXiv},
       eprint = {astro-ph/0307178},
 primaryClass = {astro-ph},
       adsurl = {https://ui.adsabs.harvard.edu/abs/2003ApJS..149...67B}
}

@ARTICLE{Sills_2000,
       author = {{Sills}, Alison and {Pinsonneault}, M.~H.},
        title = "{Rotation of Horizontal-Branch Stars in Globular Clusters}",
      journal = {\apj},
         year = 2000,
        month = sep,
       volume = {540},
       number = {1},
        pages = {489-503},
          doi = {10.1086/309306},
archivePrefix = {arXiv},
       eprint = {astro-ph/9911024},
 primaryClass = {astro-ph},
       adsurl = {https://ui.adsabs.harvard.edu/abs/2000ApJ...540..489S}
}

@ARTICLE{Abt_2002,
       author = {{Abt}, Helmut A. and {Levato}, Hugo and {Grosso}, Monica},
        title = "{Rotational Velocities of B Stars}",
      journal = {\apj},
         year = 2002,
        month = jul,
       volume = {573},
       number = {1},
        pages = {359-365},
          doi = {10.1086/340590},
       adsurl = {https://ui.adsabs.harvard.edu/abs/2002ApJ...573..359A}
}

@ARTICLE{Burgasser_2024,
       author = {{Burgasser}, Adam J. and {Gerasimov}, Roman and {Kremer}, Kyle and {Brooks}, Hunter and {Alvarado}, Efrain and {Schneider}, Adam C. and {Meisner}, Aaron M. and {Theissen}, Christopher A. and {Softich}, Emma and {Karpoor}, Preethi and {Bickle}, Thomas P. and {Kabatnik}, Martin and {Rothermich}, Austin and {Caselden}, Dan and {Kirkpatrick}, J. Davy and {Faherty}, Jacqueline K. and {Casewell}, Sarah L. and {Kuchner}, Marc J. and {The Backyard Worlds: Planet 9 Collaboration}},
        title = "{Discovery of a Hypervelocity L Subdwarf at the Star/Brown Dwarf Mass Limit}",
      journal = {\apjl},
         year = 2024,
        month = aug,
       volume = {971},
       number = {1},
          eid = {L25},
        pages = {L25},
          doi = {10.3847/2041-8213/ad6607},
archivePrefix = {arXiv},
       eprint = {2407.08578},
 primaryClass = {astro-ph.SR},
       adsurl = {https://ui.adsabs.harvard.edu/abs/2024ApJ...971L..25B}
}

@ARTICLE{Brown_2010,
       author = {{Brown}, Warren R. and {Anderson}, Jay and {Gnedin}, Oleg Y. and {Bond}, Howard E. and {Geller}, Margaret J. and {Kenyon}, Scott J. and {Livio}, Mario},
        title = "{A Galactic Origin for HE 0437-5439, The Hypervelocity Star Near the Large Magellanic Cloud}",
      journal = {\apjl},
         year = 2010,
        month = aug,
       volume = {719},
       number = {1},
        pages = {L23-L27},
          doi = {10.1088/2041-8205/719/1/L23},
archivePrefix = {arXiv},
       eprint = {1007.3493},
 primaryClass = {astro-ph.GA},
       adsurl = {https://ui.adsabs.harvard.edu/abs/2010ApJ...719L..23B}
}

@ARTICLE{Brown_2015b,
       author = {{Brown}, Warren R. and {Anderson}, Jay and {Gnedin}, Oleg Y. and {Bond}, Howard E. and {Geller}, Margaret J. and {Kenyon}, Scott J.},
        title = "{Proper Motions and Trajectories for 16 Extreme Runaway and Hypervelocity Stars}",
      journal = {\apj},
         year = 2015,
        month = may,
       volume = {804},
       number = {1},
          eid = {49},
        pages = {49},
          doi = {10.1088/0004-637X/804/1/49},
archivePrefix = {arXiv},
       eprint = {1502.05069},
 primaryClass = {astro-ph.SR},
       adsurl = {https://ui.adsabs.harvard.edu/abs/2015ApJ...804...49B}
}

@article{GRAVITY_2022,
  author = {{GRAVITY Collaboration}},
  title = {A geometric distance measurement to the Galactic center black hole with 0.3\% uncertainty},
  journal = {\aap},
  volume = {657},
  pages = {L12},
  year = {2022},
  doi = {10.1051/0004-6361/202142112}
}

@ARTICLE{Edelmann_2003,
       author = {{Edelmann}, H. and {Heber}, U. and {Hagen}, H.-J. and {Lemke}, M. and {Dreizler}, S. and {Napiwotzki}, R. and {Engels}, D.},
        title = "{Spectral analysis of sdB stars from the Hamburg Quasar Survey}",
      journal = {\aap},
         year = 2003,
        month = mar,
       volume = {400},
        pages = {939-950},
          doi = {10.1051/0004-6361:20030135},
archivePrefix = {arXiv},
       eprint = {astro-ph/0301602},
 primaryClass = {astro-ph},
       adsurl = {https://ui.adsabs.harvard.edu/abs/2003A&A...400..939E}
}

\twocolumn
\begin{appendix}

\section{Data quality, saturation, and S/N}\label{appendix_data_quality}

Photometry from the MER processing function \citep{Q1-TP004} provides template-fitted fluxes in NIR bands, which we use to estimate apparent magnitudes. The $\HE$ band covers a wavelength range of $1.544$--$2.000\,\mu\mathrm{m}$, and we use this band to characterise NISP performance as a function of source brightness. The \verb|flux_h_templfit| column from the \verb|catalogue.mer_catalogue_wide_survey| table is converted to an AB magnitude as $\HE = -2.5\log_{10}(\texttt{flux\_h\_templfit}) + 23.9$. We note that all $\HE$ and $\JE$ magnitudes we quote are in the AB system, while $G$ magnitudes are in the Vega system. For validation, we compare $\HE$ with $H$ magnitudes measured by the 2MASS survey \citep{2MASS}, using the transformation equations provided in Appendix C of \cite{Schirmer-EP18}. We find that the two agree for most sources fainter than $\HE \approx 16$, allowing for slight differences in the survey bandpasses. However, most sources brighter than $\HE\approx 16$ have $\HE$ magnitudes that are 2--3\,mag too faint. This offset can likely be attributed to systematic effects for bright sources in the MER pipeline, which produces unreliable flux measurements for sources with $\HE \lesssim 16.5$ that saturate NISP's photometry channel (NISP-P; see \citealt{EuclidSkyNISP} and section~2.3.1 of \citealt{Q1-TP006}). In the following analysis, we replace $\HE$ and $\JE$ with the corresponding 2MASS $H$ and $J$ magnitudes, converted to the AB system, for sources with $H_{\rm 2MASS} < 17$, and denote these combined magnitudes as $H_{\rm c}$ and $J_{\rm c}$.

\begin{figure}
    \centering
    \includegraphics[width=\linewidth]{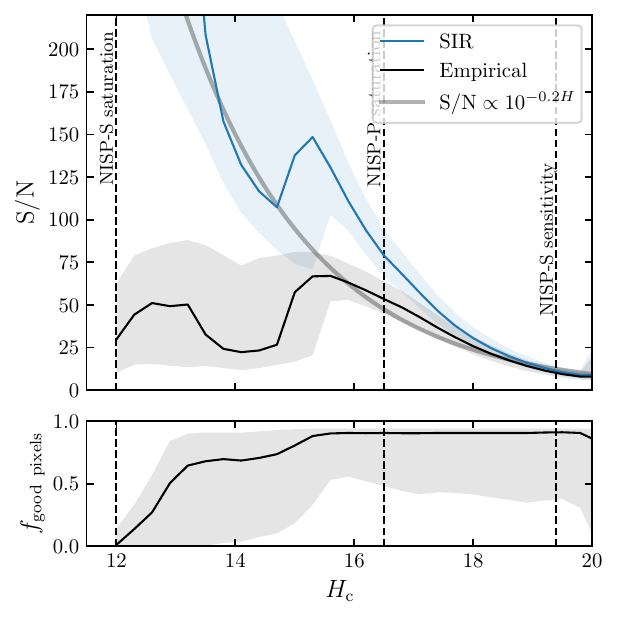}
    \caption{Median S/N (\emph{top}) and median fraction of unmasked pixels ($f_{\rm good\ pixels}$; \emph{bottom}) as a function of $H_{\rm c}$ for all stars in DR1. Shaded regions show the 16th to 84th percentile range in each magnitude bin. The photometry and spectroscopy channels of NISP each saturate for a point source at $H_{\rm c} \approx 16.5$ and $H_{\rm c} \approx 12$, respectively. The point-source sensitivity limit of NISP-S is $H_{\rm c} \approx 19.4$, as discussed in Appendix~\ref{appendix_data_quality}.}
    \label{fig:snr_f_good}
\end{figure}

We use two measurements to quantify the S/N of a spectrum. First, we define the SIR-based S/N as the mean of the per-pixel flux-to-uncertainty ratios,
\begin{equation}
{\rm (S/N)}_{\rm SIR}
=
\left\langle \frac{f_i}{\sigma_{i,\rm SIR}} \right\rangle \;,
\end{equation}
where $\sigma_{i,\rm SIR}$ is the flux uncertainty supplied by the SIR pipeline \citep{Q1-TP006}. We compare this with the empirical DER\_SNR estimate from \citet{DER_SNR},
\begin{equation}
{\rm (S/N)}_{\rm empirical}
=
\frac{\sqrt{6}\,\mathrm{med}(f_i)}
{1.482602\,\mathrm{med}\left(\left|2f_i - f_{i+2} - f_{i-2}\right|\right)} \;, \label{eq:snr_der}
\end{equation}
where the median in the denominator is evaluated over pixels for which \(i\), \(i-2\), and \(i+2\) are defined. We plot the median of these S/N estimates binned by $H_{\rm c}$ in Fig.~\ref{fig:snr_f_good}. The bottom panel shows the fraction of unmasked pixels returned by the SIR pipeline, $f_{\rm good\ pixels} = N_{\rm good}/N$, where $N=531$ is the total number of flux bins in each 1D spectrum. The SIR pipeline extracts useful spectra over the approximate magnitude range $12 \lesssim H_{\rm c} \lesssim 22$. At the bright end, sources with $H_{\rm c} \lesssim 12$ are affected by detector saturation and $f_{\rm good\ pixels}$ drops to 0 \citep{EuclidSkyNISP}. At the faint end, NISP's quoted spectroscopic sensitivity is a $3.5\,\sigma$ detection of an emission line with integrated flux $f \approx 2\times10^{-16}\,{\rm erg\,s^{-1}\,cm^{-2}}$ over $\Delta\lambda = 2.68\,\mathrm{nm}$\ centred at $1.6\,\mu{\rm m}$ \citep{EuclidSkyNISP}. If interpreted as a continuum flux density over this same wavelength interval, this corresponds to $H_{\rm c}\approx 19.4$. However, most sources near this faint limit have low S/N and lack sufficient lines for reliable RV measurements.

As shown in Fig.~\ref{fig:snr_f_good}, the SIR estimate tends to overestimate the true S/N of the spectra, which is probably more accurately estimated by the empirical S/N. In the range $16 \lesssim H_{\rm c} \lesssim 20$, the empirical S/N shows agreement with the expectation from Poisson noise, ${\rm S/N} \propto \sqrt{10^{-0.4H_{\rm c}}}$. Brighter than $H_{\rm c}\approx 16$, both the SIR and empirical S/N estimates drop, coincident with a decrease in $f_{\rm good\ pixels}$. For $H_{\rm c}\lesssim 16$, ${\rm S/N}_{\rm empirical}$ is approximately independent of $H_{\rm c}$, suggesting that the noise is dominated by systematic effects in the extraction pipeline rather than by shot noise. The SIR pipeline uses photometry from NISP-P to model the position, size, and brightness of each source on the 2D spectrogram. As discussed above, point sources brighter than $H_{\rm c} \approx 16.5$ saturate NISP-P and are assigned unreliable fluxes by the MER pipeline \citep{Q1-TP004}. For these sources, SIR uses 2MASS photometry when modelling sources for contamination removal and pixel flagging during the extraction of 1D spectra from the 2D spectrograms \citep{Q1-TP006,EuclidSkyNISP}. Since 2MASS has much lower angular resolution than NISP-P, this fallback procedure may degrade the source and contamination models, contributing to the reduced spectral quality at $H_{\rm c} \lesssim 16$. Figure~\ref{fig:snr_f_good} shows that many of these bright sources have about $50\%$ of their pixels masked by SIR. This behaviour is unlikely to be caused by saturation in the spectroscopy channel itself: NISP-S saturates only at brighter magnitudes, around $H_{\rm c}\approx 12$, because the flux from each source is dispersed over hundreds of pixels.

\section{Radial velocity catalogue and bias correction}\label{section_RV_Catalog}
We publish our vetted catalogue of 1\,845\,408 RVs for stars in DR1. The catalogue can be keyed by the \texttt{euclid\_id} source identifier and includes the measured radial velocity, an empirical velocity bias correction, S/N information, a quality flag, and two error estimates. The catalogue columns are summarised in Table~\ref{tab:rv_catalog_columns}. All RVs are provided in the Solar System barycentre's rest frame. 

The RV reported in the catalogue, \texttt{rv\_best}, is the preferred measured velocity for each source {\it before} applying the empirical bias correction estimated in Sect.~\ref{section_bias}. The bias-corrected velocity is computed by subtracting the bias term, $\texttt{rv\_corrected} = \texttt{rv\_best} - \texttt{rv\_bias}$.

The \texttt{red\_only\_flag} column identifies sources for which the reported velocity is based on the red-side velocity measurement alone. For these sources, the internal error
estimate may be unavailable, since it relies on comparing spectrum fits from the blue and red sides. The internal error is calculated as $\texttt{rv\_err\_internal} = |{v_{\mathrm{r}, {\rm red}} - v_{\mathrm{r}, {\rm blue}}}| / \sqrt{2}$, assuming that RV fits on either side of the spectrum have comparable errors. 

We publish an RV bias correction computed as a function of observation date. We provide a correction for every \Euclid tile index, where the correction in a given tile is given by its binned observation date as shown in Fig.~\ref{fig:rv_bias_date}. Here, the correction is given in units of RV, wavelength and redshift. 

\begin{table*}[h]
\caption{Columns provided in the RV catalogue, containing measurements for 1\,845\,408 sources in DR1.}
\label{tab:rv_catalog_columns}
\centering
\begin{tabular}{lll}
\hline\hline
\noalign{\vskip 2pt}
Column name & Units & Description \\
\hline
\noalign{\vskip 2pt}
\texttt{euclid\_id}
& \ldots
& DR1 source identifier. \\

\texttt{rv\_best}
& $\mathrm{km\,s^{-1}}$
& Preferred measured radial velocity before applying the empirical bias correction. \\

\texttt{rv\_bias}
& $\mathrm{km\,s^{-1}}$
& Empirical RV bias correction to subtract from \texttt{rv\_best}. \\

\texttt{snr}
& \ldots
& Spectrum S/N, using the empirical estimate presented in Eq.~\eqref{eq:snr_der}. \\

\texttt{f\_good\_pixels}
& \ldots
& Fraction of unmasked pixels in the \Euclid 1D spectrum. \\

\texttt{red\_only\_flag}
& \ldots
& Boolean flag indicating that \texttt{rv\_best} is based on the red-side measurement only ($\lambda > 1.5\,\mu\mathrm{m}$). \\

\texttt{rv\_err\_internal}
& $\mathrm{km\,s^{-1}}$
& Calculated by comparing RV fits on blue and red sides of the spectrum, when both are available. \\

\texttt{rv\_err\_external}
& $\mathrm{km\,s^{-1}}$
& Estimated from the source's empirical S/N and $T_{\rm eff}$, interpolating on the curves in Fig.~\ref{fig:rv_precision}. \\
\hline
\end{tabular}
\end{table*}

\section{High-velocity candidates}\label{section_candidates}

\begin{figure}
    \centering
    \includegraphics[width=\linewidth]{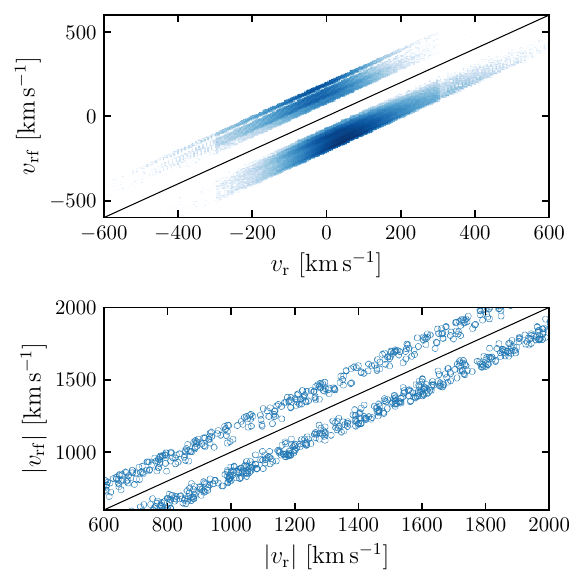}
    \caption{$v_{\mathrm{r}}$ versus $v_{\rm rf}$, the lower-bound Galactic rest-frame velocity computed with Eq.~\eqref{eq:v_rf}. \emph{Top:} The higher density of stars below the one-to-one line is a consequence of the DR1 footprint, which has more coverage at negative Galactic longitude; these stars receive a positive RV boost in the heliocentric frame. \emph{Bottom:} Absolute velocities are plotted for sources with $|v_{\rm rf}| > 600\,{\rm km\,s^{-1}}$ as a conservative estimate of those that are unbound from \Euclid RV alone (see Sect.~\ref{section_RV_distribution}).}
    \label{fig:rv_v_rf}
\end{figure}

In searches for high-velocity outliers, a useful quantity to measure is a star's velocity in the Galactic rest frame. The lack of precise distances for all stars in the catalogue prevents an estimate for the star's total velocity, but we can compute the minimum rest frame velocity $v_{\rm rf}$ (see e.g., \citealt{Brown_2006}). The quantity $v_{\rm rf}$ gives a lower bound for the velocity of the star relative to the GC by subtracting the component of the solar motion along the line of sight to the star,
\begin{equation}
\begin{aligned}
    v_{\rm rf} ={}& v_{\mathrm{r}}
    + \left[(10\cos l\cos b + 5.2 \sin l \cos b + 7.2 \sin b) \right. \\
    &\left.+\, 220 \sin l \cos b\right]\,{\rm km\,s^{-1}} \;,
\end{aligned}
\label{eq:v_rf}
\end{equation}
where $l$ and $b$ are Galactic longitude and latitude, respectively, and $v_{\mathrm{r}}$ is the heliocentric radial velocity measured by \Euclid. Here, we adopt the local standard of rest and solar reflex motion measured by \cite{Hogg:2005}, and for consistency, we apply this convention to all subsequent calculations in this work.

Figure~\ref{fig:rv_v_rf} (top) compares the measured RV with $v_{\rm rf}$ for all sources in the catalogue. The majority of sources lie below the one-to-one line, meaning their $v_{\rm rf}$ values are generally smaller than their heliocentric RVs. This is because most of the DR1 footprint lies at negative Galactic longitude, where stars receive a positive boost in heliocentric RV due to the Sun's orbital motion. After correcting to the Galactic rest frame, this solar reflex contribution is removed, shifting these sources to lower $v_{\rm rf}$.

We can use the quantity $v_{\rm rf}$ to estimate the number of sources that are unbound from the Galaxy based on RV alone. Stars at the solar circle are unbound if their Galactic velocity exceeds around $600\,{\rm km\,s^{-1}}$ (see Fig.~\ref{fig:hvs_simulation_properties}). Figure~\ref{fig:rv_v_rf} (bottom) plots stars with $|v_{\rm rf}| > 600\,{\rm km\,s^{-1}}$. This threshold is conservative, since many of these stars lack well-constrained parallaxes and may lie much farther from the GC, where the escape velocity is lower. Under this criterion, there are 1039 candidate unbound sources. However, visual inspection of their RV fits suggests that the vast majority are dominated by noise or bad pixels and are likely spurious. Restricting the sample to those with full-spectrum RVs (\texttt{red\_only = False}) and $\rm S/N \geq 30$, the number of unbound sources is 108.

\begin{figure*}[h!]
    \centering
    \includegraphics[width=\textwidth]{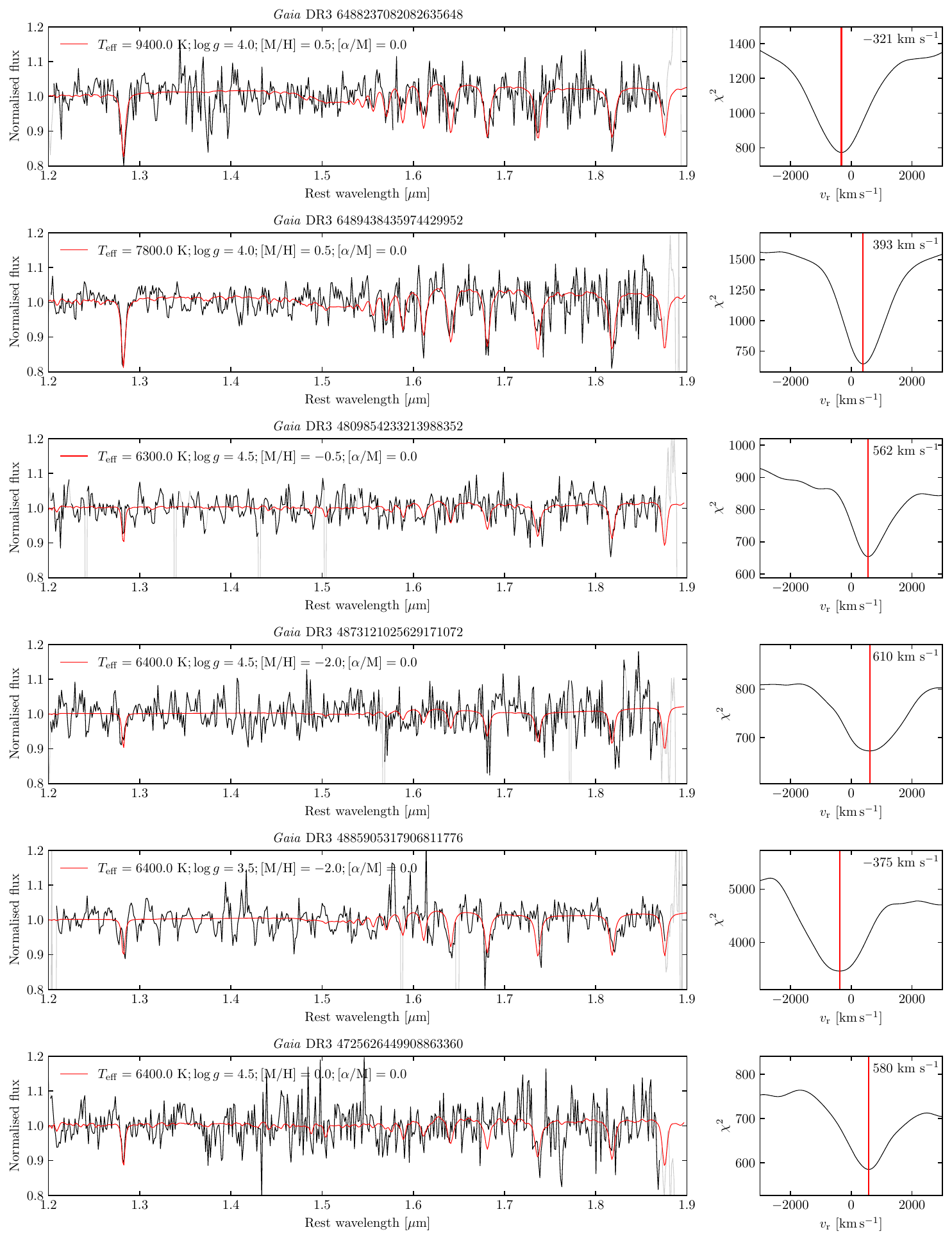}
    \caption{Radial velocity fits for the \Euclid high-velocity candidates listed in Table~\ref{tab:candidates}.}
    \label{fig:appendix_candidate_fits_1}
\end{figure*}

\begin{figure*}[h!]
    \centering
    \includegraphics[width=\textwidth]{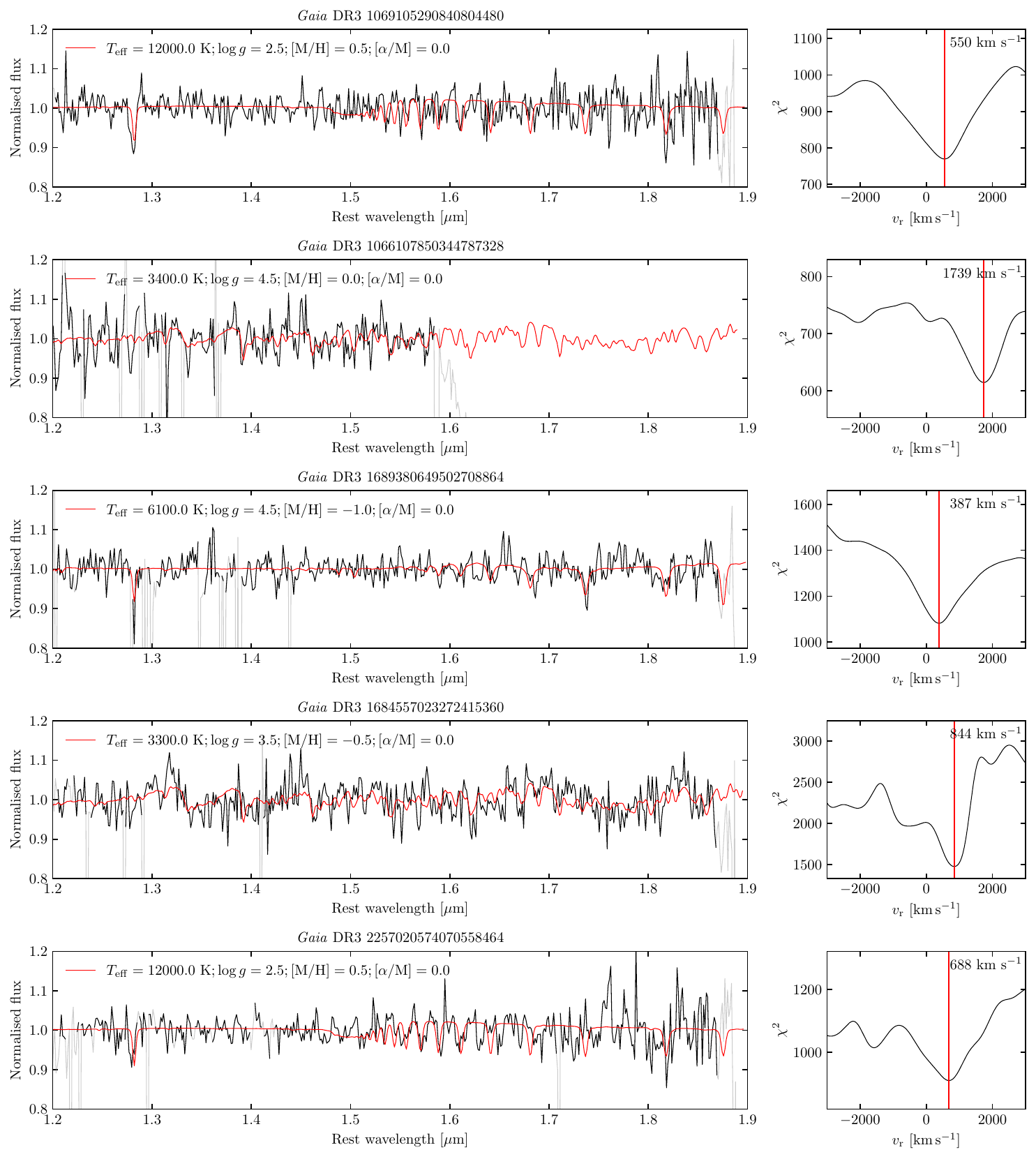}
    \caption{Same as Fig.~\ref{fig:appendix_candidate_fits_1}, continued.}
    \label{fig:appendix_candidate_fits_2}
\end{figure*}

Candidates with large $|v_{\rm rf}|$ were inspected visually for signs of spurious pixels, and those awaiting ground-based follow-up are shown in Table~\ref{tab:candidates} and Figs.~\ref{fig:appendix_candidate_fits_1}--\ref{fig:appendix_candidate_fits_2}.

\begin{table*}[h]
    \caption{Stellar parameters and total velocity in the Galactic rest frame for additional high-velocity candidates awaiting follow-up observations.}
    \label{tab:candidates}
    \centering
    \small
    \begin{tabular}{lrrrrrrrr}
        \hline\hline
        \noalign{\smallskip}
        {\it Gaia} DR3 source ID & $G$ & $v_{\rm r}$ & $T_{\rm eff}$ & [M/H] & $\log g$ & $v_{\rm rf}$ & $d$ & $v_{\rm Galactic}$ \\
         & & [km\,s$^{-1}$] & [K] & & & [km\,s$^{-1}$] & [kpc] & [km\,s$^{-1}$] \\
        \noalign{\smallskip}
        \hline
        \noalign{\smallskip}
        6488237082082635648 & 17.00 & $-320\pm 59$ & 9400 & 0.5 & 4.0 & $-421^{+65}_{-60}$ & $17.3^{+9.0}_{-2.0}$ & $624^{+194}_{-66}$ \\
        6489438435974429952 & 17.51 & $390\pm 56$ & 7900 & 0.5 & 4.0 & $299\pm 55$ & $18.7\pm 5.5$ & $466\pm 110$ \\
        4809854233213988352 & 17.70 & $560\pm 41$ & 6300 & $-0.5$ & 4.5 & $385^{+33}_{-42}$ & $4.7^{+0.9}_{-0.7}$ & $501^{+43}_{-38}$ \\
        4873121025629171072 & 17.96 & $610\pm 52$ & 6400 & $-2.0$ & 4.5 & $452^{+61}_{-49}$ & $4.3^{+1.6}_{-0.7}$ & $442^{+60}_{-48}$ \\
        4885905317906811776 & 16.65 & $-380\pm 38$ & 6400 & $-2.0$ & 3.5 & $-510\pm 33$ & $10.5^{+2.0}_{-3.6}$ & $553\pm 31$ \\
        4725626449908863360 & 18.50 & $580\pm 59$ & 6400 & 0.0 & 4.5 & $429^{+74}_{-55}$ & $8.6^{+1.7}_{-1.1}$ & $511^{+53}_{-47}$ \\
        1069105290840804480 & 16.39 & $550\pm 49$ & 15\,000 & 0.5 & 2.5 & $647^{+40}_{-55}$ & $2.4\pm 0.3$ & $675^{+41}_{-53}$ \\
        1066107850344787328 & 19.38 & $1740\pm 42$ & 3400 & 0.0 & 4.5 & $1837^{+39}_{-46}$ & $0.5\pm 0.1$ & $1862^{+39}_{-45}$ \\
        1689380649502708864 & 17.20 & $390\pm 35$ & 6100 & $-1.0$ & 4.5 & $522^{+40}_{-29}$ & $3.1^{+1.2}_{-0.5}$ & $593^{+60}_{-35}$ \\
        1684557023272415360 & 19.95 & $840\pm 36$ & 3300 & $-0.5$ & 3.5 & $971^{+44}_{-33}$ & $0.3\pm 0.0$ & $1004^{+43}_{-33}$ \\
        2257020574070558464 & 15.63 & $690\pm 51$ & 26\,000 & 0.5 & 2.5 & $896\pm 51$ & $1.7\pm 0.1$ & $933\pm 51$ \\
        \noalign{\smallskip}
        \hline
    \end{tabular}
    \tablefoot{Temperatures are estimated from $G_{\rm BP} - G_{\rm RP}$ colours. Most sources have unconstrained parallax, so distances are estimated using stellar isochrone fitting. The uncertainty in $v_{\rm Galactic}$ is estimated from Monte Carlo sampling of the distance, proper motion, and RV uncertainties. We note that {\it Gaia} DR3 2257020574070558464 is a confirmed hot subdwarf \citep{Edelmann_2003}, which could make it a runaway sdB candidate.}
\end{table*}

\end{appendix}

\label{LastPage}
\end{document}